\documentclass[11pt]{article}

\usepackage[margin=1in]{geometry}
\usepackage[T1]{fontenc}
\usepackage{lmodern}
\usepackage{microtype}
\usepackage{amsmath,amssymb,amsthm,mathtools}
\usepackage{booktabs}
\usepackage{array}
\usepackage{enumitem}
\usepackage[table]{xcolor}
\usepackage{tikz}
\usetikzlibrary{arrows.meta,positioning,calc}
\usepackage{hyperref}
\usepackage[capitalise,nameinlink,noabbrev]{cleveref}

\definecolor{linkblue}{HTML}{1B4F72}
\definecolor{newcell}{HTML}{E3F0EC}
\definecolor{hitW}{HTML}{1E7A6D}
\hypersetup{colorlinks=true, linkcolor=linkblue, citecolor=linkblue, urlcolor=linkblue}

\usepackage{aliascnt}
\newcommand{\sharedtheorem}[2]{%
  \newaliascnt{#1}{theorem}\newtheorem{#1}[#1]{#2}\aliascntresetthe{#1}}
\theoremstyle{plain}
\newtheorem{theorem}{Theorem}[section]
\sharedtheorem{lemma}{Lemma}
\sharedtheorem{corollary}{Corollary}
\sharedtheorem{proposition}{Proposition}
\theoremstyle{definition}
\sharedtheorem{definition}{Definition}
\sharedtheorem{problem}{Problem}
\theoremstyle{remark}
\sharedtheorem{remark}{Remark}
\crefname{problem}{Problem}{Problems}

\newcommand{\cP}{\mathcal{P}}
\newcommand{\cT}{\mathcal{T}}
\newcommand{\hd}[1]{\paragraph{#1}}

\DeclarePairedDelimiter{\ceil}{\lceil}{\rceil}
\DeclarePairedDelimiter{\floor}{\lfloor}{\rfloor}
\newcommand{\cE}{\mathcal{E}}
\newcommand{\poly}{\operatorname{poly}}
\newcommand{\gap}{k}
\newcommand{\Shrink}{\textsc{Shrink}}

\newcommand{\E}{\mathbb{E}}
\newcommand{\F}{\mathbb{F}}
\newcommand{\ind}{\mathbf{1}}
\newcommand{\dH}{d_{\mathrm{H}}}
\newcommand{\cV}{\mathcal{V}}
\newcommand{\cL}{\mathcal{L}}
\newcommand{\cG}{\mathcal{G}}
\newcommand{\pin}{\mathrm{pin}}
\newcommand{\rep}{\mathrm{rep}}
\newcommand{\rem}{\mathrm{rem}}
\newcommand{\Acc}{\mathrm{Acc}}
\newcommand{\Diff}{\mathrm{Diff}}
\newcommand{\mbar}{\bar m}

\title{Nearly Tight Bounds for\\ Deterministic Dynamic Dictionaries}
\author{%
  \begin{tabular}{c@{\hspace{4em}}c}
    Yang Hu\footnotemark[2] & John Kuszmaul\thanks{John Kuszmaul was supported by NSF Grant CCF-2330048, BSF Grant 2024233, and a Simons Investigator Award.} \\
    Carnegie Mellon University & Massachusetts Institute of Technology \\
    \small\texttt{yanghu2@andrew.cmu.edu} & \small\texttt{jhnkszml@mit.edu} \\[2.5ex]
    William Kuszmaul\footnotemark[2] & Jingxun Liang\thanks{Yang Hu, William Kuszmaul, and Jingxun Liang were partially supported by NSF grant CNS-2504471, by NSF CAREER award CCF-2542165, and by a Jane Street Research Grant.} \\
    Carnegie Mellon University & Carnegie Mellon University \\
    \small\texttt{kuszmaul@cmu.edu} & \small\texttt{jingxunl@andrew.cmu.edu}
  \end{tabular}}
\date{}

\begin{document}

\maketitle

\begin{abstract}
A dynamic dictionary stores a set of up to $n$ keys under insertions and lookups. It has been known since the 1950s how to construct randomized solutions (hash tables) that achieve $O(1)$ expected time per operation, but the deterministic complexity of the problem has remained open. We show that for keys from a polynomial-size universe and for dictionaries that use linear space, the optimal time per operation is $(\lg\lg n)^{1 + o(1)}$.

For the upper bound, we give a deterministic dictionary for keys from any universe of size polynomial in $n$, on a word RAM with words of $\Theta(\lg n)$ bits. The dictionary uses $O(n)$ words of space while supporting insertions and lookups (and even predecessor and successor queries) in worst-case time $(\lg\lg n)^{1+o(1)}$. The same bounds hold if deletions are also allowed. The previous best deterministic bound, $O((\lg\lg n)^2/\lg\lg\lg n)$, comes from the exponential search trees of Andersson and Thorup.

For the lower bound, we prove that every deterministic dictionary that stores up to $n$ keys from $[n^2]$, using $O(n)$ memory words of $\Theta(\log n)$ bits, incurs $\Omega(n\lg\lg n)$ cell probes on some sequence of $2n$ insertions and lookups; that is, its amortized cost per operation is $\Omega(\lg\lg n)$. This improves the $\Omega(\lg\lg\lg n)$ lower bound recently proved by Yingchareonthawornchai and Zuzic.

Finally, our upper and lower bounds also extend to nearly settle the trade-off between lookups and insertions. 
\end{abstract}

\tableofcontents

\section{Introduction}\label{sec:intro}

A \emph{dynamic dictionary} maintains a set $X$ of at most $n$ keys from a universe $U$, while supporting insertions (which add a key $x \not\in X$ to $X$) and lookups (which check whether a key $x$ is in $X$). In our discussions, we will focus primarily on dictionaries that store keys from a polynomial-size universe (size $n^2$ in our lower bounds) and that use linear space ($O(n)$ machine words of $\Theta(\log n)$ bits each). Both of these assumptions will be taken as the implicit default except when stated otherwise.

It has been known since the 1950s~\cite{Pet57,Knu63} how to construct randomized dictionaries (namely, hash tables) that support both operations in constant expected time while using linear space.\footnote{Early solutions~\cite{Pet57,Knu63} required access to fully random hash functions (which is valid in the cell-probe model but not the word-RAM model). Later solutions~\cite{CW79} achieved the same guarantees even with explicit randomness in the word-RAM model. See also~\cite{DMadH90,BCF+23,Kus22} for discussion of how to construct hash tables that offer high-probability guarantees rather than just expected-time ones.}  On the other hand, the question of whether \emph{deterministic} dictionaries could achieve the same guarantee of $O(1)$-time operations with linear space stood for decades as a major open problem~\cite{DKM+94,MNR90,Sun91}. (Thorup \cite{Tho13} described the question as the second most important problem in derandomization after $\mathrm{RP} = \mathrm{P}$.) It was widely conjectured that $O(1)$-time bounds should be impossible, but the only known lower bounds were restricted to specific classes of data structures~\cite{DKM+94,MNR90,Sun91}.

In a recent breakthrough, Yingchareonthawornchai and Zuzic~\cite{YZ26} gave the first lower bound to apply to any data structure. They show that, in the cell-probe model with $\Theta(\log n)$-bit words, any deterministic dynamic dictionary that can store up to $n$ keys from a universe of size $n^2$ must incur amortized cost at least $\Omega(\log \log \log n)$ per operation, or, more concretely, that there exists a sequence of $O(n)$ insertions and lookups with total cost $\Omega(n\lg\lg\lg n)$ probes. They also proved a trade-off: If every lookup makes at most $d$ probes, and $n$ is sufficiently large, then some sequence of $n$ insertions must incur cost $n^{1+\varepsilon_d}$, where $\varepsilon_d = 2^{-O(2^d)}$~\cite[Theorem~1.2]{YZ26}.

In contrast, the best known \emph{upper bound} has been the exponential search tree~\cite{And96,AT00,AT07}, which achieves $O((\log \log n)^2 / \log \log \log n)$-time operations in the word-RAM model, again, assuming a polynomial-size universe. As noted by Yingchareonthawornchai and Zuzic, this raises a natural question: which of these two bounds, the $\Omega(\log \log \log n)$ lower bound or the $O((\log \log n)^2 / \log \log \log n)$-time upper bound, is closer to the truth? 

In this paper, we show that the answer lies in between: the complexity of deterministic linear-space dictionaries over polynomial universes is $(\lg\lg n)^{1 + o(1)}$. We prove this by improving both the upper and lower bounds. We give a deterministic dictionary that supports every operation in time $(\lg\lg n)^{1+o(1)}$ on the word RAM (\cref{sec:intro-upper}), and we improve the lower bound of~\cite{YZ26} from $\Omega(\lg\lg\lg n)$ to $\Omega(\lg\lg n)$ (\cref{sec:intro-lower}). 

\subsection{The upper bound}\label{sec:intro-upper}

Our main upper bound is the following result, which achieves $(\log \log n)^{1 + o(1)}$-time operations using linear space. 

\begin{theorem}[Informal version of \cref{thm:upper}]\label{thm:upper-informal}
Consider the problem of storing up to $n$ keys from a $\poly(n)$-size universe in the word-RAM model with word size $\Theta(\log n)$ bits. It is possible to construct a deterministic dictionary that uses $O(n)$ words of space, and that achieves either one of the following two time bounds: 
\begin{enumerate}
  \item \textbf{The balanced bound.} Insertions, lookups, and predecessor and successor queries take worst-case time $(\lg\lg n)^{1+o(1)}$.
  \item \textbf{The asymmetric bound.} For every $\varepsilon \in (0,1)$, and for $n$ sufficiently large, insertions take worst-case time $O(n^{\varepsilon})$ and lookups take worst-case time $(\lg(1/\varepsilon))^{1+o(1)}$.
\end{enumerate}
\end{theorem}

We note that the same bounds hold when deletions are also allowed (\cref{thm:deletions}).

An interesting feature of the balanced bound (which was also true for exponential search trees~\cite{And96,AT00,AT07}) is that it supports not just membership queries, but also predecessor/successor queries. This is notable given that, to support predecessor/successor queries, even \emph{static and randomized solutions} must incur $\Omega(\log \log n)$ time per query \cite{PT06,PT07}. Thus, Theorem \ref{thm:upper-informal} says that the balanced complexity of the successor/predecessor problem is \emph{almost the same} for static randomized solutions as it is for dynamic deterministic ones.

The asymmetric bound concerns how the lookup time depends on $\varepsilon$ when insertions may take time $n^\varepsilon$. Hagerup, Miltersen, and Pagh~\cite[Theorem~1.2]{HMP01} support lookups in time $O(\varepsilon^{-1})$ and insertions in time $O(n^{\varepsilon})$ (with a non-uniform data structure), and Ru\v{z}i\'c~\cite{Ruz08u} obtains the same trade-off uniformly, with amortized updates. Our lookup time of $(\lg(1/\varepsilon))^{1+o(1)}$ represents an exponential improvement in the dependence on $\varepsilon$. Equivalently, one can also invert parameters in the bound in order to conclude that, for any sufficiently large constant $d$ and for $n$ large enough, lookups in time $d$ are compatible with insertions in worst-case time $n^{2^{-d^{1-o(1)}}}$. This nearly matches the lower bound of $n^{2^{-O(d)}}$ that we discuss in the next subsection. 

Note that the asymmetric bound provably cannot be extended to predecessor and successor queries: for a fixed $\varepsilon$, inserting $n$ keys would then give a static data structure that uses linear space and answers predecessor queries in constant time, contradicting the $\Omega(\lg\lg n)$ lower bound for static predecessor search in near-linear space~\cite{PT06,PT07}. 

\subsection{Our lower bound}\label{sec:intro-lower}

On the lower bound side, we show how to build on the recent $\Omega(\log \log \log n)$ lower bound by \cite{YZ26} in order to obtain a new lower bound of $\Omega(\lg\lg n/\lg\lg\lg n)$ (which, in \cref{app:elimination}, we further improve to $\Omega(\log \log n)$). 

\begin{theorem}[Informal version of \cref{thm:main}]\label{thm:main-informal}
In the cell-probe model, every deterministic linear-space dynamic dictionary over the universe $[n^2]$ has amortized cost $\Omega(\lg\lg n/\lg\lg\lg n)$ per operation.
\end{theorem}


Together with \cref{thm:upper-informal}, this settles the complexity of deterministic linear-space dictionaries over polynomial universes up to a factor of $(\lg\lg n)^{o(1)}$.

We also include in \cref{app:elimination} an alternative argument (obtained more recently and therefore somewhat less thoroughly edited) that improves the lower bound further to $\Omega(\log \log n)$, and that also simplifies the proof structure in several significant ways. This stronger lower bound matches the $\Omega(\lg\lg n)$ bound that Sundar~\cite{Sun91} previously proved in a much more restricted model, and which served as the original technical motivation for the approach taken in~\cite{YZ26}.

Finally,  our argument also improves the asymmetric version of the bound which considers the optimal insertion time given a fixed query time of $d$, improving the bound from $n^{2^{-O(2^d)}}$ in \cite{YZ26} to $n^{2^{-O(d\lg d)}}$.

\begin{theorem}[Informal version of \cref{thm:tradeoff}]\label{thm:tradeoff-informal}
For every $d \ge 1$ there is $\varepsilon_d = 2^{-O(d\lg d)}$ such that the following holds for all sufficiently large $n$. If every lookup of a deterministic linear-space dictionary over the universe $[n^2]$ makes at most $d$ probes, then some sequence of $n$ insertions changes memory cells $n^{1+\varepsilon_d}$ times.
\end{theorem}

We also give a stronger version of the argument in \cref{app:elimination} which improves \cref{thm:tradeoff-informal} further, to $\varepsilon_d = 2^{-O(d)}$ (\cref{thm:pe-tradeoff}).

Inverting this bound to be in the same form as \cref{thm:upper-informal}, we may deduce that if insertions take amortized time $O(n^{\varepsilon})$ for a small constant $\varepsilon > 0$, then lookups must take $\Omega(\lg(1/\varepsilon))$ time in the worst case. This nearly matches the lookup time of $(\lg(1/\varepsilon))^{1+o(1)}$ in \cref{thm:upper-informal}.

\subsection{Organization}\label{sec:organization}

The rest of the paper proceeds as follows. We begin in \cref{sec:overview} with a technical overview, first of the upper bound (\cref{sec:ov-upper}) and then of the lower bound (\cref{sec:ov-lower}), including the previous lower-bound approach of~\cite{YZ26}. The two parts of the overview can be read independently.

\Cref{sec:warmup,sec:framework,sec:shortening,sec:thresholds,sec:worstcase,sec:linear} prove the upper bound, and \Cref{sec:simple} gives a simpler version with amortized time $(\log \log n)^{1.62}$. \Cref{sec:lower} proves the lower bounds, and the stronger versions of the lower bounds are then proven in  \cref{app:elimination}. Finally, \cref{sec:related} offers further discussion of related work.

\subsection{AI usage} The proofs and constructions in this paper were developed using GPT 6.3 Astra with the help of substantial guidance from the authors on technical directions and intermediate problems to explore. The body of the paper is a mixture of human writing along with text generated by GPT 6.3 Astra, Gemini 4 Neon, and Claude Opus 5.5. Due to the significance of the results, the authors elected to post a preliminary version of the paper, and plan to continue improving the exposition in later versions. 

\section{Technical Overview}\label{sec:overview}

This section explains both results informally: the upper bound in \cref{sec:ov-upper}, and the lower bound in \cref{sec:ov-lower}.

\subsection{The upper bound}\label{sec:ov-upper}

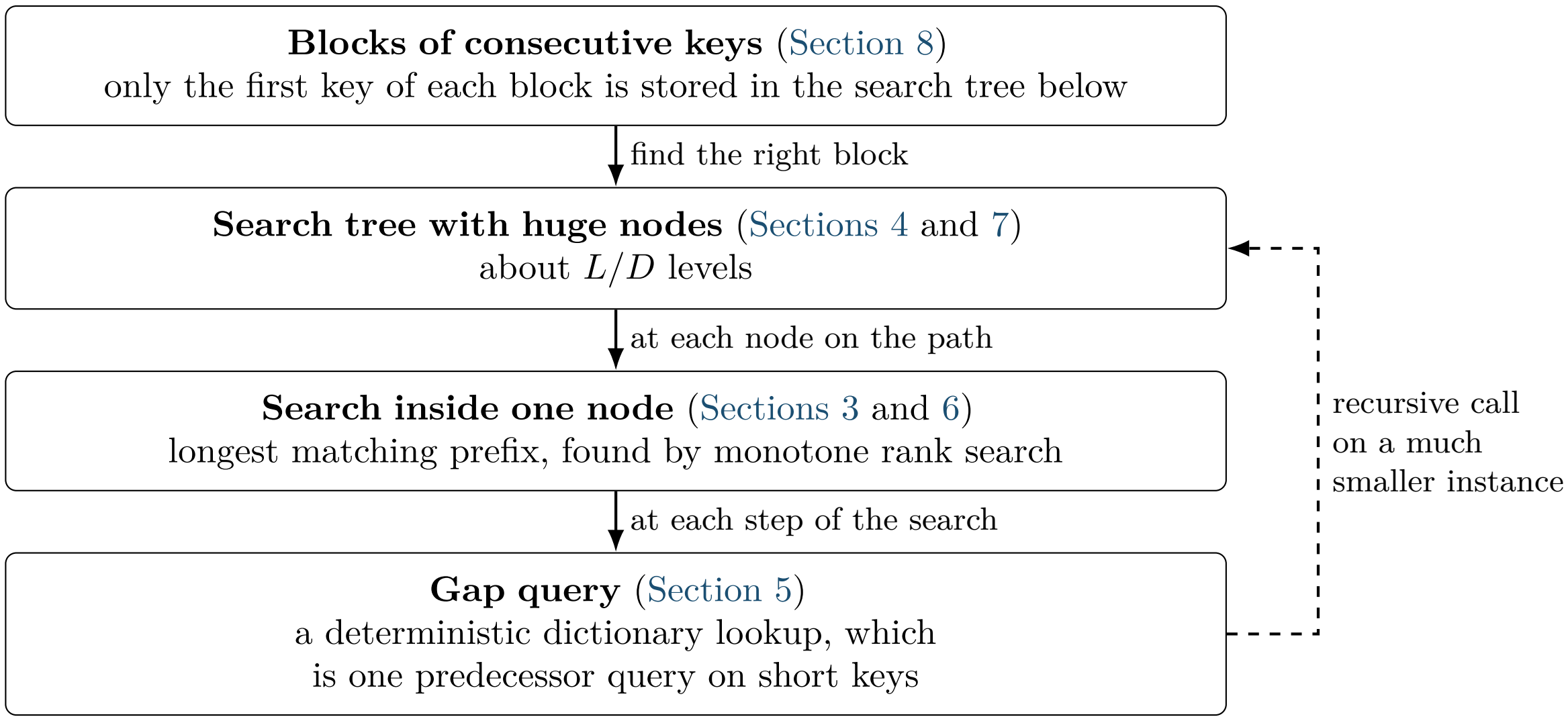
\begin{figure}[ht]
\centering
\begin{tikzpicture}[
  node distance=6mm,
  box/.style={draw, rounded corners=3pt, align=center, text width=11.6cm, inner sep=6pt, font=\small},
  arr/.style={-{Latex[length=2.2mm]}, thick},
  lab/.style={font=\footnotesize, right}
]
\node[box] (bottom) {\textbf{Blocks of consecutive keys} (\cref{sec:linear})\\ only the first key of each block is stored in the search tree below};
\node[box, below=of bottom] (P) {\textbf{Search tree with huge nodes} (\cref{sec:framework,sec:worstcase})\\ about $L/D$ levels};
\node[box, below=of P] (route) {\textbf{Search inside one node} (\cref{sec:warmup,sec:thresholds})\\ longest matching prefix, found by monotone rank search};
\node[box, below=of route] (E) {\textbf{Gap query} (\cref{sec:shortening})\\ a deterministic dictionary lookup, which is one predecessor query on short keys};
\draw[arr] (bottom) -- node[lab]{find the right block} (P);
\draw[arr] (P) -- node[lab]{at each node on the path} (route);
\draw[arr] (route) -- node[lab]{at each step of the search} (E);
\draw[arr, dashed] (E.east) -- ++(0.9,0) |- node[pos=0.25, right, font=\footnotesize, align=left]{recursive call\\ on a much\\ smaller instance} (P.east);
\end{tikzpicture}
\caption{How the pieces fit together. A search in the tree asks membership questions, which are answered by dictionaries whose lookups are searches in much smaller trees of the same kind.}
\label{fig:structure}
\end{figure}

This subsection explains the $O((\log \log n)^{1 + o(1)})$ construction from \cref{thm:upper} informally. Throughout, we write $L = \lg\lg n$. We first describe where the previous bound of $O(L^2/\lg L)$ comes from, then the main ideas needed to improve the bound, and finally how the pieces fit together. \Cref{fig:structure} summarizes the high-level structure of the algorithm.

\hd{The starting point: exponential search trees.}
Andersson and Thorup's exponential search trees~\cite{And96,AT00,AT07} reduce the dynamic problem to a static one. Suppose that a static search structure on $d$ keys can be built in time and space polynomial in $d$ and answers queries in time $S(d)$. Then a dynamic set of $n$ keys can be maintained in linear space with time $T(n)$ per operation, where
\[
  T(n) \le T(n^{1-\epsilon}) + O(S(n))
\]
for a constant $\epsilon > 0$ that depends on the polynomial~\cite[Theorem~1]{AT07}. The recursion has $O(\lg\lg n) = O(L)$ levels, so dynamization costs up to a factor of $O(L)$ over the static bound. (If $S(d)$ grows polynomially in $\lg d$, the terms decrease geometrically and nothing is lost.)

The reduction uses a search tree in which subtree sizes shrink quickly from one level to the next: a node whose subtree holds about $s$ keys has about $s^{\epsilon}$ children, whose subtrees hold about $s^{1-\epsilon}$ keys each. So the tree has depth $O(L)$. Each node stores the smallest key of each of its children, called the node's \emph{separators}, in a static search structure of its own, and a query must find where its key falls among the separators of every node on its path. The point of this arrangement is that a node's separators change rarely. A node gains a new separator only when one of its children splits, which happens only after about $s^{1-\epsilon}$ insertions below that child, while the node has only about $s^{\epsilon}$ separators. So the node can afford to rebuild its static structure from scratch, in time polynomial in its number of separators, whenever a separator is added. 

Note that the static structure must answer predecessor and successor queries among the separators. One way to implement a node is to have queries search for the longest prefix of the query key that is also a prefix of some separator. Knowing that prefix, together with the smallest and largest separators that start with it, locates the query. The longest matching prefix is found by binary search over prefix lengths, which takes about $L$ steps, and each step asks whether a given prefix of the query occurs as a prefix of some separator. A static dictionary answers each such question in constant time, so searching inside a node takes about $L$ time, and a more careful static structure of Beame and Fich~\cite{BF02} reduces this to about $L/\lg L$. This static bound depends on the universe rather than on the number of keys, so it does not shrink as the nodes get smaller, and the $O(L)$ levels of the recursion multiply it, for a total of $O(L^2/\lg L)$.

The bottleneck is the factor of $O(L)$ that the reduction pays for the depth of the tree. Making the tree shallower requires larger jumps in size between levels, so that a node has far more separators than the number of insertions between consecutive changes to them. Thus the node can no longer rebuild a static dictionary after every change, and its queries must be answered by a dictionary that supports insertions quickly. The main contribution in our construction is an approach for building such a dictionary. 

\hd{Two problems that reduce to each other.}
Our construction is organized around two problems in which insertions are permitted to be varying degrees of slow.
\begin{itemize}
  \item \emph{Predecessor search with slow insertions.} Maintain up to $N$ keys of $\ell$ bits, where an insertion may take time about $2^b$, and answer predecessor and successor queries. We call $b$ the \emph{insertion budget}, and we call such a structure $\cP(N,\ell,b)$ (\cref{sec:P}). Its query cost is about $J$, up to a slowly growing factor, where $J = \ceil{\lg(\ell/b)}$ is the \emph{induction parameter}; for the original problem, $J$ is about $L$.
  \item \emph{Membership with slow insertions.} Maintain up to $M$ keys of $w$ bits, where an insertion may take time about $2^{b'}$ (insertion budget $b'$), and answer membership queries. We call such a structure $\cE(M,b')$ (\cref{thm:shorten}). The goal is a lookup cost of about $\lg((\lg M)/b')$, up to a slowly growing factor, no matter how large $w$ is.
\end{itemize}

The first idea below reduces membership to predecessor search on short keys, with induction parameter only about $\lg((\lg M)/b')$. This is a constant when $\lg M = O(b')$, that is, when an insertion may take time $M^{\Omega(1)}$. The second idea reduces predecessor search to a search tree with huge nodes. Inside each node, the search asks membership questions, and the second idea arranges that most of them go to dictionaries in which $(\lg M)/b'$ is a small constant, and only a few go to dictionaries in which it is larger. As a result, every recursive call made in one round trip through the two reductions has an induction parameter smaller than $J$ by a factor of $2^{\Omega(\sqrt{\lg J\,\lg\lg J})}$ (\cref{sec:balancing}). So we can bound the query time by strong induction on $J$, using a direct construction from static dictionaries as the base case once $J$ is a constant (\cref{fig:structure}).

\hd{First idea: membership questions on short keys (\cref{sec:shortening}).}
The first idea solves the membership problem $\cE(M,b')$ with a single predecessor query in a smaller copy of our ordered structure. The natural way to do this stores the keys themselves in $\cP(M,w,b')$. The difficulty is the cost of that query, which grows with the induction parameter $\lg(w/b')$. The instances of $\cE(M,b')$ that arise in our data structure hold prefixes of the keys in a node, and in nodes near the bottom of the tree their insertion budget $b'$ is only about the budget $b$ of the original structure. So their induction parameter would be about as large as the original one, and the recursion would make no progress.

Our first idea keeps this approach, a predecessor query in a smaller copy of our structure, but queries strings that are much shorter than the stored keys. We shorten the keys because the insertion budget of a dictionary is fixed by how rarely the dictionary changes, so the only way to make the ratio of the key length to $b'$ small is to make the keys shorter. In principle, about $\lg M$ bits suffice to tell $M$ keys apart, for example by a one-to-one hash function, and doing this deterministically while keys keep arriving costs a factor of about $(\lg M)/b'$ more. The dictionary does not store the keys themselves in the smaller copy of our structure. Instead, it stores for each key a string of hash values, one of $O(\lg M)$ bits for each of about $(\lg M)/b'$ groups of keys (described next), so these strings have about $((\lg M)/b')\lg M$ bits, which depends only on $M$ and $b'$ and not on the word length $w$. So the recursive query has induction parameter $O(\lg((\lg M)/b'))$, which is a constant when $\lg M = O(b')$. The second idea below arranges for most membership questions to be asked of such dictionaries.

To build this dictionary, we split the keys by insertion time into about $(\lg M)/b'$ groups, whose sizes grow by a factor of $R = 2^{b'}$ from the newest group to the oldest, and rebuild a group whenever it grows, as in the logarithmic method~\cite{BS80} with base $R$ instead of $2$; the rebuilds are carried out in the background, so that insertions are fast in the worst case. Each group gets a hash function that is one-to-one on the group and has $O(\lg M)$ output bits. A key is stored as the string of its hash values under the functions of all groups, from the oldest group down to its own. A lookup forms the string of the query key's hash values under the functions of \emph{all} groups. This string usually does not equal any stored string, because the stored string of a key stops at the key's own group, and we do not know in advance which group the query key belongs to. What we need instead is the longest stored string that is a prefix of the query string. Strings that share a prefix are contiguous in sorted order, so the predecessor and successor of the query string among the stored strings include one that shares the longest common prefix with it, and a pointer stored with that string leads to the longest stored string that is a prefix of the query string. This is why a lookup takes a single predecessor query rather than one exact lookup for each possible group. For this to identify the right key, the function of a new group must also separate its keys from the older keys they collide with under the older groups' functions. Each key collides with at most one key of each older group, so the new function has to be one-to-one on only about $(\lg M)/b'$ times as many keys as the group has, and building it takes time proportional to the size of the group, up to factors polynomial in $w$, rather than to the total number of keys.

The real difficulty is speed. Forming the query string means evaluating about $(\lg M)/b'$ hash functions, one per group, and doing so one at a time would cost that much per lookup. Instead, we compute the whole string, for all groups together, in constant time. We choose the hash functions so that each has a description of only $O(\lg M\cdot\lg w)$ bits, and we pack the descriptions of all current functions into a fraction of a word. We then split the query key into a constant number of pieces, and a precomputed global table, indexed by one piece of the key and by the packed descriptions, returns that piece's contribution to the hash values of all groups at once. Since $w = O(\lg n)$, we can make the pieces and the packed descriptions short enough that the table has only $o(n)$ entries. We use this packing when $w$ is at least a large constant times $((\lg M)/b')^3\lg M$, which guarantees that the descriptions fit. When $w$ is smaller, the keys themselves are short enough, and the dictionary stores them directly instead of their strings. So in all cases, the recursive predecessor queries are on strings of at most about $((\lg M)/b')^3\lg M$ bits, which is the bound in \cref{thm:shorten}.

\hd{Second idea, part one: using huge nodes.}
The second idea starts by making the tree much shallower. On its own, this does not help, and the reason motivates part two of the idea. Going down one level, the subtree size now shrinks from $s$ to $r$, where $\lg s$ may be as large as $2^{D/2}\lg r$ for a parameter $D$, so the tree has only about $L/D$ levels. As explained above, a node's separators now change too often for it to rebuild a static structure, so the membership questions of the binary search inside a node must be answered by instances of $\cE(M,b')$. Such an instance holds up to $s$ prefixes and may spend only time about $r^{O(1)}$ per insertion, so $M \approx s$ and $b' \approx \lg r$. Thus $(\lg M)/b' \approx (\lg s)/(\lg r)$ can be as large as $2^{D/2}$, and each membership question is a lookup in such an instance, which by the first idea is a single predecessor query costing about $\lg((\lg M)/b') \approx D/2$, times a slowly growing factor. A plain binary search over the roughly $L$ prefix lengths then costs about $L \cdot D$ per node, and the total, $(L/D)\cdot L\cdot D = L^2$, is no better than for exponential search trees. To gain, most questions must cost much less than $D$.

\hd{Second idea, part two: organizing prefixes by popularity levels (\cref{sec:thresholds}).}
This is the key technical idea of our upper bound. We change how each node is implemented so that, rather than storing one dictionary for each prefix length of all the prefixes of that length, it uses the following more nuanced structure based on the ``popularity'' of each prefix. The \emph{popularity} $\mu(P)$ of a prefix $P$ is the number of separators of the node that start with $P$. We use $D$ thresholds $\tau_0 = 1$, $\tau_1 = r$, and $\tau_{i+1} = \tau_i^2$ for $i \ge 1$, and say that $P$ is at \emph{level} $i$ if $\tau_i \le \mu(P) < \tau_{i+1}$. For every prefix $P$ that occurs in the node, every length $j$ longer than $P$, and every level $i$, we keep a separate dictionary $\cE_{P,j,i}$, which contains the extensions of $P$ of length $j$ whose popularity is at least $\tau_i$.

These dictionaries are used to answer what we call \emph{gap queries}. Suppose that the search has already confirmed a prefix $P$ of the query at level $i + k$. A gap query with gap $k$ asks whether the prefix $Q$ of the query of some length $j$ longer than $P$ is still above level $i$, that is, whether the level has dropped by fewer than $k$. This is just a lookup of $Q$ in $\cE_{P,j,i+1}$, and critically, one can argue that the cost of this lookup is actually just roughly proportional to $k$. This point is somewhat subtle, and follows from the following two observations: 
\begin{itemize}
  \item \emph{The budget grows with the level.} An extension of $P$ enters $\cE_{P,j,i+1}$ only once at least $\tau_{i+1}$ separators share it as a prefix. These separators can collectively pay for its insertion, which allows $\cE_{P,j,i+1}$ an insertion budget $b'$ of about $\lg\tau_{i+1}$.
  \item \emph{The size is bounded by the level of $P$.} $\cE_{P,j,i+1}$ contains only extensions of $P$, and $P$ is at level $i + k$. So the number $M$ of entries in $\cE_{P,j,i+1}$ satisfies $M \le \mu(P) < \tau_{i+k+1}$. 
\end{itemize}
Recall that a lookup in an instance of $\cE(M,b')$ takes time about $\lg((\lg M)/b')$, up to a slowly growing factor. For $\cE_{P,j,i+1}$, the ratio $(\lg M)/b'$ is at most about $(\lg\tau_{i+k+1})/(\lg\tau_{i+1}) = 2^k$, because the thresholds square from one level to the next. So a gap query with gap $k$ takes time about $k$, regardless of $i$ and of the size of the node. Critically, the data structure is set up so that gap queries are cheap for small gaps, and their cost grows roughly linearly with the gap. This is the key feature that makes this popularity-based layout useful to us.

The ability to perform gap queries in this way creates an opportunity: by performing a clever sequence of gap queries, most of them with small gaps, we can find the longest matching prefix of the query in a node at a total cost of about $L + D\lg D$, rather than the $L\cdot D$ of a plain binary search, which uses gap $D$ at every step. We capture the problem of how to perform these gap queries efficiently as an independent algorithmic problem, called the monotone rank search problem, which we discuss next.

\hd{Monotone rank search (\cref{sec:warmup}).}
Searching inside a node is now the following problem. The positions are the prefix lengths we search over, and binary search over them takes about $L$ steps. The \emph{rank} of a position is the number of thresholds $\tau_0, \tau_1, \dots$ that the popularity of the query's prefix of that length reaches, that is, the level of that prefix plus one, or $0$ if the prefix does not occur in the node. Longer prefixes are never more popular, so the rank never increases, and the longest matching prefix is the last position of positive rank. From a position whose rank we know, a gap query with gap $k$ asks whether the rank at a later position has dropped by fewer than $k$, at a cost of about $k$. Plain binary search asks ``is the rank still positive?'' at every step, at a cost of up to $D$ per step, for a total of about $L\cdot D$. \Cref{thm:rank} shows that the answer can be found at a cost of about $L + D\lg D$, again up to slowly growing factors.

The algorithm mixes cheap and expensive questions. Its halving steps, which make up most of the work, ask only the cheapest question, ``has the rank dropped at all?'', that is, $k = 1$. An answer of ``no'' is reliable. An answer of ``yes'' can mislead the search, because the rank may have dropped only slightly, and the answer may lie further to the right. So, between halving steps, the algorithm also asks more expensive questions: it rechecks the current right end of its search interval with larger $k$, using larger $k$ for points on which more halving steps depend, up to $k = D$, which certifies that the rank there is $0$. As long as the rank does not drop, these checks follow the pattern of a binary counter: for a batch size $B$ of about $\lg D$, the algorithm makes one check with $k = 2^i$ after every $B\cdot 2^{i-1}$ halving steps, at a cost of about $2^i$. So checks with $k = 2^i$ are rarer by a factor of about $2^i$ than halving steps, each of the $\lg D$ values of $k$ costs about the same in total, and with $B$ about $\lg D$ all checks together cost about as much as the halving steps themselves. A mistake is discovered only when the search moves to the right of a point that it had checked with some $k$, and such a move lowers the rank by at least a constant fraction of $k$. Since the rank drops by at most $D$ in total, the work wasted on mistakes, including checks that must be repeated after a drop, is about $D\lg D$ in total. This gives the total cost of about $L + D\lg D$.

\hd{Putting it together.}
\Cref{fig:structure} shows how the pieces fit together, from top to bottom. To obtain linear space, the keys are divided into blocks of consecutive keys, and only the first key of each block is stored in a search tree with huge nodes. A query first descends this tree to find the block that contains its answer, and then searches inside that block. The tree has about $L/D$ levels. Inside each node on the path, the query finds the longest matching prefix by monotone rank search, and each step of that search is a gap query, that is, a lookup in one of the dictionaries $\cE_{P,j,i}$. By the first idea, such a lookup is a single predecessor query on short keys, which is answered by a much smaller search tree of the same kind. This is where the recursion happens (the dashed arrow in the figure).

A query visits about $L/D$ nodes and spends about $L + D\lg D$ in each, for a total of about $L^2/D + L\lg D$. Choosing $D$ slightly smaller than $L$ makes the total $L^{1+o(1)}$. The term $o(1)$ accounts for the slowly growing factors, which are the costs of the recursive calls inside the dictionaries, and for the factor $\lg D$. Formally, we prove a query time of $A\cdot J\cdot G(J)$ by induction on a parameter $J$ that measures the key length relative to the insertion budget; for the top-level structure $J$ is about $L$, and $G(J) = J^{o(1)}$ (\cref{sec:framework}).

\hd{Linear space and worst-case time (\cref{sec:worstcase,sec:linear}).}
The structure above uses more than linear space and has slow insertions, so we use it only as an index on a small fraction of the keys. We divide the keys into blocks of about $2^{16b}$ consecutive keys, for a parameter $b$, store each block in a simple structure, and insert only the first key of each block into the index. For the balanced bound we take $b$ about $L\cdot G(L)$ and store blocks in 2--3 trees; for the asymmetric bound we take $b$ about $\varepsilon\lg n$, which makes $J$ a constant, and store each block as a static dictionary that is rebuilt on every insertion. Inside the dictionaries, each group is prepared in the background, two rebuild periods before it is needed. The remaining slow maintenance work, namely moving prefixes to higher popularity levels, splitting nodes, and splitting blocks, is spread over many insertions by a single scheduling lemma, a variant of the cup game of Dietz and Sleator~\cite{DS87}. A long update becomes visible to queries all at once, by switching a version counter, and a node that splits while its children are also splitting copies its children's first keys and then replays the changes that happened in the meantime.

\subsection{The lower bound}\label{sec:ov-lower}

This subsection sketches the proof of \cref{thm:main} (the same argument yields the trade-off \cref{thm:tradeoff}). To keep the exposition simple, we initially work in a clean worst-case setting where every query to a key $u$ uses a fixed decision-tree $\mathcal{T}_u$ of depth $d$ (and is read-only, meaning that the query does not edit the data structure), and where every insertion changes at most $T$ memory cells in the worst case. 

\subsubsection{The game}\label{sec:ov-game}

We begin by overviewing the high-level approach taken in \cite{YZ26}.

One can view the task of constructing an adversarial input sequence as a game between an \emph{adversary}, which inserts new keys from~$U$ one at a time, and a \emph{player}, which stands for the data structure. The player outputs an initial memory; then, in each round, the adversary chooses a new key after seeing all past memories, and the player responds with a new memory~$M$. The adversary may insert at most $n$ keys. The player pays one unit for each memory cell changed between consecutive memories and has unlimited computation. Under our worst-case simplification, the player \emph{loses} if its memory ever answers some tree $\cT_u$ incorrectly or if any insertion changes more than $T$ cells (in the full amortized game, the budget is $Tn$ cells over all insertions); otherwise the player \emph{survives}. An adversary strategy \emph{wins} if every player loses against it.

The high-level approach in \cite{YZ26} is to construct a strategy for the adversary using induction on the number of probes $d$ made by queries (i.e., the depth of the query tree). To make this induction clean, the authors augment the game in three ways, each of which makes the adversary's task only harder:
\begin{itemize}[leftmargin=1.5em]
\item \emph{Free advice.} The player's \emph{state} is a pair $(M,v)$ of a memory~$M$ and a $B$-bit \emph{advice string}~$v$ that the player may change for free after each insertion, and the lookup trees $\cT_{v,u}$ may depend on~$v$. Advice lets the induction give a simulated player extra information---such as the contents of a few cells---without the player having to pay memory probes.
\item \emph{Active keys and density.} Each advice string~$v$ specifies an \emph{active set} $E_v \subseteq U$ of size at least $\rho|U|$, and only keys in $E_v$ need to be answered (this is helpful for the induction step since removing a probe typically succeeds only for a fraction of the universe). Smaller \emph{density}~$\rho$ makes the game easier for the player. To cleanly absorb factors of the word length~$w$, the update budget~$T$, and lower-order constants, we fix a single large base~$\beta$ (larger than $w$, $T$, and the recursion parameters; see \cref{lem:main}), write $\rho = \beta^{-x}$, and call $x$ the \emph{density exponent}. (In~\cite[Theorem~5.1]{YZ26}, the same role is played by the slack~$s$.)
\item \emph{One-sided validity.} A state $(M,v)$ is \emph{valid} for the current key set~$X$ if every active key in~$X$ is accepted ($\cT_{v,u}(M) = 1$) and the total number of accepted active keys is bounded (initially at most~$n$, but growing mildly during the induction). Note that allowing false positives while capping total accepted keys makes validity \emph{downward closed}: a state valid for $X$ is valid for every subset of~$X$.
\end{itemize}

\hd{Inductive simulation and the win--win structure.}
Both~\cite{YZ26} and our proof build a winning adversary strategy by induction on smaller games: assuming for a contradiction that a \emph{real player} survives at depth~$h$, one uses it to simulate a depth-$(h-1)$ \emph{simulated player} and feeds the simulated player to the inductively given depth-$(h-1)$ adversary, which must then force the real player over its insertion-cost budget. The twist is that free advice lets the real player dodge any fixed simulation, so converting depth~$h$ to depth~$h-1$ cannot be done statically in one shot. Instead, the conversion itself uses the induction hypothesis in a \emph{win--win} manner (\cref{sec:ov-yz}): whenever the real player temporarily behaves like a depth-$(h-1)$ structure, the adversary attacks it directly with an \emph{inner} depth-$(h-1)$ sequence to force it either to pay heavily or to change its behavior; once it has changed behavior enough times at low cost, the adversary combines those changes into a single step of an \emph{outer} depth-$(h-1)$ simulated player, and defeats that simulated player with an \emph{outer} depth-$(h-1)$ adversary. (In our extension of the lower bound, we will also invoke the induction hypothesis on \emph{same-depth} games of higher density, but we will come back to this later on.)

\hd{Goal of the induction.}
Quantitatively, the induction proves that the adversary wins at depth~$h$ and density exponent~$x$ whenever the number of allowed insertions~$m$, which we call the \emph{horizon}, exceeds the advice length by a factor of $\beta^{F_h(x)}$, i.e., $m \ge B\cdot\beta^{F_h(x)}$, for a specific function $F_h(x)$ which we call the \emph{index function}. At the root of the induction ($h = d$, $B = 1$, $x = 0$, $m \approx n$), the induction requires roughly $F_d(0) \le \lg n$. The growth of the root index with~$d$ governs what lower bound one can obtain: it is $2^{2^{\Theta(d)}}$ in~\cite{YZ26} (see \cref{sec:ov-yz}), which allows only $d = \Theta(\lg\lg\lg n)$, whereas our $F_d(0) = 2^{O(d\lg d)}$ constructions will allow $d = \Theta(\lg\lg n/\lg\lg\lg n)$.

\subsubsection{The pin--chase--replay framework and why the exponent squares}\label{sec:ov-yz}

We next describe (a slight simplification of) the induction argument used by \cite{YZ26} in more detail, and discuss why their root index is forced to grow at a rate of $2^{2^{\Omega(d)}}$. As noted earlier, their induction step reduces from a game of query depth $h$ to a game of depth $h - 1$, and it does so in one of two ways, reducing a depth-$h$ player either to what we call an \emph{outer} depth-$(h - 1)$ player, or to an \emph{inner} depth-$(h - 1)$ player. 

Fix a depth $h \ge 1$ and density $\rho = \beta^{-x}$, and suppose a real player survives the depth-$h$ game. Under advice~$v$, each active key $u \in E_v$ begins its lookup by reading a single cell $\pi_v(u)$, its \emph{first probe}; if the content of $\pi_v(u)$ were in the advice, $u$ would need only $h-1$ probes. So, unless the first probes of the active keys vary substantially with the advice, a depth-$h$ player effectively behaves like a depth-$(h-1)$ player.


Exploiting this observation, we attempt to translate any state $(M,v)$ of the real player into a state of an \emph{outer} depth-$(h-1)$ player as follows. Starting from~$M$, we run a \emph{virtual chase}, a hypothetical sequence of insertions (chosen adaptively via the induction hypothesis, as described below), in which we ``chase'' the player between ``snapshots''. A snapshot records the state of the advice at a given moment, and the player ``escapes'' a snapshot whenever, under the current advice, many active keys have a first probe that differs from all earlier snapshots. Whenever the player escapes a snapshot, we create a new snapshot, and so on. It turns out these snapshots put us in a win--win situation: If there is ever a long period in which no new snapshots get created, then we can force the real player to behave like an \emph{inner} depth-$(h-1)$ player; and, otherwise, if there are many snapshots created over time, then we can encode information about all of them into an advice, and use that advice to turn the player into an \emph{outer} depth-$(h - 1)$ player. 

\begin{itemize}[leftmargin=1.5em]
\item \emph{The Pinning Attack: If there is a long period without a snapshot, we perform the inner inductive step.} Suppose the real player goes for a substantial period of time without escaping a snapshot, meaning that throughout the period, a substantial fraction of active keys reuse first probes that have already appeared in previously recorded snapshots (we then say that the player \emph{follows} the snapshot list). Because the active keys' first probes overlap with those of the snapshots, one can choose a small set of cells~$Q$ (depending only on previous snapshots) such that the player necessarily has many active keys whose first probe lands in~$Q$. Putting the contents of~$Q$ into the advice eliminates the first probe on those keys, turning the real player into a depth-$(h-1)$ player which can be attacked with an inner depth-$(h - 1)$ adversary. 

\emph{How this affects the parameters.} If a chase runs until many keys have $r$ distinct first probes (up to $r$ snapshots in~\cite{YZ26}, or $R \approx r/\rho$ snapshots in ours), $Q$ must cover all snapshots simultaneously, which causes the pinning attack to lose a $\mathrm{poly}(1/r)$ factor in density---adding $\Theta(\log_\beta r)$ to the density exponent of the inner game.

\item \emph{The Replay Attack: If there are many snapshots, we can replay them to create an outer depth-$(h-1)$ game.} Conversely, once the real player has escaped snapshots enough times (roughly $r$ times for some $r$), it must be that many keys have probed at least $r$ distinct cells as their first probe across the snapshots. In this case, we actually don't perform the hypothetical sequence of insertions that create the snapshots at all---instead, we use the snapshots to create an advice that can help answer queries at the \emph{beginning} of the chase.

Sample a random $\approx 1/r$ fraction of cells~$Z$, and construct a new advice that contains both the contents of the cells $Z$, and a transcript of all cell-edits and snapshots that would have occurred had we performed the hypothetical chase insertion sequence (the chase is short, so under worst-case update cost~$T$ it makes at most some small number~$D$ of cell-edits). This advice allows the current player to skip the first probe for any query whose first probe lands in $Z$ in \emph{at least one} snapshot. In particular, the player can use the advice to \emph{simulate} the state of the data structure at that snapshot and perform probes in that simulated state; critically, downward-closed validity ensures the answer remains valid for the key set at the start of the chase. 

Each key with $r$ distinct first probes hits~$Z$ in some snapshot with constant probability, so this advice allows many keys to skip their first probe. By rebuilding this advice using the same process after each insertion (or, performing a Pinning Attack if it is ever impossible to do so), we can simulate an outer depth-$(h-1)$ player, which we can then attack inductively. 

\emph{How this affects the parameters.} Because the replay advice must describe roughly a $1/r$ fraction of cells, fitting it into the outer depth-$(h-1)$ advice budget forces $r$ to be at least as large as the factor by which the outer depth-$(h-1)$ game shrinks advice at its density~$\rho_\rep$.
\end{itemize}

\hd{Why the induction exponent squares in~\cite{YZ26}.}
Recall from \cref{sec:ov-game} that the induction wins at depth~$h$ and density exponent~$x$ whenever the advice length is at most $m/\beta^{F_h(x)}$. In~\cite{YZ26}, the index takes the simple linear form $F_h(x) = b_h x$ (for $x \ge 1$; the root uses $x = 1$, so it requires $b_d \le \lg n$), and the replay game runs at roughly the same density as the input, $\rho_\rep = \rho/3 \approx \beta^{-x}$ (density exponent~$\approx x$). Plugging this into the two black-box interfaces composes $F_{h-1}$ with itself:
\begin{enumerate}[leftmargin=1.8em]
\item \emph{Replay forces $\log_\beta r$ to grow linearly in~$x$.} Since the outer depth-$(h-1)$ game has density exponent~$\approx x$, its advice budget is $m/\beta^{b_{h-1}x}$, which forces $\log_\beta r = \Omega(b_{h-1}x)$.
\item \emph{Pinning passes $\log_\beta r$ into the inner density.} By the pinning interface, the inner depth-$(h-1)$ game has density exponent $x' = x + \Theta(\log_\beta r) = \Theta(b_{h-1}x)$. (In~\cite{YZ26}, $\rho_\pin \approx \rho/r^3$, but any $\mathrm{poly}(1/r)$ loss yields the same $x' = \Theta(b_{h-1}x)$.)
\item \emph{Applying depth $h-1$ to the inner game squares~$b_{h-1}$.} Evaluating $F_{h-1}$ at~$x'$ yields an index of
\[
  F_{h-1}(x') \;=\; b_{h-1}x' \;=\; \Theta(b_{h-1}^2)\,x.
\]
Since the pinned advice contains the original advice, we need $b_h = \Omega(b_{h-1}^2)$ (indeed, $b_h = 40b_{h-1}^2$ in~\cite{YZ26}). Thus $b_d = 2^{2^{\Theta(d)}}$, and $b_d \le \lg n$ allows only $d = \Theta(\lg\lg\lg n)$.
\end{enumerate}

\subsubsection{Our approach: stronger replay and same-depth recursion}\label{sec:ov-ours}

In the bottleneck of \cref{sec:ov-yz}, pinning itself only shifts the density exponent additively by $O(\log_\beta r)$; the squaring happens solely because the replay density---and hence $\log_\beta r$---depends on~$x$. Our approach breaks this loop by \emph{strengthening the replay condition} so that its density no longer depends on~$x$, and then closing the resulting gap between Pinning and Replay using a \emph{new same-depth inductive module}.

\hd{Stronger replay.}
Recall from \cref{sec:ov-yz} that Replay covers the set~$W$ of keys that have already probed at least $r$ distinct cells as their first probe across the recorded snapshots. In~\cite{YZ26}, a chase stops as soon as $W$ reaches density $\Theta(\rho) = \Theta(\beta^{-x})$. We instead impose a stricter stopping condition: a chase completes only when $W$ reaches density $\tau = \Theta(\beta^{-y})$, where
\[
  y \;=\; \min(x,\, y^*)
\]
is capped at a threshold~$y^*$ depending only on depth~$h-1$ (not on~$x$). When the chase completes, Replay's random $\approx 1/r$ sample covers at least half of~$W$, yielding an outer depth-$(h-1)$ replay game of density $\Theta(\tau) = \Theta(\beta^{-y})$---density exponent $y + O(1)$. Once $x \ge y^*$, both the replay index $f = F_{h-1}(y + O(1))$ and the required threshold $r = \beta^{f + O(1)}$ are independent of~$x$. Each new snapshot contributes fresh first probes on $\Omega(\rho)$ keys outside~$W$, so a chase has at most $R = O(r/\rho)$ snapshots, and pinning shifts the density exponent only additively to $x' = x + f + O(1)$. Writing the index in affine form $F_h(x) = a_h + b_hx$ (with $y^* = a_{h-1} + O(b_{h-1})$), the $x$-independent shift is absorbed into the intercept~$a_h$: the slope grows only by an additive constant instead of squaring, while the intercept grows only by a factor of $O(b_{h-1}^2)$.

\hd{The gap: hiding in $W$.}
Strengthening the replay condition, however, breaks the old two-way win--win: a player can now stall in an intermediate regime where \emph{neither Pinning, nor a new snapshot, nor Replay is triggered}. Worse, this gap appears dauntingly wide. Replay waits until $W$ reaches density~$\tau$, whereas the player's active set~$E_v$ only needs density~$\rho$. When $x > y^*$, the target density~$\tau$ can be larger than~$\rho$ by an arbitrarily huge factor $\beta^{x-y}$. As soon as $W$ grows past~$\rho$ while still remaining below~$\tau$, the set~$W$ is far denser than any active set, giving the player ample room to \emph{hide} almost all of its active keys inside~$W$: Replay is not triggered (since $W$ has density below~$\tau$), Pinning need not apply (it does not have to reuse snapshot first probes), and recording a new snapshot makes no progress (since its active keys are already in~$W$). At first glance, forcing~$W$ to grow all the way from~$\rho$ to $\tau \gg \rho$ while the player can hide inside~$W$ seems impossible.

\hd{Closing the gap: same-depth recursion.}
Surprisingly, this gap can be closed by adding a new inductive module---which we call the \emph{hiding game}---that invokes the induction hypothesis at the \emph{same} depth~$h$ rather than depth~$h-1$. The key observation is that hiding is not free, precisely because $W$ is still small (its density is below~$\tau$). If a constant fraction of the player's active keys lie inside~$W$, then conditioned on~$W$ those active keys have density at least
\[
  \frac{\Omega(\rho)}{\tau} \;=\; \Omega\bigl(\beta^{-(x-y)}\bigr),
\]
a factor of about $\beta^y$ denser than before. Restricting to~$W$ thus turns the hiding player itself (with unchanged states) into a player at the \emph{same} depth~$h$ with density exponent about $x - y < x$. Its index drops by $b_h y$, which exceeds the chase overhead $f + O(1)$ (this is how $y^* = a_{h-1} + O(b_{h-1})$ is chosen), so the induction hypothesis applies directly. Supporting these same-depth calls requires only two standard adjustments to the game of \cref{sec:ov-game}: inducting on $F_h(x)$ rather than on depth~$h$ alone, and generalizing uniform density to an arbitrary probability measure~$\mu$ on~$U$ (initially uniform) so that restricting to~$W$ simply conditions~$\mu$ on~$W$. Whenever the player hides inside~$W$, the adversary attacks it with a winning strategy for this denser same-depth hiding game.

\subsubsection{Implementing hiding games: binary decomposition and interleaving}\label{sec:ov-blocks}

Two difficulties remain in implementing the hiding game. After addressing them, we lift the worst-case assumption on updates and account for the insertions of all subgames.

\hd{Handling a growing set $W$ via binary decomposition.}
A game must be played on a fixed measure, yet $W$ grows throughout a chase. Moreover, the smaller the part of~$W$ that a hiding player concentrates on, the denser it becomes---so a small piece of~$W$ deserves only a small horizon, even though a chase may create many small pieces over time. We therefore decompose the measure of~$W$, as it arrives, into fixed \emph{blocks} using a binary counter. Each block has a \emph{level} $j \in \{1,\dots,J\}$ and fixed measure $\tau 2^{-j}$, down to $\tau 2^{-J} = \Theta(\rho)$, plus a negligible remainder of measure $\ll \rho$. (If $x \le y^*$, then $\tau = \Theta(\rho)$ is too small for the player to hide in~$W$, and there are no blocks.) At any time there is at most one live block per level; whenever a second block of level~$j$ arrives, the two merge into one block of level~$j-1$.

Since $\sum_{j \ge 1} 2^{-j/2} = O(1)$, a hiding player must place active keys of measure $\Omega(\rho 2^{-j/2})$ on some live level-$j$ block. Relative to that block, its density is $\Omega(\beta^{-(x-y)} 2^{j/2})$---an extra factor of $2^{j/2}$ on top of $\beta^{-(x-y)}$. A chase creates fewer than $2^j$ blocks of level~$j$. We give the hiding game on each level-$j$ block---called a \emph{block game}---a horizon of $\mbar/4^j$, where $\mbar = m/\beta^{f + O(1)}$ is the horizon of one chase (the factor $\beta^{f + O(1)}$ is the chase overhead of \cref{sec:ov-ours}); the horizons of all block games in a chase then total $O(\mbar)$. The factor-$4^j$ drop in the horizon of a level-$j$ block game is paid for by its $2^{j/2}$ density gain, which shrinks the required horizon by a factor of $2^{\Omega(b_h j)} \gg 4^j$, since $b_h$ is at least a large enough constant.

\hd{Interleaving hiding games and pinning via suspension.}
After a single insertion of a block game, the player can freely change its advice so that this block game no longer applies: it may switch to another block, follow the snapshot list (triggering pinning), or produce a new snapshot. We therefore keep all live subgames---one block game per live block together with the \emph{pinned game} of the current snapshot list (the inner depth-$(h-1)$ game of \cref{sec:ov-yz})---open simultaneously and interleave them along the same sequence of insertions. Each open subgame has requested a key and is waiting for the player's response. After each insertion, the player's new state determines which single subgame applies (either a block game it hides in, or the pinned game if it follows the snapshot list); only that subgame advances, receiving the current state and requesting its next key (which is answered immediately at zero cost if already inserted). All other open subgames are \emph{suspended}: they wait without seeing what happens in the meantime, and \emph{resume} whenever the player's state later fits them again. To a resumed subgame, it looks as if the player had answered immediately. This is sound for two reasons:
\begin{itemize}[leftmargin=1.5em]
\item Because validity is downward closed, the current state is valid for the keys that the resumed subgame knows about, even though other subgames have inserted additional keys in the meantime.
\item The resumed subgame charges the player for the cells in which the current memory differs from the last memory that this subgame saw; by the triangle inequality, this is at most the number of cells that the player actually changed in between.
\end{itemize}
Thus every subgame sees a legal play of its own game against a player that never outputs an invalid state.

\hd{From worst-case to amortized updates: abandoning expensive chases.}
We now lift our initial worst-case update assumption to amortized updates (total cost at most $Tm$ over $m$ insertions), which is needed both for \cref{lem:cleaning} at the root and because suspended subgames may see many cells modified before resuming. With an amortized player, a virtual chase may occasionally exceed~$D = Tm/\beta^{f + O(1)}$ memory changes and become too costly to replay. When this happens, we \emph{abandon} the chase by committing its insertions permanently to the real game and starting a fresh chase from its end; since the real player's total budget is $Tm$, at most $Tm/D = \beta^{f + O(1)}$ chases are ever abandoned. Completed chases, by contrast, remain purely virtual and are discarded once their replayed state is extracted.

\hd{Accounting for all subgames.}
By induction, each subgame's adversary wins against every player. We play every subgame with update budget~$T'$ per insertion. Since our real player never outputs invalid states, a subgame can be won only by forcing the real player to change more than $T'$ times its horizon many cells during its lifetime. Along the committed history plus the single active chase, we arrange the subgames on $J+1$ \emph{tracks} (one per block level and one for pinned games), with at most one live subgame per track at any time. Subgames won on the same track therefore have disjoint lifetimes, so choosing $T' = \Theta((J+1)T)$ ensures that the horizons of all won subgames total only a tiny constant fraction of~$m$. Subgames that are never won are charged to the chase in which they started, totaling $O(\mbar)$ per chase. Because completed chases are discarded, only the at most $Tm/D$ abandoned chases plus the single active chase appear; their unfinished subgames total $O((Tm/D)\,\mbar)$, which is $\ll m$ because we choose $D$ a factor $\beta^{\Omega(1)}$ larger than $T\mbar$. So together with the outer insertions, the real game stays well within its horizon of $m$ insertions.

\subsubsection{Two further ingredients}\label{sec:ov-more}

\hd{Weighted pinning.}
The base case requires the accepted keys (at most~$P$, initially $P = n$) to have negligible measure: we need $P\lambda \ll \rho$, where $\lambda$ is the largest measure of a single key, so recursive calls must not create very heavy keys. Followers reuse first probes from up to~$R$ snapshots. Since we may assume that every active set has measure less than~$2\rho$, all (key, snapshot) pairs have total measure $O(\rho R)$, while a follower's reused pairs have measure $\Omega(\rho)$. Choosing~$Q$ by sampling cells directly concentrates poorly when many keys share a first probe. Instead, we split the measure of the pairs at each cell into equal small pieces, sample pieces, and define a new measure $\mu_\pin$ on keys proportional to the sampled measure. Under $\mu_\pin$, every follower has density $\Omega(1/R)$, while the largest single-key weight~$\lambda$ grows by a factor of at most $(S/n)\beta^{O(F_d(0))}$, where $S$ is the number of memory cells. Block games make keys heavier too: conditioning on a block of measure $\Omega(\rho)$ multiplies~$\lambda$ by $O(1/\rho) \le \beta^{O(F_d(0))}$. Since every recursive call lowers the index, a chain of nested calls has at most $F_d(0)$ calls, and at most $d$ of them lower the depth. So it suffices that the universe can absorb a factor $\beta^{O(F_d(0))}$ per call and a factor $S/n$ per decrease in depth.

\hd{Replay without paying for the memory size.}
In deep recursive calls, the insertion budget $m$ can be much smaller than the number $S$ of cells, so the replay advice cannot list all roughly $S/r$ sampled cells. Instead, we hardwire into the replay game the initial memory~$M_*$ with which the real player starts the current game (fixed before any insertion is chosen). The advice then lists only the sampled cells whose content at the start~$M_G$ of the chase differs from~$M_*$. Between $M_*$ and $M_G$, the player changes at most $Tm$ cells in total, so only about $Tm/r$ sampled cells differ.

\subsubsection{The recurrence}\label{sec:ov-recurrence}

Each of the three recursive games---pinned, block, and replay---must have index smaller than $F_h(x)$ and a horizon large enough relative to its advice. \Cref{subsec:verify} checks these requirements, which reduce to the following:
\begin{itemize}[leftmargin=1.5em]
\item Pinned games require slope $b_h \ge b_{h-1} + O(1)$ and intercept $a_h = \Omega(b_{h-1}f)$, where $b_{h-1}f = O(a_{h-1}b_{h-1}^2)$.
\item Block games arise only when $x > y^*$, so that $y = y^* = a_{h-1} + O(b_{h-1})$. They require $b_h y \ge f + O(1)$, which holds once $b_h = b_{h-1} + \Theta(1)$ with a suitable constant step.
\item The replay game requires $F_h(x) \ge x + 2f + O(1)$, which follows from the first requirement.
\end{itemize}
Taking $b_h = b_{h-1} + \Theta(1) = \Theta(h)$ and $a_h = \Theta(b_{h-1}^2 a_{h-1}) = \Theta(h^2)\,a_{h-1}$ (with exact constants fixed in \cref{subsec:main-lemma}) yields root index
\[
  F_d(0) \;=\; a_d \;=\; 2^{O(d\lg d)},
\]
allowing $d = \Theta(\lg\lg n/\lg\lg\lg n)$. (If the slope $b_h$ also remained $O(1)$, one would get $a_d = 2^{O(d)}$ and $\Omega(\lg\lg n)$. Whether this is possible within this framework is open, but \cref{app:elimination} obtains $\Omega(\lg\lg n)$ by a different argument.) The three regimes are summarized below:
\begin{center}
\small
\renewcommand{\arraystretch}{1.2}
\begin{tabular}{@{}lccc@{}}
\toprule
Growth of $F_h(x) = a_h + b_hx$ & Root index & Depth $d$ handled & Lower bound \\
\midrule
$a_h = 0$, $b_h = \Theta(b_{h-1}^2)$, root at $x = 1$~\cite{YZ26} & $2^{2^{\Theta(d)}}$ & $\Theta(\lg\lg\lg n)$ & $\Omega(\lg\lg\lg n)$ \\
$b_h = b_{h-1} + O(1)$, $a_h = O(h^2)\,a_{h-1}$ (ours) & $2^{O(d\lg d)}$ & $\Theta(\lg\lg n/\lg\lg\lg n)$ & $\Omega(\lg\lg n/\lg\lg\lg n)$ \\
$b_h = O(1)$, $a_h = O(a_{h-1})$ (open; cf.\ \cref{app:elimination}) & $2^{O(d)}$ & $\Theta(\lg\lg n)$ & $\Omega(\lg\lg n)$ \\
\bottomrule
\end{tabular}
\end{center}

\section{Warm-Up: Monotone Rank Search}\label{sec:warmup}

Before introducing hash functions, prefixes, or word-level parallelism, we isolate the combinatorial search problem at the heart of the improvement. \Cref{sec:rank-problem} defines it and states our bound for it, \cref{thm:rank}. \Cref{sec:rank-intuition} develops the algorithm through the special case of unit fees, and \cref{sec:rank-algorithm,sec:rank-analysis} give and analyze the general algorithm that \cref{sec:thresholds} will invoke.

\subsection{The problem}\label{sec:rank-problem}

\begin{problem}[Monotone rank search]\label{prob:rank}
Let $N \ge 2$ and $D \ge 1$ be integers. A hidden non-increasing \emph{rank} function $\rho\colon\{0,1,\dots,N\}\to\{0,1,\dots,D\}$ satisfies $1 \le \rho(0) \le D$ and $\rho(N) = 0$. Each position also carries a \emph{record}, data that a test returns (in our application, the stored information about a prefix). The goal is to find the last position of positive rank, $j^* = \max\{j : \rho(j) > 0\}$, together with its record.

Initially we know the position $a = 0$, its record, and its exact rank $\rho(0)$. Whenever we hold a \emph{confirmed} position $a$ with known exact rank $r = \rho(a) > 0$, we may choose any position $x > a$ and any \emph{gap} $1 \le \gap \le r$, and perform the test ``is $\rho(x) > r - \gap$?''.
\begin{itemize}
  \item On a \emph{hit}, that is, if $\rho(x) > r - \gap$, the test returns the record of $x$ and its exact rank $\rho(x)$.
  \item On a \emph{miss}, that is, if $\rho(x) \le r - \gap$, we learn only that $\rho(x) \le r - \gap$.
\end{itemize}
For a fixed non-decreasing \emph{fee function} $F\colon\{1,\dots,D\}\to[1,\infty)$, a test with gap $\gap$ costs at most $\gap\,F(\gap)$.
\end{problem}

In the final data structure, positions $0,\dots,N$ are the grid lengths of a query key (so $\lg N = O(J)$), $\rho(j)$ counts how many population thresholds the query's prefix at the $j$th grid length attains, and $F(\gap) = G(c_1\gap)$ is the slowly growing cost of a recursive call.

Our goal in this section is the following bound, which we prove in \cref{sec:rank-analysis}.

\begin{theorem}[Multi-scale rank search]\label{thm:rank}
Suppose that $D \ge 2$ is a power of two; otherwise, round $D$ up, which at most doubles it. Then \cref{prob:rank} can be solved by tests and bookkeeping of total cost
\[
  O\Bigl(F(1)\lg N + D\sum_{i=0}^{\lg D}F(2^i)\Bigr) = O\bigl(F(1)\lg N + D\lg D\cdot F(D)\bigr),
\]
using $O(\lg D)$ words of scratch space. In particular, for unit fees $F \equiv 1$ the cost is $O(\lg N + D\lg D)$.
\end{theorem}

The point of \cref{thm:rank} is that $\lg N$ and $D$ are added rather than multiplied: a binary search that tests with the full gap pays up to $D\,F(D)$ for each of its $\ceil{\lg N}$ steps. Compared with a single test at the largest gap, the bound loses a factor $\lg D$. In \cref{sec:thresholds} the fee $F(\gap) = G(c_1\gap)$ grows sub-polynomially, and absorbing this factor $\lg D$ into the induction is what produces the term $2\lg p$ in the exponent of $\cT$ in~\eqref{eq:T}. A larger base than $2$ for the gaps, chosen so that the fees grow geometrically across scales, reduces the loss to roughly $\sqrt{\lg D}$ and improves the constant $2$ in the exponent to $1$, at the price of a considerably more delicate choice of parameters; we do not pursue this.

\subsection{Intuition: unit fees}\label{sec:rank-intuition}

To see why \cref{prob:rank} is not trivial, suppose first that $F \equiv 1$, so that a test with gap $\gap$ costs $\gap$. We describe a sequence of increasingly efficient strategies.

\begin{enumerate}
  \item \textbf{Binary search with full gap costs $O(D\lg N)$.} Testing ``$\rho(x) > 0$'' at each midpoint uses gap $r \le D$, so each of the $\ceil{\lg N}$ steps costs up to $D$.

  \item \textbf{Binary search with gap $1$ still costs $O(D\lg N)$ in the worst case.} Keep a provisional right endpoint $u$, initially $N$, and test the midpoint $x$ of the current interval $(a,u)$ with gap~$1$, at cost~$1$. A hit means $\rho(x) = r$, so we may move $a$ to $x$. A miss, however, tells us only that $\rho(x) \le r-1$, not that $\rho(x) = 0$. If we nevertheless move the right endpoint to $x$ and keep halving until $u = a+1$, a final test may reveal that $\rho(a+1) = r - 1 > 0$. Then the provisional endpoint was wrong, all $\lg N$ halvings are lost, and this can repeat $D$ times.

  \item \textbf{One level of batching costs $O(\lg N + D\sqrt{\lg N})$.} The previous strategy failed because it invested $\lg N$ halvings behind an upper bound $\rho(u) \le r-1$ that a drop in rank of a single level can overturn. Instead, perform only a batch of $B$ gap-$1$ halvings, for a batch size $B$ chosen below, and then test the provisional endpoint $u$ with gap $r$, using the doubling gaps $1, 2, 4, \dots$ capped at $r$.
  \begin{itemize}
    \item If $u$ misses at gap $r$, then $\rho(u) = 0$ is certified permanently, and the interval has shrunk by a factor of $2^{B}$ at cost $O(B + D)$. This happens at most $(\lg N)/B + 1$ times, for a total of $O(\lg N + D(\lg N)/B)$.
    \item If $u$ hits, we discard at most $B$ halvings, but the rank has dropped by some $\delta \ge 1$. Since the drops sum to at most $D$, all discarded work costs $O(DB)$, and the doubling tests cost $O(D)$ in total.
  \end{itemize}
  Choosing $B = \ceil{\sqrt{\lg N}}$ gives $O(\lg N + D\sqrt{\lg N})$.

  \item \textbf{Testing with doubling gaps costs $O((\lg N + D)\lg D)$.} Strategy~3 checks each batch of halvings with a single test of gap $r$, which costs up to $D$. Instead, we check in stages and double the gap at each stage. The left endpoint $a$ and its rank $r$ are shared by all calls, and any call may move $a$ to the right. Right endpoints, in contrast, are passed explicitly: the procedure $\Shrink(i, u)$ receives a right endpoint $u > a$ with $\rho(u) < r$, and it either \emph{succeeds} and returns a new right endpoint $u'$ with $a < u' \le u$ that it has just tested with gap $2^i$, so that $\rho(u') \le r - 2^i$, or it \emph{fails} and moves $a$ to the right.
  \begin{itemize}
    \item $\Shrink(0, u)$ is one halving. Let $x$ be the midpoint of $(a,u)$, and test $x$ with gap $1$. On a hit, set $a \gets x$ and return $u$; on a miss, return $x$. Either way the interval between $a$ and the returned endpoint is about half as long as $(a, u)$. The cost is $1$, and this call never fails.
    \item For $i \ge 1$, $\Shrink(i, u)$ computes $u_1 = \Shrink(i-1, u)$ and then $u_2 = \Shrink(i-1, u_1)$, and tests $u_2$ with gap $2^i$, trying the gaps $1, 2, 4, \dots, 2^i$ in turn at total cost less than $2^{i+1}$. If all these tests miss, the call succeeds and returns $u_2$. If one of them hits, the call fails: it sets $a \gets u_2$, and the rank drops to $\rho(u_2)$.
    \item If a subcall fails, the caller repeats that subcall with the same argument ($u$ or $u_1$). The rules for cascading drops below ensure that this argument still lies to the right of the new $a$.
  \end{itemize}
  The search keeps a permanent right endpoint $U$ of rank $0$, initially $U = N$, and calls $\Shrink(\lg D, U)$ repeatedly. A successful call has tested its result with gap $D \ge r$, so the result has rank $0$ and becomes the new $U$. (Gaps larger than $r$ are capped at $r$, and the search ends once a test with gap $r$ at $a+1$ misses, which certifies that $a+1$ has rank $0$.)

  \emph{Successful calls.} A successful call to $\Shrink(i, \cdot)$ performs $2^i$ halvings in its successful subcalls, and the cost $C_i$ of these subcalls and its own final test satisfies $C_0 = 1$ and $C_i \le 2C_{i-1} + 2^{i+1}$, so $C_i \le 2(i+1)\,2^i$. In particular, a successful call to $\Shrink(\lg D, \cdot)$ shrinks the interval by a factor of $2^D$ at cost $O(D\lg D)$. At most $(\lg N)/D + 1$ such calls can succeed, so they cost $O((\lg N + D)\lg D)$ in total.

  \emph{Failed calls.} Suppose $\Shrink(i, u)$ fails. Its final test was at the endpoint $u_2$, which the subcall $\Shrink(i-1, u_1)$ had just returned, so $\rho(u_2) \le r - 2^{i-1}$. The hit moves $a$ to $u_2$, so the rank drops from $r$ to $\rho(u_2)$, that is, by at least $2^{i-1}$. The failed call wasted at most $C_i = O(i\,2^i)$ work, which is $O(\lg D)$ per unit of the drop. Since the rank drops by at most $D$ in total, all failed calls together waste $O(D\lg D)$. This is why the gaps double: the more work a call has invested, the larger the gap with which its endpoint was tested, and hence the larger the drop in rank that must accompany its failure.

  \emph{Cascading drops.} The analysis of failed calls charges a failure only for the work of the failed call itself, but a drop in rank can also invalidate work of the calls that enclose it. Suppose a call $\Shrink(i, u)$ has computed $u_1$, which was tested with gap $2^{i-1}$ while the rank was $r$. During the second subcall $\Shrink(i-1, u_1)$, a smaller call fails and the rank drops to $r - \delta$. Now we know only that $\rho(u_1) \le (r - \delta) - (2^{i-1} - \delta)$. If $\delta$ is close to $2^{i-1}$, a later drop of only $2^{i-1} - \delta$, which may be $1$, can move $a$ onto $u_1$. Then the $\Theta(i\,2^i)$ work spent on computing $u_1$ is wasted without a matching drop in rank, and the second subcall can no longer be repeated with argument $u_1$. If $\delta \ge 2^{i-1}$, this may already have happened. To prevent this, define the \emph{margin} of a tested endpoint as the amount by which the current rank exceeds the known upper bound on its rank. Right after a test with gap $2^j$, the margin is $2^j$, and each drop in rank lowers it by the size of the drop. After every drop, we go through the pending calls from the outermost to the innermost. Consider a pending call $\Shrink(j+1, u)$ that has already computed $u_1$, which was tested with gap $2^j$.
  \begin{itemize}
    \item If the margin of $u_1$ is below $2^j/4$, the call discards $u_1$, abandons its second subcall, and starts over by computing $u_1 = \Shrink(j, u)$ again.
    \item If the margin of $u_1$ is between $2^j/4$ and $2^j/2$, the call tests $u_1$ again with gap $2^j$, at cost less than $2^{j+1}$. A miss restores the margin to $2^j$. A hit sets $a \gets u_1$ and is handled as a failure of the call's second subcall.
  \end{itemize}
  An endpoint whose margin is positive has rank below $r$ and therefore lies to the right of $a$, so every argument that is used again lies to the right of $a$.
  The second rule ensures that every margin is at least $2^j/2$ just before each drop. So a margin can fall below $2^j/4$ only in a single drop larger than $2^j/4$, which pays for the $O(j\,2^j)$ discarded work. A retest at gap $2^j$ happens only after the rank has dropped by more than $2^j/2$ since the previous test, so retests at gap $2^j$ cost $O(D)$, and $O(D\lg D)$ over all $j$.

  \emph{Removing a factor $\lg D$.} Finally, let $\Shrink(1, u)$ perform $\lg D$ halvings $u \gets \Shrink(0, u)$ in a row, instead of two, before its test with gap $2$. Then $C_i = O(2^i\lg D)$, so failures still cost $O(\lg D)$ per unit of drop. Now a successful call to $\Shrink(\lg D, \cdot)$ performs $\Theta(D\lg D)$ halvings at cost $O(D\lg D)$, so successful calls cost $O(\lg N + D\lg D)$ in total, and so does the whole search.
\end{enumerate}

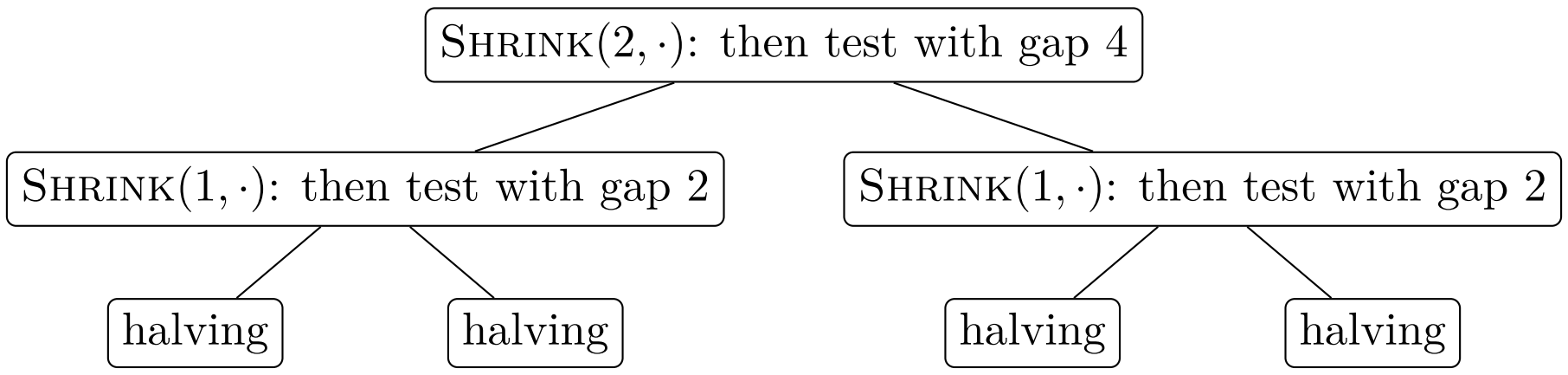
\begin{figure}[ht]
\centering
\begin{tikzpicture}[
  level distance=11mm,
  level 1/.style={sibling distance=64mm},
  level 2/.style={sibling distance=26mm},
  every node/.style={draw, rounded corners=2pt, font=\small, align=center, inner sep=3pt}
]
\node {$\Shrink(2, \cdot)$: then test with gap $4$}
  child {node {$\Shrink(1, \cdot)$: then test with gap $2$}
    child {node {halving}}
    child {node {halving}}}
  child {node {$\Shrink(1, \cdot)$: then test with gap $2$}
    child {node {halving}}
    child {node {halving}}};
\end{tikzpicture}
\caption{A call to $\Shrink(2, \cdot)$ in strategy~4. Each call runs its two children from left to right, passing the endpoint returned by the first child to the second, and then tests the endpoint returned by the second child with a gap twice as large as its children used.}
\label{fig:shrink}
\end{figure}

\Cref{fig:shrink} shows the recursion. \Cref{sec:rank-algorithm} makes strategy~4 precise for general non-decreasing fees $F$, so that \cref{sec:thresholds} can apply the result with $F(\gap) = G(c_1\gap)$.

\subsection{The multi-scale algorithm}\label{sec:rank-algorithm}

We implement strategy~4 without recursion, by keeping one record per level of the recursion. Let $m = \lg D$, where we assume that $D \ge 2$ is a power of two; rounding $D$ up at most doubles it. The algorithm works with the gap scales $k_i = 2^i$ for $0 \le i \le m$, whose fees and total fee are
\[
  F_i = F(k_i), \qquad \Sigma_F = \sum_{i=0}^{m}F_i .
\]
A group at level~$0$ collects up to $B = \ceil{\Sigma_F/F_0}$ halvings, and a group at a higher level collects up to two finished calls of the level below; we call the collected items \emph{units}.

\hd{State.}
The algorithm maintains
\begin{itemize}
  \item a confirmed left endpoint $a \in \{0,\dots,N-1\}$ with its record and exact rank $r = \rho(a) > 0$, initially $a = 0$;
  \item a permanent right endpoint $U > a$ that is certified to have $\rho(U) = 0$, initially $U = N$;
  \item at each level $i \in \{0,\dots,m-1\}$, at most one \emph{group}, which consists of the number $c_i \ge 1$ of units it has collected, a provisional endpoint $u_i > a$, and a certified upper bound $v_i < r$ with $\rho(u_i) \le v_i$.
\end{itemize}
In terms of strategy~4, the group at level $i$ describes the pending call to $\Shrink(i+1, \cdot)$: $c_i$ counts its finished subcalls (halvings, for $i = 0$), $u_i$ is the endpoint returned by the last of them, and $r - v_i$ is the margin of $u_i$. Groups at larger levels are older, and the endpoints satisfy $a < u_{i_1} \le u_{i_2} \le U$ whenever $i_1 < i_2$. Let $u$ denote the endpoint of the youngest (lowest-level) group, or $U$ if there is no group.

\begin{definition}[Security]
A group at level $i$ is \emph{secure} if $v_i = 0$ or $r - v_i \ge k_i/2$.
\end{definition}

\hd{Doubling probes.}
To probe an endpoint $x > a$ with target gap $\gap \le r$, perform tests with gaps $1, 2, 4, \dots$, capped at $\gap$, and stop at the first hit or after the test with gap $\gap$ misses.
\begin{itemize}
  \item If $\gap \le k_i$ and all tests miss, then, since $k_i$ is a power of two, the gaps tried sum to less than $2k_i$, so the probe costs at most $2k_iF_i$.
  \item If a test hits and the rank drops by $\delta = r - \rho(x) > 0$, then the first hit occurs at a gap of at most $2\delta$, because the preceding gap was at most $\delta$. The gaps tried sum to less than $4\delta$, so the probe costs at most $4\delta F_m$.
  \item The only test that can hit with $\delta = 0$ is a gap-$1$ midpoint test, which costs at most $F_0$.
\end{itemize}

\hd{Absorption.}
To \emph{absorb one unit into level $i < m$ at endpoint $y$}, increment $c_i$ (creating the group with $c_i = 1$ if level $i$ is empty), and set $u_i \gets y$ and $v_i \gets \max(0, r - k_i)$. To absorb into level $m$ at $y$, set $U \gets y$; we call this a \emph{commitment}.

\hd{Ordinary steps.}
While all groups are secure, the algorithm performs the first applicable step below.
\begin{enumerate}
  \item \textbf{Adjacent check.} Suppose $u = a + 1$. If $u$ is already certified to have rank $0$, because $u = U$ or the youngest group has $v = 0$, terminate and return $a$. Otherwise, probe $u$ with target gap $r$. On a miss, terminate and return $a$; on a hit, perform \emph{advance and repair} (below).
  \item \textbf{Promotion.} Suppose the youngest group, at level $i$, is full, that is, $c_0 = B$ for $i = 0$ or $c_i = 2$ for $i \ge 1$. Probe $u_i$ with target gap $\min(k_{i+1}, r)$. On a hit, perform advance and repair from level $i$. On a miss, remove group $i$ and absorb one unit into level $i+1$ at $u_i$.
  \item \textbf{Midpoint halving.} Otherwise, let $x = \floor{(a+u)/2}$ and test whether $\rho(x) > r - 1$, that is, use gap $1$.
  \begin{itemize}
    \item On a hit, $\rho(x) = r$. Set $a \gets x$ and absorb one unit into level $0$ at $u$. The bound $\rho(u) \le r - 1$ holds because $u$ already had an upper bound below $r$.
    \item On a miss, keep $a$ and absorb one unit into level $0$ at $x$.
  \end{itemize}
\end{enumerate}
Only the youngest group can ever be full, because step~2 resolves a full group before step~3 creates a younger one. In step~3 we have $u \ge a + 2$, so $a < x < u$.

\hd{Advance and repair.}
This rule runs whenever a probe at a recorded endpoint $u_i$ hits, including during refresh.
\begin{enumerate}
  \item \textbf{Advance and discard.} Set $a \gets u_i$ and let $r' = \rho(u_i)$ be its rank. Discard all groups at levels at most $i$. Among the remaining older groups $j > i$, consider those with
  \[
    v_j > 0 \qquad\text{and}\qquad 4(r' - v_j) < k_j ;
  \]
  if there are any, let $j^\dagger$ be the largest such level and discard all groups at levels at most $j^\dagger$ as well. Set $r \gets r'$. Every surviving group now has $v_j < r' = \rho(a)$, so its endpoint satisfies $u_j > a$ by monotonicity.
  \item \textbf{Refresh.} While some surviving group is insecure, select the \emph{oldest} insecure group $j$ and probe $u_j$ with target gap $\min(k_j, r)$. On a miss, set $v_j \gets \max(0, r - k_j)$, which makes group $j$ secure. On a hit, apply advance and discard again from level $j$, and continue the loop.
\end{enumerate}

\subsection{Correctness and cost}\label{sec:rank-analysis}

The analysis charges work in two ways: discarded work is charged to drops in rank, whose total is at most $D$, and committed work is charged to halvings of the search interval, of which there are at most $\lg N + 1$. A unit at level $i$ certifies $n_i$ halvings, where $n_0 = 1$ and $n_i = B\,2^{i-1}$ for $1 \le i \le m$. The \emph{bill} $R_i$ of a full group at level $i < m$, the bill $R_m$ of a commitment, and the maximum normalized bill $X$ are
\[
  R_0 = BF_0,\qquad R_i = 2(R_{i-1} + k_iF_i)\ \ (1 \le i < m),\qquad R_m = R_{m-1} + DF_m,\qquad X = \max_{0\le i<m}\frac{R_i}{k_i}.
\]
Since $k_i = 2k_{i-1}$, we have $R_i/k_i = R_{i-1}/k_{i-1} + 2F_i$, and hence, using $BF_0 \le \Sigma_F + F_0$,
\begin{equation}\label{eq:bills}
  X \le BF_0 + 2\Sigma_F \le 4\Sigma_F,\qquad R_m \le Xk_{m-1} + DF_m \le 3D\Sigma_F,\qquad n_m \ge \frac{D\,\Sigma_F}{2F_0}.
\end{equation}

We now prove \cref{thm:rank} by showing that the algorithm of \cref{sec:rank-algorithm} terminates, returns $j^*$ with its record, and costs
\[
  O\bigl(F_0\lg N + D\,\Sigma_F\bigr)
\]
in total, using $O(m)$ words of scratch space. This is the first bound of \cref{thm:rank}; the second follows from $\Sigma_F \le (m+1)F_m$, and the bound for unit fees from $\Sigma_F = m + 1$. The first term pays for the halvings and the second for everything that a drop in rank can overturn. The proof rests on two lemmas. The first charges discards and refreshes to drops in rank; the second bounds the number of commitments.

\begin{lemma}[Charging discards and refreshes]\label{lem:discard}
\leavevmode
\begin{enumerate}
  \item Whenever an advance drops the rank by $\delta = r - r' > 0$ and discards all groups up to some largest level $t$, we have $k_t \le 4\delta$.
  \item Over the entire execution, all refresh misses together cost at most $4D\sum_{i=0}^{m-1}F_i$, all hits with a positive drop in rank together cost at most $4DF_m$, and a final adjacent miss costs at most $2DF_m$.
\end{enumerate}
\end{lemma}

\begin{proof}
For part~1, consider the state just before an advance triggered by a hit at level $i$. We claim that $r - v_i \ge k_i/4$ and that every group strictly older than $i$ is secure. In an ordinary step, all groups are secure, so $r - v_i \ge k_i/2$; note that an endpoint with $v_i = 0$ has certified rank $0$ and cannot hit. During refresh, the discard rule has removed every group with $v_j > 0$ and $r - v_j < k_j/4$, and the rank has not changed since; and because refresh selects the oldest insecure group, every group older than $i$ is secure.
\begin{itemize}
  \item If $t = i$, the hit gives $r' = \rho(u_i) \le v_i$, so $\delta = r - r' \ge r - v_i \ge k_i/4$.
  \item If $t > i$, then group $t$ was older than $i$, hence secure with $v_t > 0$, so $r - v_t \ge k_t/2$. Since it was discarded, $r' - v_t < k_t/4$. Subtracting gives $\delta = (r - v_t) - (r' - v_t) > k_t/4$.
\end{itemize}

For part~2, fix a level $i$ and consider its refresh misses. Whenever level $i$ absorbs a unit or is refreshed with $v_i > 0$, its margin becomes $r - v_i = k_i$; if instead $v_i = 0$, the group stays secure until it is discarded. For the group to become insecure again, the rank must then drop by more than $k_i/2$. These drops occur over disjoint stretches of the execution, so level $i$ has at most $2D/k_i$ refresh misses, each costing at most $2k_iF_i$, for a total of at most $4DF_i$. Summing over $i < m$ gives the first bound. Since the positive drops in rank sum to at most $D$, all hits with a positive drop cost at most $\sum 4\delta F_m \le 4DF_m$, and a final adjacent miss costs at most $2DF_m$.
\end{proof}

\begin{lemma}[Halving invariant]\label{lem:halving}
For the analysis only, whenever level $i$ absorbs a unit, record the current left endpoint as $a_i$; also set $a_U = 0$ initially and $a_U \gets a$ at each commitment. Define the stored excess widths $e_i = u_i - a_i - 1$ and $e_U = U - a_U - 1$. Let $d$ be the number of commitments performed so far. Then at every step, for every pair of consecutive occupied levels $i < j$, where $j$ may also be $U$,
\[
  2^{c_in_i}\,e_i \le e_j \qquad\text{and}\qquad 2^{d\,n_m}\,e_U \le N - 1 .
\]
Consequently, the total number of commitments is at most $(\lg N)/n_m + 1$.
\end{lemma}

Freezing $a_i$ at absorption time is essential. Advancing $a$ alone could not violate the inequality $2^{c_in_i}(u_i - a) \le u_j - a$, because its left side would shrink by at least as much as its right side. But a midpoint hit both moves $a$ to the right and makes a level absorb a unit, and if $e_j$ were measured from the current left endpoint $a$, the inequality could then fail. With $a_i$ frozen, each $e_j$ stays constant while $a$ moves to the right.

\begin{proof}
Initially there are no groups, $d = 0$, and $e_U = N - 1$. We check that each operation preserves the invariant.
\begin{itemize}
  \item \emph{Midpoint step.} Let $j$ be the youngest occupied level (or $U$), so that $u = u_j$. Since $a$ never decreases, $a \ge a_j$, so the current excess width satisfies $u - a - 1 \le e_j$. With $x = \floor{(a+u)/2}$, both resulting half-intervals have excess width at most $\floor{(u-a-1)/2} \le e_j/2$: on a hit, $u - x - 1 = \ceil{(u-a)/2} - 1 = \floor{(u-a-1)/2}$, and on a miss, $x - a - 1 = \floor{(u-a)/2} - 1 \le (u-a-1)/2$. If level $0$ was empty, absorbing creates group $0$ with $2e_0 \le e_j$. If level $0$ was occupied, the new excess $e_0^{\mathrm{new}} \le e_0/2$, combined with $2^{c_0n_0}e_0 \le e_{j'}$ for the next older level $j'$, gives $2^{(c_0+1)n_0}e_0^{\mathrm{new}} \le e_{j'}$.
  \item \emph{Promotion.} A full youngest group $i$ is promoted into level $i+1$. Since $a \ge a_i$, the new excess at $u_i$ is at most $e_i$. Because a full group has $c_in_i = n_{i+1}$, the inequality $2^{n_{i+1}}e_i \le e_j$ combines with the existing inequality for level $i+1$ (if it is occupied), or with $2^{dn_m}e_U \le N-1$ (for a commitment, $i+1 = m$), and both inequalities are preserved.
  \item \emph{Refresh misses} change no endpoints or counts.
  \item \emph{Advance and discard} removes a set of youngest levels and leaves all remaining consecutive pairs untouched.
\end{itemize}
Finally, suppose $e_U = 0$ at some point. Then $U = a + 1$, so every group endpoint equals $U$ and step~1 terminates immediately; in particular, no further commitment occurs. Hence, if $d \ge 1$ commitments occur, then $e_U \ge 1$ after the first $d-1$ of them, so $2^{(d-1)n_m} \le N - 1 < N$, which gives $d \le (\lg N)/n_m + 1$.
\end{proof}

\begin{proof}[Proof of \cref{thm:rank}]
Charge every absorption at level $i \le m$ a bill of $k_iF_i$. This covers the cost of the probe that caused it up to a factor of $2$: an absorption at level $i \ge 1$ follows a missed probe with target gap at most $k_i$, and a midpoint test costs at most $F_0 = k_0F_0$. When a full group at level $i-1$ is promoted into level $i$, transfer its accumulated bill to group $i$. By induction on $i$, a group at level $i < m$ carries a total bill of at most $R_i$, and each commitment carries a bill of at most $R_m$.
\begin{itemize}
  \item \emph{Commitments.} By \cref{lem:halving} and~\eqref{eq:bills}, all commitments together cost at most $((\lg N)/n_m + 1)R_m \le 6F_0\lg N + 3D\Sigma_F$.
  \item \emph{Discards.} When a drop $\delta > 0$ discards the levels up to $t$, the discarded bill is at most
  \[
    \sum_{i=0}^{t}R_i \le X\sum_{i=0}^{t}2^i < 2Xk_t \le 8X\delta,
  \]
  by \cref{lem:discard}(1). Summing over all drops gives at most $8XD \le 32D\Sigma_F$.
  \item \emph{Groups left at termination} carry a bill of at most $\sum_{i<m}Xk_i < 2XD \le 8D\Sigma_F$.
  \item \emph{Refreshes, hits, and control.} By \cref{lem:discard}(2), refresh misses, hits with a positive drop, and the final miss cost $O(D\Sigma_F)$. Keeping a stack of the occupied levels makes the control work of an ordinary step $O(1)$, and scanning all $m$ levels after each drop in rank costs $O((D+1)m)$ in total, which is $O(D\Sigma_F)$ because $F_i \ge 1$.
\end{itemize}
Every step charges a positive amount, and the total charge is bounded, so the algorithm terminates. It terminates only in step~1, when $a$ is confirmed to have positive rank and $a+1$ is certified to have rank $0$; hence it returns $a = j^*$.
\end{proof}

\section{The Inductive Framework and Static Primitives}\label{sec:framework}

This section sets up the induction that drives the construction. \Cref{sec:P} defines the ordered index $\cP(N,\ell,b)$ and states the inductive claim, and \cref{sec:static} recalls the uniform deterministic static hash functions and dictionaries used throughout.

\hd{Model.}
We work on a \emph{uniform} word RAM with words of $w$ bits and unit-cost addition, subtraction, multiplication, comparisons, shifts, and bitwise Boolean operations. We allow any universe of size polynomial in $n$: we fix an integer constant $c \ge 2$, assume that $2\ceil{\lg n} \le w \le c\ceil{\lg n}$, and let the keys come from $[2^w]$. Uniformity means that the algorithm may not use precomputed constants that depend on $w$: every table it uses is computed during initialization, within the stated time and space. All logarithms are base~$2$, and we write $L = \lg\lg n$. The recursive construction is \emph{insertion-only} and supports up to $n$ insertions of distinct keys. \Cref{sec:deletions} adds deletions, for arbitrary sequences of updates with at most $n$ keys present at any time.

\subsection{The insertion-only ordered index}\label{sec:P}

A \emph{local ordered index} $\cP(N,\ell,b)$ supports insertions of at most $N$ distinct keys of $\ell \le w$ bits, each carrying a stable handle. A query returns both the predecessor and the successor of the query key, where equality is allowed and missing neighbors are reported. Truncating the capacity if necessary, we assume $N \le 2^\ell$.

Define the induction parameter $J$ and its logarithm $p(J)$ by
\[
  J = \max\{2, \ceil{\lg(\ell/b)}\},\qquad p(J) = \ceil{\lg J}.
\]
Fix a sufficiently large absolute integer $C$, and for integers $v \ge 1$ and $J \ge 2$ define
\[
  \lambda(v) = C + 2\ceil{\lg v},\qquad g(v) = \sqrt{v\,\lambda(v)},\qquad G(J) = 2^{\ceil{g(\ceil{\lg J})}} .
\]
The functions $\lambda$, $g$, and $G$ are non-decreasing, and $G(J) = 2^{\sqrt{p(2\lg p + O(1))}} = J^{o(1)}$, where $p = p(J)$. \Cref{sec:balancing} explains why balancing the recursion leads to the term $2\lg v$ in $\lambda$.

The integer $b \ge 1$ is the allowed work and space budget. Fix a sufficiently large absolute constant $c_0$. An instance $\cP(N,\ell,b)$ is \emph{admissible} if
\begin{equation}\label{eq:admissible}
  b \ge c_0\ceil{\lg w}\,G(J).
\end{equation}

\begin{theorem}[Inductive claim]\label{thm:P}
There is an absolute constant $A \ge 1$ such that every admissible instance $\cP(N,\ell,b)$ can be initialized empty in at most $2^{8b}$ time, without a pass over its capacity, and has
\[
  \text{query time} \le A\,J\,G(J),\qquad \text{worst-case insertion time} \le 2^{8b},\qquad \text{space} \le (1+N)\,2^{8b}\text{ words}.
\]
\end{theorem}

We prove \cref{thm:P} by strong induction on $J$ in \cref{sec:shortening,sec:thresholds,sec:worstcase}.

\hd{Convention on polynomial factors.}
Throughout, $\poly(w)$ denotes a fixed polynomial in $w$ with absolute constants. Outside explicit calls to smaller instances of $\cP$, whose costs we account for separately, maintenance routines use only a fixed number of nested loops of polynomial length. Choosing $c_0$ large enough therefore ensures that every factor $\poly(w)$ is at most, say, $2^{b/10^6}$ at every scale that satisfies~\eqref{eq:admissible}, and likewise with $\lg r$ in place of $b$ for the child scales $r \ge 2^b$ of \cref{sec:hierarchy}. Queries never absorb factors of $\poly(w)$.

\subsection{Uniform deterministic static hashing and dictionaries}\label{sec:static}

We need two deterministic static primitives for $z$ distinct keys of $v \le w$ bits, both of which are known to be constructible by uniform algorithms:
\begin{enumerate}
  \item an \emph{injective hash function} into $O(\lg z)$ bits that is described by only $v + O(\lg z)$ bits, which \cref{sec:fold} needs in order to pack the descriptions of all hash functions in use, one per time group (\cref{sec:shortening}), into $w/(16c)$ bits; and
  \item a static dictionary with constant lookup time and linear space.
\end{enumerate}
Both come from Ru\v{z}i\'c's uniform deterministic dictionaries~\cite{Ruz08u}.

\begin{lemma}[Uniform static primitives~\cite{Ruz08u,HMP01}]\label{lem:static}
Given $z \ge 2$ distinct keys of $v \le w$ bits, a uniform word RAM without division can deterministically construct the following in $O(z\poly(w))$ time and space.
\begin{enumerate}
  \item A hash function into $\{0, \dots, z^7 - 1\}$ that is injective on the keys, is described by $v + O(\lg z)$ bits, and can be evaluated with $O(1)$ word operations.
  \item A static dictionary with constant-word payloads, constant lookup time, and $O(z)$ words of space.
\end{enumerate}
\end{lemma}

\begin{proof}
For part~1, Ru\v{z}i\'c~\cite[Theorem~3.3]{Ruz08u} finds, deterministically and uniformly in $O(zv\lg^2 z)$ time, a multiplicative hash function $x \mapsto \floor{z^7\,\mathrm{frac}(\alpha x)}$ that is perfect on the keys, where $\alpha$ is a fraction with $v + O(\lg z)$ bits. The construction there is stated for keys whose length equals the word length and uses division, but it can be run on a simulated word RAM with $v$-bit words, and division can be avoided at the cost of the range $z^7$ instead of $z^4$~\cite[Sections~1.2 and~3.2]{Ruz08u}. Evaluating the function takes a constant number of multiplications and shifts on numbers of $O(w)$ bits. For part~2, apply part~1 with $v = w$ to reduce the keys to a universe of size $z^7$, and store the reduced keys in the static dictionary of Hagerup, Miltersen, and Pagh for polynomial-size universes~\cite[Section~4]{HMP01}, which is uniform and is constructed in $O(z\lg z)$ time~\cite[Section~1.2]{Ruz08u}.
\end{proof}

\section{Shortening the Keys of Dynamic Exact Membership}\label{sec:shortening}

This section establishes the first idea of the overview: an insertion-only deterministic exact dictionary for $w$-bit keys whose lookup consists of a single ordered query on keys whose length does not depend on $w$. \Cref{sec:timegroups} schedules the time groups, \cref{sec:witness} defines the stored strings and shows why the longest match identifies the key, \cref{sec:fold} evaluates all hash functions in constant time, and \cref{sec:retrieval} completes the lookup and the cost analysis.

\begin{theorem}[Key shortening]\label{thm:shorten}
Let $M \ge 1$ and $R = 2^{b'}$, where $b'$ is at least a sufficiently large constant times $\lg w$. Put $T = 1 + \floor{\log_RM}$, and put
\begin{equation}\label{eq:ellprime}
  \ell' = \min\{w,\; C_hT^3\ceil{\lg(2M)}\}
\end{equation}
for a sufficiently large constant $C_h$ that depends only on $c$. Suppose that an admissible instance of $\cP$ with capacity $\min(3MRT, 2^{\ell'})$, key length $\ell'$, and budget $b'$ is available and satisfies the bounds of \cref{thm:P}. Then there is a deterministic insertion-only exact dictionary $\cE(M,b')$ that stores up to $M$ distinct $w$-bit keys with handles and has
\begin{itemize}
  \item worst-case insertion time at most $2^{12b'}$,
  \item space at most $(1+M)2^{12b'}$ words, plus a global shared table of $o(n)$ words that is built once, and
  \item lookups that make \emph{one} ordered query to that instance of $\cP$ plus $O(1)$ further work, or $O(1)$ work in total if $M \le R$.
\end{itemize}
\end{theorem}

Two cases are easy. If $M \le R$, we rebuild a static dictionary of \cref{lem:static} after every insertion, which gives constant lookup time and update time $O(R\poly(w))$. If $w \le C_hT^3\ceil{\lg(2M)}$, we store the keys directly in $\cP(M, w, b')$. The interesting case is $M > R$ and $w > C_hT^3\Lambda$, where $\Lambda = \ceil{\lg(2M)}$, which we assume from now on.

\subsection{Time groups prepared two windows ahead}\label{sec:timegroups}

Number the insertions $1, 2, \dots$, and call the number of insertions performed so far the current \emph{time} $t$. There are $T$ scales $\Delta \in \{1, R, R^2, \dots\}\cap[1, M]$. For each scale $\Delta$ and time $t$, define the time endpoint and the time interval
\[
  E_\Delta(t) = \Delta\cdot\max(0, \floor{t/\Delta} - 2),\qquad \Gamma_\Delta(t) = \bigl(E_{R\Delta}(t),\, E_\Delta(t)\bigr],
\]
where $E_{R\Delta}(t) = 0$ for the largest scale. We identify each interval with the set of keys inserted at the times it contains. Since $E_{R\Delta}(t) \le E_\Delta(t)$, the $T$ intervals $\Gamma_\Delta(t)$ telescope and partition $\{1,\dots,\max(0, t-2)\}$. A lookup checks the two newest keys, inserted at times $t-1$ and $t$, directly.

\hd{Why the lag of two windows prevents circular dependencies.}
Fix a scale $\Delta$ and consider the index $i = \floor{t/\Delta}$ for times $t \le M$.
\begin{itemize}
  \item The interval $\Gamma_\Delta(t)$ is the same throughout its \emph{usage window} $t \in [i\Delta, (i+1)\Delta)$, has right endpoint $(i-2)\Delta$, and contains fewer than $3R\Delta$ keys, because $\floor{i/R} \ge (i - R + 1)/R$ implies $(i-2)\Delta - (\floor{i/R} - 2)R\Delta < 3R\Delta$.
  \item All keys of $\Gamma_\Delta$ have arrived by time $(i-2)\Delta$. We prepare the group $\Gamma_\Delta$, if it is nonempty, during the $\Delta$ insertions in $[(i-2)\Delta, (i-1)\Delta)$. It is finished by time $(i-1)\Delta$, and at most one preparation per scale is active at any time.
  \item Every larger scale $\Delta' \ge R\Delta$ is a multiple of $\Delta$, so its index $i' = \floor{i\Delta/\Delta'}$ is constant on $[i\Delta, (i+1)\Delta)$. The group of scale $\Delta'$ with index $i'$ was finished by time
  \[
    (i'-1)\Delta' \le \left(\frac{i\Delta}{\Delta'} - 1\right)\Delta' = i\Delta - \Delta' \le (i-2)\Delta,
  \]
  since $R \ge 2$. Thus every older group that coexists with $\Gamma_\Delta$ during its usage window is completely prepared before the preparation of $\Gamma_\Delta$ begins. Empty groups have trivial descriptions.
\end{itemize}
No assumption about future insertions is needed: $\Gamma_\Delta$ simply labels its coordinates with the known future time labels $\floor{i\Delta/\Delta'}$.

\subsection{Collision witnesses and coordinate strings}\label{sec:witness}

List the $T$ scales from the largest (oldest) to the smallest (newest), including empty groups, so that each scale has a fixed coordinate position in $\{1,\dots,T\}$. Every prepared group $\Gamma'$ has a hash function $h_{\Gamma'}$ with $O(\Lambda)$ output bits that is injective on $\Gamma'$, together with a sorted map $h_{\Gamma'}(y)\mapsto y$ for $y \in \Gamma'$ built during preparation.

\hd{Separating witnesses.}
To prepare a nonempty group $\Gamma$:
\begin{enumerate}
  \item For each $x \in \Gamma$ and each older group $\Gamma'$ that will be active during the usage window of $\Gamma$, look up $h_{\Gamma'}(x)$ in the sorted map of $\Gamma'$ to find the unique key $y \in \Gamma'$, if any, with $h_{\Gamma'}(y) = h_{\Gamma'}(x)$.
  \item Form the \emph{witness set} $W_\Gamma$ consisting of $\Gamma$ and all keys $y$ found in step~1, with duplicates removed by sorting. Then $\lvert W_\Gamma\rvert \le T\lvert \Gamma\rvert$, and computing $W_\Gamma$ takes $\lvert \Gamma\rvert\poly(w)$ time.
  \item Choose $h_\Gamma$ (\cref{sec:fold}) to be injective on $W_\Gamma$. In particular,
  \begin{equation}\label{eq:witness}
    x \in \Gamma,\ y \in \Gamma',\ h_{\Gamma'}(y) = h_{\Gamma'}(x) \implies h_\Gamma(x) \ne h_\Gamma(y).
  \end{equation}
\end{enumerate}
Empty groups use the constant hash function $0$.

\hd{Stored strings.}
A \emph{coordinate} for scale $\Delta'$ consists of three fixed-width fields: a continuation bit $1$, a time label, and a hash value. For each $x \in \Gamma$, the string of $x$ consists of the coordinates for all scales from the largest down to the scale of $\Gamma$, with time labels $\floor{i\Delta/\Delta'}$ (where $\Delta$ and $i$ are the scale and index of the group of $x$) and hash values $h_{\Gamma'}(x)$ of the corresponding groups, padded with zeros to the length of $T$ coordinates, and then with further zeros to exactly $\ell'$ bits; \cref{sec:fold} shows that $T$ coordinates take at most $\ell'$ bits. All these labels and hash functions are fixed by the time $\Gamma$ is prepared (\cref{sec:timegroups}). We insert every such string into \emph{one common ordered index} $\cP$, and we never delete obsolete strings. The continuation bit ensures that padding never matches a genuine coordinate.

\hd{Why the longest match identifies the key.}
To look up $x$ at time $t$, form the query string $Q(x)$ of $T$ coordinates, using the current time labels $\floor{t/\Delta'}$ and the current hash functions $h_{\Gamma'}(x)$ for all scales. Say that a stored string \emph{matches} $Q(x)$ if its non-padding part is a prefix of $Q(x)$.
\begin{itemize}
  \item If $x$ belongs to the active group $\Gamma'$, then the string of $x$ matches $Q(x)$, and its non-padding part ends at the coordinate of $\Gamma'$.
  \item No other string in $\Gamma'$ matches through that coordinate, because $h_{\Gamma'}$ is injective on $\Gamma'$.
  \item Suppose a longer string, ending at the coordinate of a younger scale, also matches. Its last coordinate carries the time label of that scale, so the string belongs to the currently active group $\Gamma$ of that scale, say to $y \in \Gamma$. Matching through both coordinates gives $h_{\Gamma'}(y) = h_{\Gamma'}(x)$ and $h_\Gamma(y) = h_\Gamma(x)$, which contradicts~\eqref{eq:witness}.
\end{itemize}
Strings of obsolete groups carry outdated time labels and never match. Hence the longest matching stored string identifies $x$ whenever $x$ is present, and a final comparison with the full key rejects absent queries.

For example, suppose that a key $x$ of an older group with hash function $h_1$ and a key $y$ of a newer group with hash function $h_2$ satisfy $h_1(x) = h_1(y) = 7$. Then $x$ enters the witness set of the newer group, which forces $h_2(x) \ne h_2(y)$, say $h_2(x) = 2$ and $h_2(y) = 5$. Ignoring time labels, the stored strings are $(7, \bot)$ and $(7, 5)$, where $\bot$ denotes padding. The query string of $x$ is $(7, 2)$, which is matched only by $(7,\bot)$; the query string of $y$ is $(7,5)$, which is matched by both, and the longer match is the string of $y$.

\subsection{Evaluating all hash functions in constant time}\label{sec:fold}

Evaluating the $T$ active hash functions one at a time would take $\Theta(T)$ time. We evaluate all of them at once in $O(1)$ time by folding the key in a way that can be tabulated. Recall that $w > C_hT^3\Lambda$, and that $\Lambda > b'$ is at least a large constant times $\lg w$.

\hd{Folding the key.}
Split the $w$-bit key into $32c$ fixed \emph{pieces} of at most $\ceil{w/(32c)}$ bits each, and pad each piece with zeros to a power-of-two number of \emph{chunks} of $16\Lambda$ bits. In each \emph{round}, replace every adjacent pair of chunks, which has $32\Lambda$ bits, by a single chunk of $16\Lambda$ bits, using one shared hash function from \cref{lem:static}(1) for all positions and all pieces, with its output padded with zeros to $16\Lambda$ bits. The hash function is chosen to be injective on all distinct pairs of chunks that arise from keys of $W_\Gamma$ in that round, and it is described by $O(\Lambda)$ bits.
\begin{itemize}
  \item At most $Z = O(wTM)$ distinct pairs arise in a round, so the output length $\ceil{7\lg Z}$ of \cref{lem:static}(1) is at most $16\Lambda$, because $T \le \Lambda$, $\lg M < \Lambda$, and $\Lambda$ is at least a large constant times $\lg w$. Moreover $32\Lambda \le w$ because $w > C_hT^3\Lambda$. So \cref{lem:static}(1) applies after sorting and removing duplicates, in $\lvert \Gamma\rvert\poly(w)$ time.
  \item By induction on the rounds, distinct keys of $W_\Gamma$ keep distinct vectors of chunks. After the last round each piece is a single chunk, and the concatenation of the $32c$ chunks is a hash value $h_\Gamma(x)$ of $512c\Lambda = O(\Lambda)$ bits that is injective on $W_\Gamma$.
  \item There are $O(1 + \lg(w/\Lambda))$ rounds, so $h_\Gamma$ is described by $O(\Lambda(1 + \lg(w/\Lambda)))$ bits, plus one bit that flags an empty group.
\end{itemize}

\hd{Packing all descriptions into $w/(16c)$ bits.}
The descriptions of all $T$ active hash functions together occupy a fraction
\[
  O\!\left(\frac{T\Lambda\,(1 + \lg(w/\Lambda))}{w}\right) \le \frac{1}{16c}
\]
of a word, because $w/\Lambda > C_hT^3$ and the function $x \mapsto (1 + \lg x)/x$ is decreasing, provided $C_h$ is large enough in terms of $c$. The $T$ coordinates of the query string $Q(x)$ take $O(T\Lambda) \le C_hT^3\Lambda = \ell'$ bits, provided $C_h$ is large enough. We pad $Q(x)$ with zeros to exactly $\ell' \le w$ bits, like the stored strings, so it fits in one word. Since all strings are padded in the same way, the padding does not affect their order or their common prefixes. On each insertion, the packed descriptions and the time labels are updated in $\poly(w)$ time.

\hd{One global table.}
Folding never mixes different pieces. So at global initialization we tabulate, for every folding layout (indexed by $\poly(w)$ integers), every piece index in $\{1,\dots,32c\}$, every piece value of at most $\ceil{w/(32c)}$ bits, and every packed description of $w/(16c)$ bits, the contribution of that piece to all $T$ hash coordinates, already shifted to its final position inside $Q(x)$.
\begin{itemize}
  \item The table has $2^{\ceil{w/(32c)} + w/(16c)}\poly(w) = O(n^{3/32}\poly(w)) = o(n)$ entries, since $w \le c\ceil{\lg n}$, and it can be filled in the same time.
  \item At query time, $32c$ table lookups combined by bitwise OR with a precomputed word of time labels and continuation bits produce $Q(x)$ in $O(1)$ time.
\end{itemize}

\subsection{Retrieval with one ordered query, cost, and growing capacity}\label{sec:retrieval}

\hd{One ordered query.}
To find the longest stored string that matches $Q(x)$:
\begin{enumerate}
  \item Query the common index $\cP$ for the predecessor and the successor of $Q(x)$ among all stored padded strings.
  \item Let $S^*$ be the neighbor with the longer common prefix with $Q(x)$. The stored strings that share any given prefix with $Q(x)$ are contiguous in lexicographic order, so $S^*$ has the longest common prefix with $Q(x)$ among all stored strings.
  \item Compute the number $q \in \{0,\dots,T\}$ of complete coordinates on which $Q(x)$ and $S^*$ agree, in $O(1)$ time using small precomputed tables for leading zeros.
  \item A stored string matches $Q(x)$ if and only if its non-padding part is a prefix of $S^*$ that ends at or before coordinate $q$. Indeed, a matching string agrees with $Q(x)$, and hence with $S^*$, through its last non-padding coordinate, which is at most $q$; the converse is immediate.
  \item Therefore we attach to every stored string $S$ an array $\mathrm{deepest}_S[0..T]$, whose entry $j$ points to the longest stored string whose non-padding part is a prefix of $S$ ending at or before coordinate $j$ (or is null). The lookup returns $\mathrm{deepest}_{S^*}[q]$ in $O(1)$ time.
\end{enumerate}
These pointers can be set once and for all when $S$ is inserted. A string whose non-padding part is a proper prefix of $S$ ending at an older scale $\Delta'$ carries the time label of $S$ at $\Delta'$, so it belongs to an older group that was already completely built when $S$ was inserted (\cref{sec:timegroups}). Checking the sorted map of each older group takes $\poly(w)$ work per string.

\hd{Insertion time and space.}
At scale $\Delta$ there are at most $M/\Delta$ nonempty preparations, each on fewer than $3R\Delta$ keys, so at most $3MRT$ strings are stored in total, which matches the capacity of $\cP$. A preparation performs $O(R\Delta\poly(w))$ elementary tasks, where one complete insertion into $\cP$, which takes at most $2^{8b'}$ time, counts as one task. Spreading these tasks evenly over the $\Delta$ insertions of the preparation gives $O(R\poly(w))$ tasks per insertion per scale. Each insertion into $\cP$ completes within a single update, dependencies are respected, and strings that carry future time labels are harmless because they do not match any current query. Including all $T$ scales and the workspace, $\cE(M,b')$ takes at most $2^{12b'}$ worst-case time per insertion and $(1+M)2^{12b'}$ words of space, where initialization is charged to the first insertion. This completes the proof of \cref{thm:shorten}.

\hd{Growing capacity.}
When the final number of keys is not known in advance, we want the capacity $M$ in~\eqref{eq:ellprime} to stay within a constant factor of the \emph{current} number of keys. Start with a copy of constant capacity. Whenever the number of keys reaches a power of two $M_0$, allocate a new copy of capacity $4M_0$; during each of the next $M_0$ insertions, copy one of the first $M_0$ records of the insertion log into it, and insert the new key into both copies. By the time the number of keys reaches $2M_0$, the new copy is complete and takes over. The active capacity is thus always within a constant factor of the number of keys, and since allocations grow geometrically, the time and space increase by at most a constant factor even if old copies are kept. We call this a \emph{growing} dictionary.

\section{Population Thresholds and Parameter Balancing}\label{sec:thresholds}

This section combines key shortening (\cref{thm:shorten}) with multi-scale rank search (\cref{thm:rank}) to route queries inside one internal block of $\cP(N,\ell,b)$. The scale of a block, defined in \cref{sec:hierarchy}, is a power of two that bounds its size up to a constant factor. Our goal is the following proposition.

\begin{proposition}[Routing inside one block]\label{prop:route}
Let $D \ge 4$ be a power of two, and consider an internal block of scale $s$ whose children have scale $r \ge 2^b$, where $\lg s \le 2^{D/2}\lg r$. Suppose that every instance of $\cP$ with parameter at most $c_1D$ and budget at least $b/256$ satisfies the bounds of \cref{thm:P}, where $c_1$ is the absolute constant of \cref{lem:cancel}. Then the block has a routing index over its at most $16s/r$ separators that answers predecessor and successor queries in worst-case time
\[
  O\bigl(A\,(J\cdot G(c_1) + D\lg D\cdot G(c_1D))\bigr),
\]
where the hidden constant depends neither on $A$ nor on the constant $C$ in the definition of $G$. The index supports insertions of separators in $O(r^{1/3})$ worst-case time and uses $O((s/r)\,r^{1/3})$ words of space.
\end{proposition}

\Cref{sec:pop} builds the routing index and proves \cref{prop:route}, deferring the scheduling of background work to \cref{sec:scheduling}. \Cref{sec:balancing} then chooses $D$ as a function of $J$ and derives the function $G(J)$.

\subsection{Prefix grids and doubly exponential thresholds}\label{sec:pop}

Fix a block as in \cref{prop:route}. It stores up to $16s/r \le s$ distinct $\ell$-bit separators with stable handles.

\hd{The grid of prefix lengths.}
Discretize prefix lengths onto the grid $0, g, 2g, \dots$ with step $g = \floor{(\lg r)/128}$, and include $\ell$ even if the last step is shorter. The grid has $N_{\mathrm{grid}} = O(1 + \ell/g) = O(1 + \ell/b)$ positions, so $\lg N_{\mathrm{grid}} = O(J)$.
\begin{itemize}
  \item We keep a doubly linked list of all separators in sorted order.
  \item For every occurring grid prefix $P$, we keep a stable record with its exact \emph{population} $\mu(P)$, the number of separators that start with $P$; its smallest and largest separators; a balanced search tree of its separators; and a \emph{direct table} indexed by the next at most $g$ bits of a query. Each of the at most $2^g$ entries stores the longest matching length up to the next grid point and the smallest and largest separators that share this matching prefix.
  \item On an insertion, updating the records takes $\poly(w)$ time, and rebuilding the direct tables of all modified prefixes takes $2^g\poly(w) = O(r^{1/128}\poly(w))$ time, which is far below $r^{1/3}$.
\end{itemize}

\hd{Population thresholds.}
Define the doubly exponential thresholds
\[
  \tau_0 = 1,\qquad \tau_i = r^{2^{i-1}}\quad(1 \le i \le D),
\]
represented as $\min(\tau_i, s+1)$ for comparisons. Since $D - 1 > D/2$, we have $\tau_D > r^{2^{D/2}} \ge s$, so even the empty prefix has population less than $\tau_D$.

For every occurring grid prefix $P$, every longer grid position $j$, and every threshold $i \in \{0,\dots,D-1\}$ that the population of $P$ can reach, we attach a growing exact dictionary $\cE$ from \cref{sec:shortening}. It is initialized lazily on its first insertion and addressed directly from an array in the record of $P$. It indexes the extensions $Q$ of $P$ at grid position $j$ whose population reaches $\tau_i$, stored as zero-padded words. An extension may be added early, once $\mu(Q) \ge \tau_i/4$, so queries check $\mu(Q) \ge \tau_i$ using the live count in the record of $Q$. We set the budget parameter of this dictionary to
\[
  b'_0 = \floor{(\lg r)/128},\qquad b'_i = \floor{(\lg\tau_i)/128}\quad(i > 0).
\]
Since $12/128 < 1/8$, \cref{thm:shorten} shows that each insertion, including the overhead of growing and initialization, takes at most $\tau_i^{1/8}$ time (or $r^{1/8}$ for $i = 0$) and adds as many words of space per stored extension, up to a constant factor.

\begin{lemma}[Cancellation: the cost of a threshold test]\label{lem:cancel}
Let $c_1 \ge 2$ be an absolute constant that is a power of two, and suppose that every instance of $\cP$ with parameter $J' \le c_1D$ and budget $b' \ge b/256$ satisfies \cref{thm:P}. Let $P$ be a confirmed prefix with $\mu(P) \le \tau_{i+d}$, where $1 \le d$ and $i + d \le D$. Then testing whether an extension $Q$ of $P$ in the query satisfies $\mu(Q) \ge \tau_i$ takes worst-case time
\begin{equation}\label{eq:testcost}
  O\bigl(A\cdot d\cdot G(c_1d)\bigr).
\end{equation}
Moreover, the dictionaries of all prefixes, lengths, and thresholds of the block use $O((s/r)\,r^{1/3})$ words in total.
\end{lemma}

\begin{proof}
Put $\mu = \mu(P)$. Extensions of $P$ of a fixed length are disjoint, so the dictionary for $(P, j, i)$ stores at most $4\mu/\tau_i$ entries, and since it is a growing dictionary, its active capacity $M$ is $O(\mu)$, even while a promotion is in progress. Since $\mu \le \tau_{i+d}$, the factors $2^i$ and $\lg r$ cancel:
\begin{itemize}
  \item for $i > 0$, $\lg(2M) = O(2^{i+d-1}\lg r)$ and $b'_i = \Theta(2^{i-1}\lg r)$, so $(\lg(2M))/b'_i = O(2^d)$;
  \item for $i = 0$, $\lg(2M) = O(2^{d-1}\lg r)$ and $b'_0 = \Theta(\lg r)$, so again $(\lg(2M))/b'_0 = O(2^d)$.
\end{itemize}
Hence $T = 1 + \floor{\log_{R_i}M} = O(2^d)$, where $R_i = 2^{b'_i}$, and by~\eqref{eq:ellprime} the recursive ordered query has parameter
\[
  J' = \max\{2, \ceil{\lg(\ell'/b'_i)}\} = O(\lg T) \le c_1d .
\]
The induction hypothesis for $J'$ gives query time $O(AJ'G(J')) = O(A\,d\,G(c_1d))$, since $G$ is non-decreasing. Every budget satisfies $b'_i \ge \floor{(\lg r)/128} \ge b/256$; we verify admissibility of these instances in \cref{sec:closing}.

For the space bound, note that populations only grow. For fixed $(P, j)$ and $i > 0$, all promotions, including unfinished ones, occupy $O((\mu/\tau_i)\,\tau_i^{1/8}) = O(\mu/\tau_i^{7/8})$ words; for $i = 0$ they occupy $O(\mu\,r^{1/8})$ words. Summing $\mu(P)$ over the disjoint prefixes $P$ of a fixed length gives the number of separators, $O(s/r)$. Multiplying by $\poly(w)$ for all pairs of lengths, all thresholds, and the metadata gives $O((s/r)\,r^{1/3})$ words. To ensure that empty dictionaries take no space, we reserve arenas for the growing copies by pointer arithmetic.
\end{proof}

\hd{Reduction to monotone rank search.}
We apply \cref{prob:rank} with $N = N_{\mathrm{grid}}$, where position $N_{\mathrm{grid}}$ is a sentinel beyond the full length $\ell$. For a query key, define the \emph{rank} $\rho(j)$ of grid position $j$ as the number of thresholds among $\tau_0, \dots, \tau_{D-1}$ that the query's prefix at position $j$ attains. Each record stores the exact rank of its prefix, and missing prefixes and the sentinel have rank $0$.
\begin{itemize}
  \item The function $\rho$ is non-increasing, $1 \le \rho(0) \le D$ when the index is nonempty, and $\rho(N) = 0$.
  \item A confirmed prefix $P$ at position $a$ with rank $\rho(a)$ attains $\tau_{\rho(a)-1}$ but not $\tau_{\rho(a)}$, so $\mu(P) < \tau_{\rho(a)}$.
  \item The test ``$\rho(x) > \rho(a) - \gap$?'' is exactly the test ``$\mu(Q) \ge \tau_{\rho(a) - \gap}$?'' for the query's prefix $Q$ at position $x$. By \cref{lem:cancel} with $i = \rho(a) - \gap$ and $d = \gap$, it costs at most $\gap\,F(\gap)$ in units of $O(A)$, where
  \[
    F(\gap) = G(c_1\gap).
  \]
  \item Once \cref{thm:rank} returns the last grid position $j^*$ of positive rank and its record $P^*$, one lookup in the direct table of $P^*$ returns the longest matching bit prefix and the extreme separators that share it. If the full key occurs, it is both neighbors. Otherwise, all separators that share the longest matching prefix lie on the same side of the query, as determined by the first differing bit; the nearest extreme among them is one neighbor, and its neighbor in the sorted list of separators is the other.
\end{itemize}

\begin{proof}[Proof of \cref{prop:route}]
By the reduction above, a query is an instance of \cref{prob:rank} with $\lg N_{\mathrm{grid}} = O(J)$, fee function $F(\gap) = G(c_1\gap)$, and test costs measured in units of $O(A)$, followed by $O(1)$ further work. \Cref{thm:rank} therefore bounds the query time by $O(A\,(J\cdot G(c_1) + D\lg D\cdot G(c_1D)))$. The space bound is part of \cref{lem:cancel}. Maintaining the records and direct tables takes $2^g\poly(w) = o(r^{1/3})$ time per separator insertion, and \cref{sec:scheduling} schedules the promotions within $O(r^{1/3})$ worst-case time per separator insertion.
\end{proof}

\subsection{Choosing the parameters}\label{sec:balancing}

We now choose $D$ for all $J$ above a fixed cutoff, apply \cref{prop:route}, and derive the function $G(J)$. With $p = \ceil{\lg J}$ as in \cref{sec:P}, set
\[
  m = p - \ceil{g(p)} + \ceil{\lg p}\qquad\text{and}\qquad D = 2^m .
\]
Since $g(p) = \Theta(\sqrt{p\lg p})$, we have $m \to \infty$ and $m + \lg c_1 < p - 1$ for all large $p$. Hence $D \ge 4$ and $c_1D < J$, so the strong induction is well founded. By \cref{prop:route}, routing inside one block costs
\begin{equation}\label{eq:perlevel}
  O\bigl(A\,(J\cdot G(c_1) + D\,m\cdot G(c_1D))\bigr),
\end{equation}
where the hidden constant does not depend on $C$ or $A$.

\hd{Balancing: where $2\lg p$ comes from.}
The search tree has $O(1 + J/D) = O(J/D)$ levels (\cref{sec:hierarchy}), so summing~\eqref{eq:perlevel} along a root-to-leaf path costs
\[
  O\Bigl(AJ\Bigl(\frac{J}{D}\,G(c_1) + m\,G(c_1D)\Bigr)\Bigr).
\]
To close the induction, both terms in the parentheses must be much smaller than $G(J)$.
\begin{enumerate}
  \item \emph{First term.} Since $J \le 2^p$, we have $J/D \le 2^{p-m} = 2^{\ceil{g(p)} - \ceil{\lg p}} \le G(J)/p$.
  \item \emph{Second term.} We need $G(J)/G(c_1D)$ to exceed $m \le p$ by a large constant factor. Since $\lambda$ is non-decreasing, for all $1 \le y \le p$,
  \begin{equation}\label{eq:decay}
    g(p) - g(y) \ge \bigl(\sqrt{p} - \sqrt{y}\bigr)\sqrt{\lambda(p)} \ge \frac{(p-y)\sqrt{\lambda(p)}}{2\sqrt{p}} .
  \end{equation}
  Since $G(c_1D) = 2^{\ceil{g(m + \lg c_1)}}$, take $y = m + \lg c_1$, so that $p - y \ge g(p) - \lg p - \lg c_1 - 1$. Since $g(p)\sqrt{\lambda(p)}/\sqrt{p} = \lambda(p) = O(\lg p)$, inequality~\eqref{eq:decay} gives
  \[
    g(p) - g(m + \lg c_1) \ge \frac{\lambda(p)}{2} - \frac{(\lg p + \lg c_1 + 1)\sqrt{\lambda(p)}}{2\sqrt{p}} \ge \frac{\lambda(p)}{2} - 1
  \]
  for all large $p$. Exponentiating, and allowing one bit for rounding,
  \begin{equation}\label{eq:slack}
    \frac{G(J)}{G(c_1D)} \ge 2^{\lambda(p)/2 - 2} \ge 2^{C/2 - 2}\,p .
  \end{equation}
\end{enumerate}
The calculation shows why $\lambda$ has the form $C + 2\ceil{\lg v}$. Shrinking the scale from $J = 2^p$ to $D \approx 2^{p - g(p)}$, which the first term requires, gains a factor of only about $2^{\lambda(p)/2}$ in $G$, and this factor must absorb the loss $m \approx p$ of the multi-scale search, so $\lambda(p)$ must be at least $2\lg p$ plus a large constant. The factor $2^{C/2 - 2}$ in~\eqref{eq:slack} can be made as large as we like. It closes the induction, and it also provides the slack $G(J) \ge 256\,G(c_1D)$ needed for admissibility.

\section{Worst-Case Bounds, Block Splits, and the Induction}\label{sec:worstcase}

We now assemble the ordered index $\cP(N,\ell,b)$ with worst-case guarantees and complete the proof of \cref{thm:P}. Three tools handle all background maintenance: a scheduling lemma (\cref{sec:scheduling}), atomic publication (\cref{sec:publication}), and a synchronized schedule for block splits (\cref{sec:hierarchy}). \Cref{sec:closing} treats leaves and base cases and closes the induction.

\subsection{Scheduling items of maximum size}\label{sec:scheduling}

Promotions of prefixes (\cref{sec:pop}) and splits of internal and bottom blocks (\cref{sec:hierarchy,sec:linear}) are instances of the same abstract scheduling problem. It is a variant of the cup game of Dietz and Sleator~\cite{DS87}, in which an adversary pours water into $n$ cups and the player repeatedly empties the fullest cup; their analysis shows that no cup ever holds more than $O(\lg n)$ times the water poured between two emptyings. Our variant also creates and splits items, so we include a short proof with an exponential potential.

\begin{lemma}[Scheduling items of maximum size]\label{lem:schedule}
A collection of items grows over discrete ticks: in each tick, one item grows by $1$ or a new item of size $1$ is created. Let $S \ge w^3$ be a target size, and group the ticks into aligned windows of length $W_S = 2^{\floor{\lg(S/w^2)}}$. At the start of each window, select a largest item of size at least $S$, if any, and by the end of the window either remove it or replace it by two items whose sizes stay below $S$ until the end of the window. Then, over any sequence of $2^{O(w)}$ ticks, every waiting item and the item in service have size at most $S + O(W_Sw)$, which is less than $1.05\,S$ for large $w$.
\end{lemma}

\begin{proof}
Put $\epsilon = 1/(2W_S)$ and consider the potential $\Phi = \sum_X(1+\epsilon)^{(\lvert X\rvert - S)^+}$ over all items $X$, where $x^+ = \max(0,x)$. Consider one window, and let $\Phi_{\max}$ be the largest summand at its start.
\begin{itemize}
  \item The items present at the start of the window grow by $W_S$ in total during the window. Since $(1+\epsilon)^{(x + \delta - S)^+} - (1+\epsilon)^{(x - S)^+} \le \Phi_{\max}\bigl((1+\epsilon)^\delta - 1\bigr)$ for every such item and the function $\delta \mapsto (1+\epsilon)^\delta - 1$ is superadditive, their summands increase by at most $\Phi_{\max}((1+\epsilon)^{W_S} - 1) \le \Phi_{\max}(e^{1/2} - 1) < 0.65\Phi_{\max}$ in total.
  \item An item created during the window has size at most $W_S < S$ at its end and contributes $1$; there are at most $W_S$ such items. Replacement items stay below $S$ and contribute at most $2$.
  \item If $\Phi_{\max} > 1$, a selection takes place, and removing the selected item, whose summand was $\Phi_{\max}$ at the start of the window, subtracts at least $\Phi_{\max}$.
\end{itemize}
Hence $\Phi$ increases by at most $W_S + 2$ per window. Initially $\Phi$ is at most the number of items, so after $2^{O(w)}$ ticks we still have $\Phi \le 2^{O(w)}$ at every window boundary. This forces $(\lvert X\rvert - S)^+ = O(w/\lg(1+\epsilon)) = O(W_Sw)$ for every item at window boundaries, and within a window an item grows by at most $W_S$ more. Finally, $W_Sw \le S/w$, so the bound is less than $1.05S$ for large $w$.
\end{proof}

\hd{Application to promotions.}
At threshold $i = 0$, we insert each extension into its dictionary as soon as it first occurs, at cost $O(r^{1/8})$. For each triple consisting of a prefix $P$, a grid position $j$, and a threshold $i > 0$, we count separator insertions below $P$ as ticks and apply \cref{lem:schedule} to the unindexed extensions of $P$ at position $j$, with target size $S = \tau_i/4$; we track the largest unindexed extension in an ordered tree with $\poly(w)$ update time. A promotion costs $O(\tau_i^{1/8})$, which is much less than $W_S$, so it fits in one window, and queries see the last completed version until it is published atomically (\cref{sec:publication}). By \cref{lem:schedule}, every unindexed extension has population less than $1.05\,\tau_i/4 < \tau_i$, even while it is being inserted. Each separator insertion affects $\poly(w)$ schedules and performs $\poly(w)$ units of background work, so the routing index spends $O(r^{1/3})$ worst-case time per separator insertion.

\subsection{Atomic publication and arrays without initialization}\label{sec:publication}

\hd{Two-slot versioned publication.}
In every live index, both in \cref{sec:pop} and in the block hierarchy below, at most one long insertion is prepared at a time. We store two slots for every mutable word, together with a single counter \texttt{committed\_version}.
\begin{itemize}
  \item On the first write to a word during a pending insertion, the newest committed value is kept in one slot and the new value is written to the other; later writes go to the new slot.
  \item The background construction reads the latest slot, and live queries read the newest committed slot.
  \item Incrementing \texttt{committed\_version} publishes the entire long insertion atomically in $O(1)$ time. Newly allocated words are initialized before publication, and version numbers never exceed the number of insertions.
  \item A paused background task saves its stack pointer and a fixed set of registers in its own workspace in $O(1)$ time, and live queries use separate scratch space.
\end{itemize}

\hd{Arrays without initialization.}
To create empty instances without a pass over their capacity, we represent arrays with default value zero by a list of initialized indices and an inverse array: a cell is initialized if and only if its inverse entry points into the current list and the list points back. Setting the length of the list to $0$ resets the entire array in $O(1)$ time.

\subsection{The block hierarchy and block splits}\label{sec:hierarchy}

\hd{Scales and depth.}
For capacity $N$, the root has scale $s_0 = 2^{\ceil{\lg(4N)}}$, and a scale $s > 2^{2b}$ has child scale
\[
  r = 2^{\max\{b,\ \ceil{(\lg s)/2^{D/2}}\}} ;
\]
the hierarchy stops at the first \emph{leaf scale} that is at most $2^{2b}$. Until the floor $b$ takes effect, after $i$ levels we have $\lg s \le (\ell + 3)/2^{iD/2} + 2$, so the number of levels is $O(1 + J/D)$. Every child scale satisfies $\lg r \ge b$, $r/s = o(1)$, and all assumptions of \cref{sec:pop}.

\hd{Blocks.}
Each level partitions the key universe into ordered blocks that refine the partition of the level above; initially each level has a single block. Each block has a permanent starting key, a count of its keys, pointers to its neighbors on the same level, and a stable descriptor. Every internal block stores the routing index of \cref{sec:pop} over the starts of its children; a block with a single child is represented by that child's handle alone until its first split. A split cuts at an existing child start and keeps the original descriptor for the left part. The root never splits.

\hd{When blocks split.}
Count one tick per insertion into $\cP$, and update the counts of the blocks along the insertion path. At each non-root scale $s$, run \cref{lem:schedule} with $S = s$ on aligned windows of length $W_s = 2^{\floor{\lg(s/w^2)}}$, all measured on the same global clock. Adjacent window lengths differ by a power-of-two factor of at least $8$, so child windows nest inside parent windows; in particular, the $3/4$ point of a window of scale $s$ is a boundary of the windows of every smaller scale. At the start of a window, pick a largest block $X$ of scale $s$ with at least $s$ keys, tracked in a balanced tree of sizes with $\poly(w)$ work (or in $O(1)$-time linked size buckets in \cref{sec:linear}). Every split, of a leaf or of an internal block, ends in the same way: during the third quarter of its window, the splitting block stages the insertion of its new right start into the routing index of its parent, and at the $3/4$ point of its window it publishes the split and commits that insertion atomically (\cref{sec:publication}). Leaves are treated in \cref{sec:closing}; here we describe how an internal block $X$ prepares the two routing indexes that replace its own.

\hd{Copy, log, and replay.}
The difficulty is that $X$ must copy the starts of its children while those children, of scale $r$, may themselves split and insert new starts into the live routing index of $X$. We handle this with the standard technique of global rebuilding: copy the current state, log the changes made in the meantime, and replay the log. The preparation consists of three phases, followed by publication.
\begin{enumerate}
  \item \emph{Copy.} Let $\sigma$ be the size of $X$ at the start of its window. The split task walks along the linked list of the children of $X$ from left to right. The walk maintains a \emph{frontier} $f$, which is the start of the next child it will visit, with $f = \infty$ once the walk has ended. For each child, in one atomic step, it reads the child's start and size and advances $f$ to the start of the next child. It then inserts the start into a private routing index \texttt{left\_copy}, until the scanned weight reaches $\sigma/2$. It then fixes the \emph{cut} at the next child start and inserts the remaining starts into a second private index \texttt{right\_copy}. A child that splits before the walk reaches it simply appears as two children in the walk.
  \item \emph{Log.} Whenever a child of $X$ publishes a split whose new start precedes the frontier $f$, it appends the new start to a log of $X$, in addition to committing it into the live index of $X$ as usual. The comparison with $f$ and the append take $O(1)$ time. A split whose new start follows $f$ creates a child that the walk visits later.
  \item \emph{Replay.} After the walk, the split task removes the entries of the log one at a time and inserts each new start into \texttt{left\_copy} if it precedes the cut, and into \texttt{right\_copy} otherwise.
  \item \emph{Publication.} At the $3/4$ point of its window, $X$ atomically switches its descriptor to \texttt{left\_copy}, installs \texttt{right\_copy} as a new block, updates links and sizes, and commits the insertion of the cut into the routing index of its parent.
\end{enumerate}
Throughout, $X$ counts the insertions that fall into its left part, namely those below the frontier before the cut is fixed and those below the cut afterwards, so that the sizes of both halves are known at publication.

We verify that this protocol is correct and meets its deadlines.
\begin{enumerate}
  \item \emph{Deadlines.} Inserting one start into a routing index costs $O(r^{1/3}) = o(W_r)$ work (\cref{sec:scheduling}), which the split task performs at $O(1)$ work per tick. The walk inserts fewer than $16s/r$ starts, and by the midpoint of the window of $X$ there has been time for $\Omega(s/(w^2r^{1/3})) \gg s/r$ insertions, so the walk finishes before the midpoint. By \cref{lem:schedule}, at most one block of scale $r$ splits per child window, so the log receives at most one entry per child window, at the $3/4$ point of that window, and each entry is replayed within $o(W_r)$ ticks. Hence the at most $W_s/W_r$ entries logged during the walk are replayed within $o(W_s)$ further ticks, and from then on each entry is replayed before the child window in which it was logged ends. Since the $3/4$ point of the window of $X$ is a boundary of child windows, the log is empty at publication, and no child is in the middle of inserting into the live index of $X$.
  \item \emph{Consistency.} At publication, \texttt{left\_copy} and \texttt{right\_copy} together contain exactly the starts of the current children of $X$: the start of every child was either read by the walk and copied, or created by a split behind the frontier and then logged and replayed. A split ahead of the frontier creates a child that the walk reads later. This also covers a child that was created behind the frontier and splits again before publication. Its new start lies between its own start and the next child start, which is at most $f$ because the walk visits children in increasing order of their starts. So the new start also precedes the frontier and is logged. (Marking each child as scanned when the walk reads it would not suffice, since such a child was never read.) Until publication, queries use the live routing index of $X$, which every child split updates as before.
  \item \emph{Balanced cut.} Every child has size at most $1.05r < 2r$, and at most $W_s$ insertions occur during the window. So at publication both parts differ from $\sigma/2$ by at most $2r + 2W_s$; in particular the cut is internal, and both halves have size in $[s/3, 3s/4]$, which stays below $s$ for the rest of the window. Together with \cref{lem:schedule}, this shows by simultaneous induction that every block has size in $[s/3, 1.05s]$ after its first split and that every internal block has at most $1 + 6s/r < 16s/r$ children.
  \item \emph{The parent.} During the third quarter of its own window, $X$ finds its live parent by routing from the root with $\poly(w)$ work and stages the insertion of its new right start into the routing index of the parent. This takes $O(s^{1/3}) \ll W_s$ time. No coarser block publishes a split in the interior of the window of $X$, because coarser blocks publish only at boundaries of windows of scale $s$, and at most one block of scale $s$ splits per window, so at most one block inserts into a given parent at a time. If the parent is itself preparing a split, this insertion becomes an entry of the parent's log if the new start precedes the parent's frontier, and the argument above applies one scale higher.
\end{enumerate}

\subsection{Leaves, base cases, and the proof of \texorpdfstring{\cref{thm:P}}{Theorem 4.1}}\label{sec:closing}

\hd{Leaves.}
A leaf has scale at most $2^{2b}$ and hence at most $2^{2b+1}$ keys. We represent it as a static ordered structure: a grid of step $\max(1, \floor{b/128})$, a static dictionary of \cref{lem:static} for each grid length, binary search over the grid, and direct tables for the final match. Queries take $O(J)$ time, and the structure is rebuilt from scratch in $2^{3b}\poly(w)$ time and space. On an insertion into a leaf, we rebuild it immediately. On a leaf split, we cut at the median in the first tick and rebuild both halves immediately, routing between them by one comparison until publication at the $3/4$ point; the new right start is staged in the parent during the third quarter. One tick, consisting of an ordinary insertion and possibly a leaf split elsewhere, fits easily within the insertion budget $2^{8b}$. If a neighbor is missing within a leaf, we take the extreme key of the adjacent leaf.

\hd{Base cases.}
For $J \le J_0$, where $J_0$ is a fixed cutoff, we use the same grid of step $\max(1, \floor{b/128})$ over the entire input and maintain the occurring prefixes at each grid length with the time groups $\Gamma_\Delta$ of \cref{sec:timegroups} for $R = 2^b$, except that each group is stored in a static dictionary of \cref{lem:static} instead of a recursive index. Each step of the binary search checks at most $1 + \log_RN \le 1 + 2^J \le 1 + 2^{J_0} = O(1)$ groups, plus the two newest keys. This gives $O(1)$ query time, which is covered by choosing $A$ large enough for $J \le J_0$, worst-case insertion time $2^b\poly(w) \le 2^{8b}$, and space $N2^b\poly(w)$.

\hd{Closing the induction.}
We now prove \cref{thm:P} for $J > J_0$, assuming it for all smaller parameters.
\begin{enumerate}
  \item \emph{Query time.} Summing~\eqref{eq:perlevel} over the $O(1 + J/D)$ levels and adding $O(J)$ for the leaf gives, for an absolute constant $C_2$ that does not depend on $C$ or $A$,
  \[
    C_2AJ\Bigl(\frac{J}{D}\,G(c_1) + m\,G(c_1D)\Bigr) \le C_2AJ\,G(J)\Bigl(\frac{G(c_1)}{p} + 2^{2 - C/2}\Bigr) \le AJ\,G(J),
  \]
  by the bound $J/D \le G(J)/p$, by~\eqref{eq:slack}, and by $m \le p$. The constants are fixed in the following order. First fix the constants $C_h$ and $c_1$ of key shortening. Next choose $C$ so large that $C_2\cdot 2^{2 - C/2} \le 1/2$ and $2^{C/2 - 2} \ge 256$. Next choose the cutoff $J_0$ so large that $C_2\,G(c_1)/p \le 1/2$, $c_1D < J$, and all asymptotic estimates hold. Finally choose $A$ large enough to cover the finite range $J \le J_0$.
  \item \emph{Admissibility of recursive calls.} Every recursive call in \cref{lem:cancel} has $J' \le c_1D < J$ and $b'_i \ge b/256$. Since $b \ge c_0\ceil{\lg w}\,G(J)$ and $G(J) \ge 256\,G(c_1D) \ge 256\,G(J')$ by~\eqref{eq:slack}, every recursive call satisfies $b'_i \ge c_0\ceil{\lg w}\,G(J')$, which is condition~\eqref{eq:admissible}.
  \item \emph{Insertion time and initialization.} Outside the leaves, the online work per tick is $\poly(w)$: routing along the insertion path, maintaining the size queues, and $O(1)$ work for each active background task on each level. Leaves take $2^{3b}\poly(w) \ll 2^{8b}$. Initialization creates a single path of empty blocks with uninitialized arrays in $\poly(w) \le 2^{8b}$ time.
  \item \emph{Space.} At scale $s$, at most $O(1 + N/s)$ blocks are ever created, since each completed split increases the number of blocks by one and all blocks created by splits have size at least $s/3$. By \cref{lem:cancel}, the routing indexes at an internal scale use $O((1 + N/s)(s/r)\,r^{1/3}) = O(N/r^{2/3})$ words, because $s \le s_0 = O(N)$. Summed over the $\poly(w)$ levels, this is $O(N)$ because $\lg r \ge b$. Leaf buffers of size $2^{3b}\poly(w)$ can be reused, and the total space, including suspended stacks and scratch space, is well within $(1 + N)2^{8b}$ words.
\end{enumerate}
This completes the proof of \cref{thm:P}.

\section{Linear Space and the Proof of the Upper Bound}\label{sec:linear}

With \cref{thm:P} in hand, a linear-space structure needs only one more layer of bottom blocks. \Cref{sec:bottom} describes this layer and \cref{sec:final} derives \cref{thm:upper}.

\subsection{Bottom blocks}\label{sec:bottom}

We support up to $n$ insertions of distinct $w$-bit keys in $O(n)$ words of space, including shared tables, with one of two choices of the budget parameter $b$.
\begin{itemize}
  \item \emph{Balanced.} Let $J_w = 2 + \ceil{\lg w} = L + O(1)$ and $b = \ceil{c_0\ceil{\lg w}\,G(J_w)}$. Then $J \le J_w$, and $b = o(\lg n)$ for large $n$.
  \item \emph{Asymmetric.} Let $b = \floor{2^{-K-5}\floor{\lg n}}$. Then $\ell/b = w/b = O(2^K)$, so $J \le K + O(1)$ is a constant as $n$ grows.
\end{itemize}
In both cases, condition~\eqref{eq:admissible} holds with $\ell = w$ for all large $n$. Let $r_* = 2^{16b}$. We partition the keys into ordered \emph{bottom blocks} of scale $r_*$, initially a single block, kept in a doubly linked list that stores the smallest and largest key of each block. A single top-level instance of $\cP$ stores the starts of the blocks and has capacity $\ceil{8n/r_*} + 2$.
\begin{itemize}
  \item \emph{Space.} By \cref{thm:P}, the top index uses $O((n/r_*)2^{8b}) = O(n/2^{8b}) = o(n)$ words. Together with the bottom blocks, which use $O(n)$ words, and the global table of \cref{sec:fold}, which uses $o(n)$ words, the total space is $O(n)$ words.
  \item \emph{Splits at $O(1)$ cost per insertion.} We run \cref{lem:schedule} at scale $r_*$, with windows of length $W_{r_*} = 2^{\floor{\lg(r_*/w^2)}}$, and cut a selected block at its median. After the first split, every block has size in $[r_*/3, 1.05r_*]$, so at most $3n/r_* + 1$ blocks ever exist. To find a largest block of size at least $r_*$ in $O(1)$ time, rather than with a $\poly(w)$-time tree, we keep doubly linked buckets for the sizes at least $r_*$, ordered by size and restricted to nonempty sizes: a block that reaches size $r_*$ joins the first bucket, an increment moves a block to the next bucket, and a publication removes one entry and adds two blocks of size below $r_*$. The bucket heads use $O(r_*) = o(n)$ words. One insertion into $\cP$ takes at most $2^{8b} \ll W_{r_*}/4$ time, so it finishes within a quarter-window at $O(1)$ work per insertion and is published atomically (\cref{sec:publication}). The first split initializes the empty top index and inserts both starts within the same allowance; while only one block exists, queries go directly to it.
  \item \emph{Balanced bottom blocks.} We store each bottom block in a 2--3 tree augmented with subtree sizes. Search, insertion, and splitting at the median rank each take $O(1 + \lg r_*) = O(b)$ worst-case time. To split at the median, descend to the median rank and assemble the left and right trees bottom-up by joining along the spine; at each node of the path, each side receives at most two complete subtrees and one partial tree, so the height differences telescope and the split takes time linear in the height $O(\lg r_*)$. A split is performed in its first tick, and queries choose between the two halves by one comparison until publication. If a predecessor or successor is missing within a block, we return the extreme key of the adjacent block.
  \item \emph{Asymmetric bottom blocks.} We store each bottom block as a sorted array together with a static dictionary of \cref{lem:static}. A lookup inside the block takes $O(1)$ time, and an insertion or a median split rebuilds the block in $r_*\poly(w) \le n^{\varepsilon/2}\poly(w) = O(n^\varepsilon)$ worst-case time.
\end{itemize}

\subsection{Statement and proof of the upper bound}\label{sec:final}

We now state our upper bound formally; \cref{thm:upper} is the formal version of \cref{thm:upper-informal}. For $x \ge 16$, define
\begin{equation}\label{eq:T}
  \cT(x) = x\cdot 2^{\sqrt{\lg x \,(2\lg\lg x + C')}} = x^{1 + o(1)},
\end{equation}
where $C'$ is a sufficiently large constant, chosen after $C$, so that it depends only on $c$. For $x < 16$, set $\cT(x) = \cT(16)$, a constant.

\begin{theorem}[Upper bound]\label{thm:upper}
Fix an integer constant $c \ge 2$. Let $n$ be the capacity, let $2\ceil{\lg n} \le w \le c\ceil{\lg n}$, let the keys lie in $[2^w]$, and put $L = \lg\lg n$. There is a deterministic insertion-only dictionary on the uniform word RAM (see \cref{sec:framework}) that starts empty, uses $O(n)$ words of space, including all shared tables, and $O(n)$ initialization time, and that has the following guarantees.
\begin{enumerate}
  \item \textbf{Balanced bound.} Insertions, lookups, and predecessor and successor queries each take worst-case time $O(\cT(L)) = L^{1+o(1)}$.
  \item \textbf{Asymmetric bound.} For every fixed $\varepsilon \in (0,1)$ and all sufficiently large $n$, put $K = 1 + \ceil{\lg(1/\varepsilon)}$. Then insertions take worst-case time $O(n^{\varepsilon})$ and lookups take worst-case time $O(\cT(K))$, where the constant in $O(\cT(K))$ does not depend on $\varepsilon$.
\end{enumerate}
The constants hidden in $O(\cdot)$ depend only on $c$.
\end{theorem}

\hd{The function $\cT$.}
The constant $C'$ is large enough to absorb additive constants in the argument: if $x \ge 1$ and $J \le x + a$ for a constant $a$, then $J\,G(J) = O(\cT(x))$, where the hidden constant depends only on $a$ and $C$. Indeed, for $x < 16$ both sides are constants. For $x \ge 16$, let $q = \ceil{\lg J}$, so that $q \le \lg x + a'$ and $\ceil{\lg q} \le \lg\lg x + a' + 1$ for a constant $a'$ that depends only on $a$. Then $G(J) = 2^{\ceil{g(q)}} \le 2\cdot 2^{\sqrt{q\,(C + 2\ceil{\lg q})}}$, and
\[
  q\,(C + 2\ceil{\lg q}) \;\le\; (\lg x + a')(2\lg\lg x + C + 2a' + 2) \;\le\; \lg x\,(2\lg\lg x + C'),
\]
where the last step uses $1 \le \lg\lg x \le \lg x$ and holds once $C'$ is large enough in terms of $C$ and $a'$. Hence $J\,G(J) \le 2(x + a)\,2^{\sqrt{\lg x\,(2\lg\lg x + C')}} = O(\cT(x))$.

\hd{Balanced bound.}
Since $2\ceil{\lg n} \le w \le c\ceil{\lg n}$, we have $J_w = L + O(1)$. The 2--3 trees take $O(b)$ time and the top index takes $O(JG(J))$ time, so every operation takes $O(J_w\,G(J_w)) = O(\cT(L)) = L^{1+o(1)}$ worst-case time, by the property of $\cT$ above, and this covers insertions, lookups, and predecessor and successor queries.

\hd{Asymmetric bound.}
Here $J \le K + O(1)$, so by the property of $\cT$ above, lookups take worst-case time $O(\cT(K))$, with a constant that does not depend on $\varepsilon$, and insertions take worst-case time $O(n^\varepsilon)$. To invert, let $d$ be a large constant and choose $K$ as large as possible with lookup time at most $d$. Then $K = d/2^{\sqrt{p_d(2\lg p_d + O(1))}}$ with $p_d = \lg d$, because the $O(1)$ term in the exponent absorbs constant and polynomial-in-$p_d$ factors, and $\varepsilon = 2^{-\Theta(K)}$. This gives insertions in worst-case time
\[
  O\!\left(n^{\,2^{-d/2^{\sqrt{p_d(2\lg p_d + O(1))}}}}\right) = O\!\left(n^{\,2^{-d^{1-o(1)}}}\right).
\]

\hd{Uniformity.}
All parameters and schedules are computed with exact integer arithmetic in $\poly(w)$ time and space. For instance, $\ceil{g(v)}$ is the ceiling of the square root of $v\,(C + 2\ceil{\lg v})$. Since $2^p = O(1 + \lg w)$ and $G(J) = J^{o(1)}$, all indices, ranks, and counters used by queries fit in single words, and the quantities used only in the analysis ($e_i$, $R_i$, $n_i$) are never computed. This completes the proof of \cref{thm:upper}.

\section{A Simpler Construction with Exponent 1.62}\label{sec:simple}

Most of the machinery of our upper bound serves two purposes: bringing the exponent of $L$ down to $1 + o(1)$, and making insertions fast in the worst case. If we settle for some fixed exponent below $2$ and for amortized insertion times, a much simpler version of the construction suffices. This section describes that version. Its goal is the following theorem, in which $\varphi = (1+\sqrt5)/2 \approx 1.618$ is the golden ratio.

\begin{theorem}[Simpler construction]\label{thm:simple}
For every constant $\alpha$ with $\varphi < \alpha < 2$, there is a deterministic insertion-only dictionary for up to $n$ keys from $[n^2]$ that uses $O(n)$ words of space, answers lookups and predecessor and successor queries in worst-case time $O(L^\alpha)$, and performs insertions in amortized time $O(L^\alpha)$, where $L = \lg\lg n$.
\end{theorem}

The simpler version keeps the three essential ingredients of the main construction: huge nodes, popularity levels whose thresholds square from one level to the next, and key shortening. It changes three things. Searching inside a node uses one level of batching (\cref{sec:simple-search}) instead of the multi-scale search of \cref{sec:rank-algorithm,sec:rank-analysis}. The induction proves a polynomial bound $A\cdot J^\alpha$ instead of $A\cdot J\cdot G(J)$ (\cref{sec:simple-induction}), so the function $G$ and the balancing of \cref{sec:balancing} are not needed. Finally, all maintenance work is done immediately and paid for by amortization (\cref{sec:simple-amortized}), so the scheduling, publication, and splitting machinery of \cref{sec:worstcase} is not needed either. The first two ingredients cannot simply be dropped: without popularity levels every membership question in a huge node costs about $D$, and with more slowly growing thresholds the tree has about $J/\lg D$ rather than $J/D$ levels; in both cases the total remains about $J^2$, up to lower-order factors. Key shortening is what makes a test that allows a drop of $k$ levels cost about $k$, regardless of the size of the node.

\subsection{Searching inside a node with one level of batching}\label{sec:simple-search}

We solve \cref{prob:rank} with strategy~3 of \cref{sec:rank-intuition}, extended to general fees.

\begin{lemma}[One level of batching]\label{lem:onebatch}
For every integer $B \ge 1$, \cref{prob:rank} can be solved at total cost
\[
  O\bigl(F(1)\,(\lg N + D\,B) + D\,F(D)\,((\lg N)/B + 1)\bigr).
\]
\end{lemma}

\begin{proof}
The algorithm maintains the left endpoint $a$ with its rank $r = \rho(a) > 0$, and a right endpoint $U > a$ with $\rho(U) = 0$, initially $U = N$. It stops when $U = a + 1$ and returns $a$, which is then $j^*$. Otherwise it performs a \emph{round}, as follows.
\begin{enumerate}
  \item Set $u \gets U$. Then perform up to $B$ halvings, stopping early if $u = a + 1$. A halving tests the midpoint $x$ of $(a, u)$ with gap $1$. On a hit, $\rho(x) \ge r$, so $\rho(x) = r$, and we set $a \gets x$; on a miss, $\rho(x) \le r - 1$, and we set $u \gets x$. Throughout, $\rho(u) < r$.
  \item Check $u$ by testing it with the gaps $1, 2, 4, \dots$, capped at $r$. If all these tests miss, then $\rho(u) = 0$, and we set $U \gets u$. If a test hits, we set $a \gets u$ and $r \gets \rho(u)$; the rank drops by some $\delta \ge 1$, because $\rho(u) < r$.
\end{enumerate}
A round whose check misses shrinks the interval between $a$ and $U$ by a factor of $2^B$, or ends with $U = a + 1$, so there are at most $(\lg N)/B + 1$ such rounds. A round whose check hits lowers the rank, so there are at most $D$ such rounds. Every round performs at most $B$ halvings at cost $F(1)$ each, for a total of $O(F(1)(\lg N + B + DB))$. A check that misses costs less than $3r\,F(r) \le 3D\,F(D)$. A check that hits after a drop of $\delta$ stops at a gap of at most $2\delta$, so it costs at most $4\delta\,F(D)$; since the drops sum to at most $D$, these checks cost $O(D\,F(D))$ in total.
\end{proof}

The rank changes only when a check hits, and each check certifies its endpoint completely, so this algorithm needs none of the rechecking rules of the multi-scale search.

\subsection{The polynomial induction}\label{sec:simple-induction}

Fix $\alpha$ with $\varphi < \alpha < 2$. Since $\alpha^2 - \alpha - 1 > 0$, we have $2 - \alpha < (2\alpha - 3)/(\alpha - 1)$, and both quantities lie in $(0,1)$. Fix a constant $\delta$ strictly between them, so that
\begin{equation}\label{eq:simple-exponents}
  2 - \delta < \alpha,\qquad \tfrac32 + \tfrac{\delta(\alpha-1)}{2} < \alpha,\qquad 1 + \delta(\alpha - 1) < \alpha .
\end{equation}
The first two inequalities are equivalent to the choice of $\delta$, and the third follows from $\delta < 1$. For example, $\alpha = 1.8$ and $\delta = 1/2$ satisfy all three.

We replace \cref{thm:P} by the following claim, proved by strong induction on $J$: there is a constant $A$ such that every instance $\cP(N,\ell,b)$ with $b \ge c_0\ceil{\lg w}\,J^{\alpha-1}$ has query time at most $A\cdot J^\alpha$, amortized insertion time at most $2^{8b}$, and space at most $(1+N)\,2^{8b}$ words. The factor $J^{\alpha-1}$ in the condition on $b$ plays the role of $G(J)$ in~\eqref{eq:admissible}: it grows with $J$, so the recursive instances, whose budgets are smaller by a factor of up to $256$ but whose parameters are at most $c_1D = o(J)$, satisfy the condition as well.

For $J$ above a fixed cutoff, let $D$ be the largest power of two with $D \le J^\delta$, and build the tree of \cref{sec:hierarchy} and the popularity levels of \cref{sec:pop} with this $D$. The proof of \cref{lem:cancel} is unchanged, except that the induction hypothesis now gives a recursive query time of $A\cdot J'^\alpha$ with $J' \le c_1 k$. So a test that allows a drop of $k$ levels costs $O(A\,k^\alpha)$, that is, $k\,F(k)$ with $F(k) = O(A\,k^{\alpha-1})$, where the hidden constant depends on $c_1$ and $\alpha$ but not on $A$. Inside one node, \cref{lem:onebatch} with $\lg N_{\mathrm{grid}} = O(J)$ and $B = \ceil{\sqrt{J D^{\alpha-1}}}$ gives the cost
\[
  O\Bigl(A\,\bigl(J + D\,B + D^\alpha J/B + D^\alpha\bigr)\Bigr) = O\Bigl(A\,\bigl(J + \sqrt{J D^{\alpha+1}} + D^\alpha\bigr)\Bigr).
\]
Summing over the $O(J/D)$ levels of the tree and adding $O(AJ)$ for the leaf gives a query time of
\[
  O\Bigl(A\,\bigl(J^2/D + J^{3/2}D^{(\alpha-1)/2} + J\,D^{\alpha-1}\bigr)\Bigr) = O\bigl(A\,J^{\alpha - \eta}\bigr)
\]
for some constant $\eta > 0$, by~\eqref{eq:simple-exponents} and $D = \Theta(J^\delta)$. Since the hidden constant does not depend on $A$, this is at most $A\cdot J^\alpha$ for all $J$ above a cutoff that depends only on $\alpha$ and the absolute constants. Smaller values of $J$ are handled by the base case of \cref{sec:closing} and by choosing $A$ large enough.

\subsection{Amortized maintenance}\label{sec:simple-amortized}

Because insertions may be amortized, every piece of maintenance is carried out in full as soon as it becomes necessary, and its cost is charged to the insertions that made it necessary. Queries always see a complete structure, so their bounds remain worst-case.
\begin{itemize}
  \item \emph{Key shortening.} In the dictionary of \cref{thm:shorten}, the time group of each scale $\Delta$ consists of the keys inserted in a fixed interval of times, as in \cref{sec:timegroups}, but without the lag of two windows: we may take $E_\Delta(t) = \Delta\floor{t/\Delta}$. Whenever groups change, we rebuild the changed groups from scratch, from the largest scale to the smallest, so that every older group is complete when a younger one is built. The group of scale $\Delta$ changes once every $\Delta$ insertions and has fewer than $R\Delta$ keys, so its rebuilds cost $O(R\poly(w))$ insertions into the common ordered index per insertion, amortized, and the total over all scales stays within $2^{12b'}$.
  \item \emph{Popularity levels.} An extension is inserted into the dictionary of level $i$ at the moment its popularity reaches the threshold of that level, at cost $O(\tau_i^{1/8})$, which is charged to the $\tau_i$ separator insertions below it. Each separator insertion is charged by $\poly(w)$ extensions in this way, so the routing index of a node takes $O(r^{1/3})$ amortized time per separator insertion.
  \item \emph{Splitting nodes and blocks.} When a node of scale $s$ reaches $s$ keys, we split it at its median child and rebuild the routing indexes of both halves from scratch, at cost $O((s/r)\,r^{1/3}\poly(w))$, and insert the new separator into the parent. A node created by a split has about $s/2$ keys, so $\Omega(s)$ insertions pass through it before it splits again, and the cost per insertion is $o(1)$ per level. Bottom blocks and leaves are split in the same way.
\end{itemize}
The space bounds of \cref{lem:cancel,thm:shorten} and of \cref{sec:closing,sec:bottom} carry over unchanged.

\begin{proof}[Proof of \cref{thm:simple}]
Use the linear-space layer of \cref{sec:bottom} with the balanced choice of $b$, adapted to the new condition: $b = \ceil{c_0\ceil{\lg w}\,J_w^{\alpha-1}} = \Theta(L^\alpha)$, where $J_w = 2 + \ceil{\lg w} = L + O(1)$. Then the 2--3 trees take $O(b) = O(L^\alpha)$ time per operation, and the top-level index takes $O(J_w^\alpha) = O(L^\alpha)$ time per query and $O(1)$ amortized time per insertion into the dictionary, as in \cref{sec:bottom}.
\end{proof}

\section{The Lower Bound}\label{sec:lower}

\subsection{The game and the main lemma}\label{sec:model}

\hd{Conventions.}
We write $\lg$ for the base-$2$ logarithm, $\ln$ for the natural logarithm, and $[a] = \{0,1,\dots,a-1\}$. For a probability measure $\mu$ on a finite set $U$, we write $\mu(u) = \mu(\{u\})$ and $\mu(E) = \sum_{u\in E}\mu(u)$. A \emph{sub-measure} is a function $\nu\colon U \to [0,\infty)$; we write $\nu(E) = \sum_{u\in E}\nu(u)$ and $\|\nu\| = \nu(U)$. For $W \subseteq U$, $\mu|_W$ is the sub-measure that agrees with $\mu$ on $W$ and is $0$ elsewhere.

\hd{Cell-probe model.}
Memory consists of $S$ cells of $w$ bits, where $S \le 2^w$. A \emph{memory} is a vector $M \in [2^w]^S$, and $M[s]$ is the content of cell $s \in [S]$. For memories $M$ and $M'$, the Hamming distance $\dH(M,M')$ is the number of cells $s$ with $M[s] \ne M'[s]$; it satisfies the triangle inequality.

A deterministic dictionary for a universe $U \subseteq [2^w]$ starts from a fixed initial memory and supports the operations $\textsc{insert}(u)$ and $\textsc{lookup}(u)$ for $u \in U$. Each operation reads and writes cells adaptively. The address of each probe and the value written are deterministic functions of the operation, its argument, and the contents read so far during the operation. The cost of an operation is its number of probes (reads and writes); computation is free~\cite{Yao81}. Nothing but the memory persists between operations. The data structure may depend arbitrarily on $n$, $S$, $w$, and $U$. A sequence of operations is \emph{legal} if it starts from the empty set and never inserts a key that is already present. A $\textsc{lookup}(u)$ must return $\ind[u \in X]$, where $X$ is the set of keys inserted so far. Lookups may write to memory.

\subsubsection{The game}\label{subsec:game}

\begin{definition}[Schemes and validity]\label{def:scheme}
Fix $S \le 2^w$, a finite universe $U \subseteq [2^w]$, a probability measure $\mu$ on $U$, a \emph{depth} $h \ge 0$, an \emph{advice length} $B \ge 1$, and a \emph{density} $\rho \in (0,1]$. A \emph{scheme} consists of a set $\cV$ of at most $2^B$ \emph{advice strings} and, for each $v \in \cV$,
\begin{itemize}[leftmargin=1.5em]
\item an \emph{active set} $E_v \subseteq U$ with $\mu(E_v) \ge \rho$, and
\item for each $u \in E_v$, a read-only decision tree $\cT_{v,u}$ of depth at most $h$. Each internal node reads a cell of $[S]$ and branches on its content, and each leaf outputs $1$ (accept) or $0$ (reject). We write $\cT_{v,u}(M) \in \{0,1\}$ for its output on memory $M$.
\end{itemize}
A \emph{state} is a pair $(M,v)$ with $M \in [2^w]^S$ and $v \in \cV$. Given an \emph{acceptance cap} $P \ge 1$, a state $(M,v)$ is \emph{valid} for a key set $X \subseteq U$ if
\begin{enumerate}[label=(V\arabic*), leftmargin=2.5em]
\item\label{V1} $\cT_{v,u}(M) = 1$ for every $u \in X \cap E_v$, and
\item\label{V2} $\bigl|\{u \in E_v : \cT_{v,u}(M) = 1\}\bigr| \le P$.
\end{enumerate}
\end{definition}

\begin{definition}[The game]\label{def:game}
A game is specified by a scheme, an acceptance cap $P \ge 1$, an \emph{initial set} $X_0 \subseteq U$, a \emph{horizon} $m \ge 1$, and a \emph{cost rate} $T \ge 1$. First, the player outputs a state $(M^{(0)},v^{(0)})$. Then, in rounds $k = 1,2,\dots$, the adversary either stops or chooses a nonempty \emph{batch} $K_k \subseteq U \setminus X_{k-1}$ of new keys. We set $X_k = X_{k-1}\cup K_k$, and the player outputs a state $(M^{(k)},v^{(k)})$. A sequence of batches is a \emph{legal history} if it has at most $\lfloor m/B\rfloor$ batches and $\sum_k |K_k| \le m$. The player's \emph{cost} is $\sum_{k\ge 1}\dH(M^{(k-1)},M^{(k)})$; changes of advice are free. A \emph{player strategy} maps each legal history to a state. It \emph{survives} if on every legal history, every state $(M^{(k)},v^{(k)})$ that it outputs is valid for $X_k$, and its cost is at most $Tm$.
\end{definition}

We use two simple facts about games.
\begin{enumerate}[label=(F\arabic*), leftmargin=2.5em]
\item\label{F1} \emph{Downward closure.} If $(M,v)$ is valid for $X$, then it is valid for every $X' \subseteq X$: condition~\ref{V1} for $X'$ is weaker, and~\ref{V2} does not depend on the key set.
\item\label{F2} \emph{Determinacy.} A game is finite and has perfect information. So by Zermelo's theorem, if no player strategy survives, then the adversary has a deterministic \emph{winning strategy}. Such a strategy wins against every sequence of player responses, however these are produced. That is, on every play consistent with it, the player outputs a state that is not valid or its cost exceeds $Tm$. Whenever we use a winning strategy, we fix one canonically.
\end{enumerate}

\subsubsection{Cleaning}\label{subsec:cleaning}

The following reduction combines the cleaning argument of~\cite[Lemma~6.2]{YZ26} with the simulation of lookups by read-only trees of~\cite[Lemma~2.1]{YZ26}. We include a proof with the parameters we need.

\begin{lemma}[Cleaning]\label{lem:cleaning}
Let $n \ge 4$, $S \le 2^w$, $U \subseteq [2^w]$, and $t \ge 0$. Suppose that a deterministic dictionary with $S$ cells of $w$ bits over $U$ makes at most $2nt$ probes on every legal sequence of exactly $2n$ operations with at most $n$ insertions. Let
\[
  N = \lfloor n/2\rfloor, \qquad d = \lfloor 2t\rfloor + 1, \qquad T_0 = \max(1, 6t),
\]
and suppose that $S' = \max(S,N) \le 2^w$. Then for every $B \ge 1$ there is a scheme with $S'$ cells, depth $d$, advice length $B$, the uniform measure on $U$, and density $1$, together with a player strategy that survives the game with acceptance cap $N$, initial set $\emptyset$, horizon $N$, and cost rate $T_0$.
\end{lemma}

\begin{proof}
Every legal sequence of \emph{at most} $2n$ operations with at most $n$ insertions also makes at most $2nt$ probes, since appending lookups extends it to length exactly $2n$. If $S < N$, add $N - S$ cells that the dictionary never uses.

\emph{The scheme.} The scheme has a single advice string $v_0$, whose active set is $U$. For $u \in U$, let $\cT_u$ be the following read-only tree. It simulates $\textsc{lookup}(u)$ on its input memory, but it keeps the writes of the lookup in a private buffer instead of performing them. A read of a cell that was written earlier in the simulation is answered from the buffer. Any other read becomes a node of $\cT_u$ that reads that cell. If the simulated lookup has not finished after $d$ probes (reads and writes), the tree outputs $0$. Each node of $\cT_u$ corresponds to a probe of the lookup, so $\cT_u$ has depth at most $d$. On every memory from which $\textsc{lookup}(u)$ makes at most $d$ probes, $\cT_u$ returns the answer of the lookup.

\emph{The player.} The player runs the dictionary. Initially, and after inserting each batch in increasing order of keys, it \emph{cleans}: while some key's lookup would make more than $d$ probes from the current memory, it performs the lookup of the smallest such key, writes included. It then outputs the current memory together with $v_0$.

\emph{Fewer than $n$ cleaning lookups.} Suppose that the $n$-th cleaning lookup is performed. Up to that point, the dictionary has performed at most $N$ insertions and $n$ lookups, which is a legal sequence of at most $N + n \le 2n$ operations. Its $n$ cleaning lookups alone make at least $n(d+1) = n(\lfloor 2t\rfloor + 2) > 2nt$ probes, a contradiction. In particular, cleaning always terminates.

\emph{The player survives.} After cleaning, every lookup makes at most $d$ probes, so every tree $\cT_u$ answers correctly. The accepted keys are therefore exactly the current set $X_k$, which has at most $N$ keys. So the state is valid with acceptance cap $N$. The whole run is a legal sequence of fewer than $N + n \le 2n$ operations, so it makes at most $2nt$ probes. Each probe changes at most one cell, so the cost of the player is at most $2nt$. Finally, $n \ge 4$ implies $N \ge n/3$, so $2nt \le 6tN \le T_0N$.
\end{proof}

\subsubsection{The main lemma}\label{subsec:main-lemma}

Define integers $a_h$ and $b_h$ for $h \ge 0$ by $a_0 = b_0 = 8$ and, for $h \ge 1$,
\begin{equation}\label{eq:recurrence}
  a_h = 1024\,b_{h-1}^2\,a_{h-1}, \qquad b_h = b_{h-1} + 8.
\end{equation}
The \emph{index} at depth $h$ is the affine function $F_h(x) = a_h + b_h x$. We have $b_h = 8(h+1)$ and $a_h = 2^{16}h^2a_{h-1}$ for $h \ge 1$, so
\begin{equation}\label{eq:A}
  a_d = 8\cdot 2^{16d}(d!)^2 \qquad\text{for all } d \ge 0.
\end{equation}
Note also that $a_h \ge b_h \ge 8$ for all $h$.

\begin{lemma}[Main lemma]\label{lem:main}
Let $d \ge 0$ and $T_0 \ge 1$, let $1 \le N \le S \le 2^w$, and let $A = a_d$. Let $\beta$ be the smallest power of two with
\[
  \beta \;\ge\; \max\bigl\{2^{100A^3},\; w,\; \lceil T_0^2\rceil\bigr\}.
\]
Suppose that the universe $U \subseteq [2^w]$ satisfies
\begin{equation}\label{eq:root}
  N \ge 2w\beta^A \qquad\text{and}\qquad |U| \ge N\,(S/N)^d\,\beta^{100A^3},
\end{equation}
and let $B_* = \lfloor N/\beta^A\rfloor$. Then for every scheme with $S$ cells, depth $d$, advice length $B_*$, the uniform measure on $U$, and density $1$, and for every initial set $X_0 \subseteq U$, no player strategy survives the game with acceptance cap $N$, horizon $N$, and cost rate $T_0$.
\end{lemma}

We prove \cref{lem:main} in \cref{sec:proof}. We now derive our theorems from it.

\subsubsection{Proofs of the theorems}\label{subsec:theorems}

We now state our results formally. \Cref{thm:main,thm:tradeoff} are the formal versions of \cref{thm:main-informal,thm:tradeoff-informal}.

\begin{theorem}[Lower bound]\label{thm:main}
Fix a constant $C \ge 1$ and let $w = 2\lceil\lg n\rceil$. For all sufficiently large $n$, the following holds for every deterministic dictionary that stores keys from the universe $U = [n^2]$ (or $U = [2^w]$) using at most $Cn$ memory cells of $w$ bits. There is a sequence of $2n$ operations, starting from the empty set and consisting of at most $n$ insertions of distinct keys and of lookups, on which the dictionary makes $\Omega(n\lg\lg n/\lg\lg\lg n)$ cell probes. This holds even if lookups may write to memory, and the constant hidden in $\Omega(\cdot)$ is absolute.
\end{theorem}

\begin{proof}[Proof of \cref{thm:main}]
Fix $C \ge 1$, let $w = 2\lceil\lg n\rceil$, and let $U$ be $[n^2]$ or $[2^w]$; in both cases, $n^2 \le |U| \le 2^w$. Let $L = \lg\lg n$ and
\[
  t = \frac{L}{130\lg L}.
\]
Suppose that some deterministic dictionary with $S \le Cn$ cells over $U$ makes at most $2nt$ probes on every legal sequence of $2n$ operations with at most $n$ insertions. We derive a contradiction for all sufficiently large $n$. This proves the theorem, since $2nt = \Omega(n\lg\lg n/\lg\lg\lg n)$.

Let $N$, $d$, $T_0$, and $S'$ be as in \cref{lem:cleaning}. For large $n$, we have $d \le 2t + 1 \le L/(64\lg L)$ and $T_0 = 6t$. Let $A = a_d$, and let $\beta$ be as in \cref{lem:main}, with $S'$ in place of $S$. By~\eqref{eq:A}, and since $\lg(d!) \le d\lg d \le d\lg L$,
\[
  \lg A \;=\; 3 + 16d + 2\lg(d!) \;\le\; 3 + 16d + 2d\lg L \;\le\; \Bigl(\frac{1}{32} + o(1)\Bigr)L.
\]
So $A \le (\lg n)^{1/16}$ for large $n$. Since $w = O(\lg n)$ and $T_0 = O(L)$, the definition of $\beta$ gives $\lg\beta \le 1 + \max\{100A^3, \lg w, \lg\lceil T_0^2\rceil\} = O((\lg n)^{3/16})$. We now check~\eqref{eq:root} for $S'$, noting that $S' \le \max(Cn, N) \le 3CN$.
\begin{itemize}[leftmargin=1.5em]
\item $\lg(2w\beta^A) = 1 + \lg w + A\lg\beta = O((\lg n)^{1/4})$, while $\lg N \ge \lg n - 2$. So $N \ge 2w\beta^A$.
\item $\lg\bigl(N(S'/N)^d\beta^{100A^3}\bigr) \le \lg n + d\lg(3C) + 100A^3\lg\beta = \lg n + O((\lg n)^{3/8}) < 2\lg n \le \lg|U|$.
\end{itemize}
Also, $N \le S' \le 2^w$ for large $n$. Now \cref{lem:cleaning}, applied with $B = B_*$, gives a player strategy that survives the game of \cref{lem:main}, a contradiction.
\end{proof}

\begin{remark}[Longer keys]\label{rem:wide-words}
The same proof works for the universe $U = [2^w]$ and every word length $w$ with $2\lceil\lg n\rceil \le w \le 2^{(\lg n)^{3/4}}$. The only change is that now $\lg\beta = O((\lg n)^{3/16} + \lg w) = O((\lg n)^{3/4})$. Then $\lg(2w\beta^A) = O((\lg n)^{1/16 + 3/4}) = o(\lg n)$, and $\lg\bigl(N(S'/N)^d\beta^{100A^3}\bigr) \le \lg n + O((\lg n)^{15/16}) < 2\lg n \le w = \lg|U|$.
\end{remark}

\begin{theorem}[Fast lookups force slow insertions]\label{thm:tradeoff}
Let $C \ge 1$ and $d \ge 1$, and let $w = 2\lceil\lg n\rceil$. There is $\varepsilon_d = 2^{-O(d\lg d)}$, depending only on $d$, such that for all sufficiently large $n$ the following holds. Let $\mathcal{D}$ be a deterministic dictionary for the universe $U = [n^2]$ (or $U = [2^w]$) that uses at most $Cn$ cells of $w$ bits. Suppose that in $\mathcal{D}$, after every sequence of at most $n$ insertions into the empty set, every lookup makes at most $d$ probes. Then some sequence of at most $n$ insertions of distinct keys into the empty set changes the contents of memory cells more than $\lfloor n^{\varepsilon_d}\rfloor\cdot n$ times.
\end{theorem}

\begin{proof}[Proof of \cref{thm:tradeoff}]
Fix $C \ge 1$ and $d \ge 1$, and let $A = a_d$, which is a constant. Let
\[
  \varepsilon_d = \frac{1}{201A^3} = 2^{-O(d\lg d)}.
\]
Let $w = 2\lceil\lg n\rceil$, let $U$ be $[n^2]$ or $[2^w]$, let $S \le Cn$ be the number of cells of $\mathcal{D}$, and set $N = n$, $T_0 = \lfloor n^{\varepsilon_d}\rfloor$, and $S' = \max(S,n) \le Cn$. Suppose that every sequence of at most $n$ insertions into the empty set changes the contents of cells at most $T_0n$ times. We show that this contradicts \cref{lem:main} for large $n$.

\emph{A surviving player.} Take the scheme from the proof of \cref{lem:cleaning}: a single advice string, active set $U$, and the trees $\cT_u$ that simulate lookups with a private write buffer. The player inserts each batch and outputs the resulting memory. No cleaning is needed: by assumption, every lookup makes at most $d$ probes after any sequence of at most $n$ insertions. So the trees answer correctly, the accepted keys form the current set, and every state is valid with acceptance cap $N$. The cost of the player is at most the number of cell changes, which is at most $T_0N$.

\emph{The conditions of \cref{lem:main}.} For large $n$, $T_0 \ge 1$, and $T_0^2$ exceeds both $2^{100A^3}$ and $w$; so $\beta \le 2T_0^2 \le 2n^{2\varepsilon_d}$. Hence:
\begin{itemize}[leftmargin=1.5em]
\item $2w\beta^A \le 2w\cdot 2^A n^{2A\varepsilon_d} = O_d\bigl(\lg n\cdot n^{2/(201A^2)}\bigr) < n = N$;
\item $N(S'/N)^d\beta^{100A^3} \le n\cdot C^d\cdot 2^{100A^3}n^{200A^3\varepsilon_d} = O_{C,d}\bigl(n^{1 + 200/201}\bigr) < n^2 \le |U|$.
\end{itemize}
Also, $N = n \le S' \le 2^w$. So \cref{lem:main} applies, and no player survives, a contradiction. Hence some sequence of at most $n$ insertions changes the contents of cells more than $T_0n = \lfloor n^{\varepsilon_d}\rfloor\cdot n$ times.
\end{proof}

\subsection{Proof of the main lemma}\label{sec:proof}

Throughout this subsection, fix $d$, $T_0$, $N \le S \le 2^w$, $U$, $A = a_d$, $\beta$, and $B_* = \lfloor N/\beta^A\rfloor$ as in \cref{lem:main}, satisfying~\eqref{eq:root}. Since $N/\beta^A \ge 2w \ge 2$, we have
\begin{equation}\label{eq:Bstar}
  B_* \;\ge\; \frac{N}{2\beta^A}.
\end{equation}

\subsubsection{The inductive statement}\label{subsec:inductive}

We prove the following stronger statement by strong induction on the index $F = F_h(x)$.

\begin{proposition}\label{prop:inductive}
Let $h \in \{0,1,\dots,d\}$ and $x \in \{0,1,2,\dots\}$, and put $\rho = \beta^{-x}$, so that $x$ is the density exponent, and $F = F_h(x)$. Let $\mu$ be a probability measure on $U$ with largest atom $\lambda = \max_u\mu(u)$. Let $m$, $B$, and $P$ be positive integers and $T \ge 1$ a real number such that
\begin{enumerate}[label=\textup{(I\arabic*)}, leftmargin=2.5em]
\item\label{I1} $F \le A$;
\item\label{I2} $B \ge B_*$, $P \ge N$, and $m \ge B\beta^{F}$;
\item\label{I3} $T \le T_0\,\Gamma^{A-F}$, where $\Gamma = 1000(A\lg\beta + 3)$;
\item\label{I4} $P\lambda \le \dfrac{N}{|U|}\Bigl(\dfrac{S}{N}\Bigr)^{d-h}\beta^{2A(A-F)}$.
\end{enumerate}
Then for every scheme with $S$ cells, depth $h$, advice length $B$, measure $\mu$, and density $\rho$, and for every initial set $X_0 \subseteq U$, no player strategy survives the game with acceptance cap $P$, horizon $m$, and cost rate $T$.
\end{proposition}

\Cref{lem:main} is the case $h = d$ and $x = 0$. Indeed, then $F = a_d = A$; the measure is uniform, so $\lambda = 1/|U|$; and $m = P = N$, $B = B_*$, and $T = T_0$. Invariants~\ref{I1}--\ref{I4} hold because $B_*\beta^A \le N$.

\hd{What the invariants mean.}
Invariant~\ref{I2} is the heart of the statement: the adversary wins once the horizon exceeds the advice length by a factor of $\beta^{F}$. The other invariants control quantities that degrade slightly in each recursive call. Every recursive call made in the proof has a strictly smaller index. So any chain of nested calls has at most $A$ calls, and at most $d$ of them decrease the depth. Invariant~\ref{I3} lets the cost rate grow by a factor of $\Gamma$ per call. Invariant~\ref{I4} lets the bound $P\lambda$ on the measure of the accepted keys grow by a factor of $\beta^{2A}$ per call, and by a further factor of $S/N$ per call that decreases the depth. The next lemma collects the resulting bounds.

\begin{lemma}\label{lem:consequences}
Under the hypotheses of \cref{prop:inductive}:
\begin{enumerate}[label=(\alph*)]
\item $x < A$;
\item $T \le \beta$;
\item $P\lambda \le \rho/\beta \le \rho/4$; in particular, $\lambda \le \rho/4$.
\end{enumerate}
\end{lemma}

\begin{proof}
(a) Since $a_h \ge 8$ and $b_h \ge 8$, invariant~\ref{I1} gives $8 + 8x \le F \le A$, so $x < A$.

(b) Let $\ell = \lg\beta$. Then $\ell \ge 100A^3$, and $\ell \ge 51200$ because $A \ge a_0 = 8$. By~\ref{I3} and $F \ge 0$, we have $T \le T_0\Gamma^A$. Also, $T_0 \le \beta^{1/2}$ because $\beta \ge T_0^2$. Since $A \le (\ell/100)^{1/3} < \ell^{1/3}/4$, we have $\Gamma = 1000(A\ell + 3) \le 2000\ell^2$, so $\lg\Gamma \le 11 + 2\lg\ell \le 11 + 2\ell^{1/2}$. Hence, using $A \le \ell/(100A^2)$, $A^2 \ge 64$, and $\ell^{1/6} > 6$,
\[
  A\lg\Gamma \;\le\; 11A + 2A\ell^{1/2} \;\le\; \frac{11\,\ell}{100A^2} + \frac{\ell^{5/6}}{2} \;\le\; \frac{11\,\ell}{6400} + \frac{\ell}{12} \;<\; \frac{\ell}{2}.
\]
So $T \le \beta^{1/2}\cdot\beta^{1/2} = \beta$.

(c) By~\ref{I4}, $S \ge N$, $d - h \le d$, $A - F \le A$, and~\eqref{eq:root},
\[
  P\lambda \;\le\; \frac{N}{|U|}\Bigl(\frac{S}{N}\Bigr)^d\beta^{2A^2} \;\le\; \beta^{2A^2 - 100A^3} \;\le\; \beta^{-(x+1)} \;=\; \frac{\rho}{\beta},
\]
where the last inequality uses $100A^3 - 2A^2 \ge A + 1 > x + 1$. Finally, $\beta \ge 4$ and $P \ge 1$.
\end{proof}

\hd{Trimming.}
We may assume that every active set satisfies $\rho \le \mu(E_v) < 2\rho$. Indeed, fix an order on $U$, and replace each $E_v$ by its shortest prefix $E'_v$ with $\mu(E'_v) \ge \rho$. Every key has measure at most $\lambda \le \rho$, by \cref{lem:consequences}(c), so $\mu(E'_v) < \rho + \lambda \le 2\rho$. Shrinking active sets only weakens~\ref{V1} and~\ref{V2}. So a player that survives with the original active sets also survives with the trimmed ones, and it suffices to prove \cref{prop:inductive} for trimmed schemes. From now on, all active sets are trimmed.

\subsubsection{Depth zero}\label{subsec:base}

Let $h = 0$. Every tree $\cT_{v,u}$ has depth $0$, so the set $\Acc_v = \{u \in E_v : \cT_{v,u} = 1\}$ of accepted active keys depends only on $v$. An advice string with $|\Acc_v| > P$ is never part of a valid state, so consider an advice string $v$ with $|\Acc_v| \le P$. By \cref{lem:consequences}(c), $\mu(\Acc_v) \le P\lambda \le \rho/4$, so the \emph{rejected active keys} $E_v \setminus \Acc_v$ have measure at least $3\rho/4$.

Draw $m$ keys $u_1,\dots,u_m$ independently from $\mu$. For a fixed $v$ with $|\Acc_v| \le P$, the probability that no $u_i$ lies in $E_v\setminus\Acc_v$ is at most $(1-3\rho/4)^m \le e^{-3\rho m/4}$. By~\ref{I2}, $m \ge B\beta^{F_0(x)} = B\beta^8\rho^{-8} \ge B\beta^8\rho^{-1}$, so $3\rho m/4 \ge \frac34 B\beta^8 > B\ln 2$. A union bound over the at most $2^B$ advice strings shows that, with positive probability, the sample contains a rejected active key of every $v$ with $|\Acc_v| \le P$. Fix such a sample, and let $K = \{u_1,\dots,u_m\}\setminus X_0$.

If $K = \emptyset$, then $X_0$ already contains a rejected active key of every such $v$, so no state is valid for $X_0$ and the player loses immediately. Otherwise, the adversary inserts $K$ as a single batch. This is legal, since $|K| \le m$ and $\lfloor m/B\rfloor \ge 1$. Afterwards, no state is valid. This proves \cref{prop:inductive} for $h = 0$.

\subsubsection{The inductive step: setup}\label{subsec:setup}

Let $h \ge 1$, and assume \cref{prop:inductive} for all parameters with index smaller than $F$. Write $a = a_{h-1}$ and $b = b_{h-1}$, so that $a \ge b \ge 8$ and $F = 1024b^2a + (b+8)x$. Fix a trimmed scheme and an initial set $X_0$ that satisfy the hypotheses. Suppose, for a contradiction, that some player strategy $\sigma$ survives. We call the game between $\sigma$ and the adversary that we are about to describe the \emph{real game}. Since $\sigma$ is a function of the history, the adversary may also \emph{rewind} the real game: it deletes the batches inserted after some earlier moment, and $\sigma$ is then again in the state that it output at that moment. The \emph{current history} consists of the batches that have been inserted and not deleted. The key set of the real game, the state of $\sigma$, and the cost of $\sigma$ always refer to the current history. Our goal is to use $\sigma$ to build a player that survives a depth-$(h-1)$ game to which the induction hypothesis applies.

\hd{Parameters.}
\Cref{tab:params} lists the parameters of the inductive step. Two cases are worth keeping in mind.
\begin{itemize}[leftmargin=1.5em]
\item If $x \le a + 4b + 10$, then $y = x$, $\tau = \rho/16$, and $J = 0$. In this case there are no blocks, and the player cannot hide in $W$ (see \cref{subsec:blocks}).
\item If $x > a + 4b + 10$, then $y = a + 4b + 10 < x$, the completion threshold $\tau = \beta^{x-y}\rho/16$ is much larger than $\rho$, and $J \ge \lg\beta$.
\end{itemize}
In both cases, $J$ is an integer (because $\beta$ is a power of two), $\tau 2^{-J} = \rho/16$, and $J \le x\lg\beta < A\lg\beta$ by \cref{lem:consequences}(a).

\begin{table}[t]
\centering
\renewcommand{\arraystretch}{1.25}
\begin{tabular}{@{}l l >{\raggedright\arraybackslash}p{7.4cm}@{}}
\toprule
Parameter & Value & Role \\
\midrule
$y$ & $\min(x,\; a + 4b + 10)$ & capped density exponent \\
$\tau$ & $\beta^{-y}/16$ & a chase completes once $\mu(W) \ge \tau$ \\
$f$ & $F_{h-1}(y+1) = a + b(y+1)$ & index of the replay game \\
$r$ & $\beta^{f+8}$ & a key is saturated after $r$ distinct first probes \\
$R$ & $\beta^{x+f+10}$ & bound on the number of snapshots of a chase \\
$x_\pin$ & $x + f + 11$ & density exponent of the pinned games \\
$D$ & $\lfloor Tm/\beta^{f+8}\rfloor$ & a chase is abandoned once $\sigma$ has changed more than $D$ cells \\
$\mbar$ & $\lfloor m/\beta^{f+14}\rfloor$ & horizon budget of the subgames of one chase \\
$J$ & $(x-y)\lg\beta$ & number of block levels \\
$T'$ & $1000(J+2)T$ & cost rate of the subgames \\
\bottomrule
\end{tabular}
\caption{Parameters of the inductive step at depth $h \ge 1$ and density exponent $x$, where $a = a_{h-1}$ and $b = b_{h-1}$.}
\label{tab:params}
\end{table}

\hd{First probes.}
By adding a dummy read of cell $0$ to every tree of depth $0$, we may assume that every tree makes at least one read; its depth is still at most $h$, since $h \ge 1$. For $v \in \cV$ and $u \in E_v$, let $\pi_v(u) \in [S]$ be the cell read first by $\cT_{v,u}$. We call it the \emph{first probe} of $u$ under $v$.

\subsubsection{Chases}\label{subsec:chases}

The adversary runs the real game as a sequence of \emph{chases}. We call the moments after the player has answered a batch, and the moment after its initial state, \emph{boundaries}. A chase starts at a boundary. It maintains a list of \emph{snapshots} $(M_1,v_1),\dots,(M_k,v_k)$, which are states output by $\sigma$ at boundaries during the chase. The list starts empty. For a key $u$, let
\[
  c(u) = \bigl|\{\pi_{v_i}(u) : 1 \le i \le k \text{ and } u \in E_{v_i}\}\bigr|
\]
be the number of distinct cells that $u$ has probed first in the snapshots in which it is active. A key $u$ is \emph{saturated} if $c(u) \ge r$, and $W = \{u : c(u) \ge r\}$ is the set of saturated keys. Both $c(u)$ and $W$ only grow during a chase: a key stays saturated even if it becomes inactive. \Cref{fig:counts} shows an example.

\begin{figure}[t]
\centering
\renewcommand{\arraystretch}{1.18}
\begin{tabular}{c ccccc c c}
\toprule
Key & Snapshot 1 & 2 & 3 & 4 & 5 & $c(u)$ & Saturated at \\
\midrule
$u_1$ & \cellcolor{newcell}$3$ & \cellcolor{newcell}$7$ & $7$ & \cellcolor{hitW}\textcolor{white}{\textbf{2}} & $2$ & $3$ & snapshot $4$ \\
$u_2$ & \cellcolor{newcell}$4$ & -- & $4$ & $4$ & $4$ & $1$ & -- \\
$u_3$ & \cellcolor{newcell}$5$ & \cellcolor{newcell}$8$ & \cellcolor{hitW}\textcolor{white}{\textbf{6}} & $8$ & -- & $3$ & snapshot $3$ \\
$u_4$ & \cellcolor{newcell}$3$ & $3$ & -- & \cellcolor{newcell}$7$ & $3$ & $2$ & -- \\
$u_5$ & -- & \cellcolor{newcell}$6$ & \cellcolor{newcell}$1$ & $6$ & \cellcolor{hitW}\textcolor{white}{\textbf{9}} & $3$ & snapshot $5$ \\
\bottomrule
\end{tabular}
\caption{First-probe counts with threshold $r = 3$. Each entry is the first probe $\pi_{v_i}(u)$ of key $u$ in snapshot $i$, and ``--'' means that $u$ is not active in that snapshot. Light shading marks a first probe that is new for that key, and dark shading marks the snapshot at which the key becomes saturated. After snapshot~$4$, $W = \{u_1,u_3\}$; after snapshot~$5$, $W = \{u_1,u_3,u_5\}$. If a replay sample contains cell~$8$ but not cell~$5$, then the replay answers $u_3$ using snapshot~$2$, even though $u_3$ is inactive in snapshot~$5$. (The example illustrates only the counting; it ignores the rules that decide when a snapshot is taken.)}
\label{fig:counts}
\end{figure}

A chase ends in one of two ways, which are tested at every boundary in this order:
\begin{itemize}[leftmargin=1.5em]
\item it is \emph{abandoned} if the cost of $\sigma$ since the start of the chase exceeds $D$;
\item it is \emph{complete} if $\mu(W) \ge \tau$.
\end{itemize}
The batches of an abandoned chase stay in the current history. A complete chase, in contrast, is \emph{virtual}: once it completes, the adversary records its snapshots and rewinds the real game to the boundary at which the chase started (\cref{subsec:charging}).

\hd{Followers and escapes.}
Fix the current snapshot list. An advice string $v$ \emph{follows} the list, or is a \emph{follower}, if
\[
  \mu\bigl(\{u \in E_v : \pi_v(u) = \pi_{v_i}(u) \text{ for some } i \le k \text{ with } u \in E_{v_i}\}\bigr) \;\ge\; \rho/4,
\]
that is, if on active keys of measure at least $\rho/4$, its first probes repeat first probes from the list. A state $(M,v)$ \emph{escapes} if the set
\[
  \bigl\{u \in E_v\setminus W : \pi_v(u) \notin \{\pi_{v_i}(u) : i \le k \text{ and } u \in E_{v_i}\}\bigr\}
\]
of unsaturated active keys whose first probes are new for them has measure at least $\rho/2$. The adversary appends a state to the snapshot list only if it escapes (see rule~\ref{R5} in \cref{subsec:scheduler}).

\begin{lemma}\label{lem:few-snapshots}
Every chase has fewer than $R$ snapshots.
\end{lemma}

\begin{proof}
Consider the potential $\Phi = \sum_{u\in U}\mu(u)\min(c(u),r)$. It starts at $0$ and never exceeds $r$. When an escaping state is appended, each key of the escape set is unsaturated (so $c(u) < r$) and gains a new first probe, so its term $\min(c(u),r)$ grows by one. Hence $\Phi$ grows by at least $\rho/2$. So a chase has at most $2r/\rho = 2\beta^{x+f+8} < R$ snapshots.
\end{proof}

\subsubsection{Pinning followers}\label{subsec:pinning}

While $\sigma$'s advice follows the snapshot list, the adversary plays a depth-$(h-1)$ game in which the contents of a set $Q$ of cells are part of the advice. The next lemma constructs $Q$, together with a measure under which every follower is dense enough. For a memory $M$, we write $M|_Q \in [2^w]^Q$ for the contents of the cells of $Q$.

\begin{lemma}[Pinning]\label{lem:pinning}
Fix a snapshot list with $1 \le k < R$ snapshots that has at least one follower. Let
\[
  q = \min\bigl(S, \lceil 2048BR\rceil\bigr), \qquad B_\pin = B\beta^{x_\pin + 2}, \qquad \rho_\pin = \beta^{-x_\pin}.
\]
There are a set $Q \subseteq [S]$ of at most $q$ cells and a probability measure $\mu_\pin$ on $U$, with largest atom $\lambda_\pin \le \lambda$ if $q = S$ and $\lambda_\pin \le 32RS\lambda/(q\rho)$ if $q < S$, such that the following holds. Define the \emph{pinned scheme} as the depth-$(h-1)$ scheme whose advice strings are the pairs $(v,\alpha)$, where $v$ is a follower and $\alpha \in [2^w]^Q$ assigns contents to the cells of $Q$. The active set of $(v,\alpha)$ is $E'_v = \{u \in E_v : \pi_v(u) \in Q\}$, and the tree of $u \in E'_v$ is $\cT_{v,u}$ with its first read answered by $\alpha[\pi_v(u)]$. Then:
\begin{enumerate}[label=(\alph*)]
\item the pinned scheme has at most $2^{B_\pin}$ advice strings and has density at least $\rho_\pin$ under $\mu_\pin$;
\item if $(M,v)$ is valid for $X$ in the original scheme and $v$ is a follower, then $(M,(v,M|_Q))$ is valid for $X$ in the pinned scheme, with the same acceptance cap.
\end{enumerate}
\end{lemma}

The idea is as follows. A follower repeats a first probe from some snapshot on active keys of measure $\rho/4$, while all pairs (key, snapshot) together have measure less than $2\rho R$. We pick a random set of cells to pin, at rate about $q/S$, and reweight the keys according to the pairs whose first probes were picked. Under the new measure, every follower keeps about its fair share, $(\rho/4)/(2\rho R)$, of the picked pairs. To make this concentrate even when many keys share a first probe, we sample \emph{pieces} of small measure instead of cells.

\begin{proof}
\emph{Validity and depth (both cases).} The tree of $u \in E'_v$ in the pinned scheme makes at most $h-1$ reads. If $\alpha = M|_Q$, it returns $\cT_{v,u}(M)$. So if $(M,v)$ satisfies~\ref{V1} and~\ref{V2} for $X$, then so does $(M,(v,M|_Q))$, because $E'_v \subseteq E_v$. This proves~(b).

\emph{Number of advice strings (both cases).} There are at most $2^B\cdot 2^{w|Q|} \le 2^{B + wq}$ advice strings. Since $q \le 2048BR + 1$, $w \le \beta$, and $\beta^2 > 2050$,
\[
  B + wq \;\le\; B + \beta(2048BR + 1) \;\le\; 2050B\beta R \;\le\; B\beta^3R \;=\; B\beta^{x_\pin+2} \;=\; B_\pin.
\]

\emph{Density when $q = S$.} Take $Q = [S]$ and $\mu_\pin = \mu$. Then $E'_v = E_v$, so $\mu_\pin(E'_v) \ge \rho \ge \rho_\pin$.

\emph{Density when $q < S$.} Then $q = \lceil 2048BR\rceil$. Let $\Pi$ be the set of pairs $(u,i)$ with $1 \le i \le k$ and $u \in E_{v_i}$. Give the pair $(u,i)$ the weight $\mu(u)$ and the \emph{address} $\pi_{v_i}(u)$. Since active sets are trimmed and $k < R$, the total weight of $\Pi$ is less than $2\rho R$. Let $\Delta = 2\rho R/S$. For each cell $s$, split the total weight of the pairs with address $s$ into \emph{pieces} of weight exactly $\Delta$, plus at most one lighter piece, splitting the weight of a pair between pieces where necessary. Formally, a piece $p$ is a function $\omega_p\colon\Pi\to[0,\infty)$, supported on pairs with a single address $s(p)$, of total weight $\|\omega_p\| \le \Delta$; the pieces with address $s$ sum to the weights of the pairs with address $s$. There are fewer than $2\rho R/\Delta = S$ pieces of weight exactly $\Delta$, and at most $S$ lighter pieces.

Fix a follower $v$. For each key $u \in E_v$ whose first probe repeats one from the list, choose an index $i_v(u)$ with $u \in E_{v_{i_v(u)}}$ and $\pi_{v_{i_v(u)}}(u) = \pi_v(u)$. The \emph{designated pairs} $(u, i_v(u))$ have total weight at least $\rho/4$. Let $\delta_v(p) \in [0,\Delta]$ be the weight that piece $p$ gives to designated pairs, so that $\sum_p \delta_v(p) \ge \rho/4$. If $\delta_v(p) > 0$, then $p$ contains a designated pair $(u,i_v(u))$, whose address is $\pi_v(u)$; hence $s(p) = \pi_v(u)$.

Select each piece independently with probability $\theta = q/(4S) < 1/4$, and let $\cP'$ be the set of selected pieces.
\begin{itemize}[leftmargin=1.5em]
\item The expected number of selected pieces is at most $\theta\cdot 2S = q/2$. By Markov's inequality, $\Pr[|\cP'| > q] \le (q/2)/(q+1) < 1/2$.
\item Fix a follower $v$, and let $Y_v = \sum_{p\in\cP'}\delta_v(p)/\Delta$. This is a sum of independent random variables with values in $[0,1]$, and
\[
  \E[Y_v] = \theta\sum_p\frac{\delta_v(p)}{\Delta} \;\ge\; \frac{q}{4S}\cdot\frac{\rho/4}{2\rho R/S} \;=\; \frac{q}{32R} \;\ge\; 64B.
\]
For $\xi \in [0,1]$, convexity gives $e^{-\xi\ln 2} \le 1 - \xi/2 \le e^{-\xi/2}$. Applying Markov's inequality to $e^{-Y_v\ln 2}$, we get
\[
  \Pr\Bigl[Y_v < \tfrac12\E[Y_v]\Bigr] \;\le\; e^{\frac{\ln 2}{2}\E[Y_v]}\,\E\bigl[e^{-Y_v\ln 2}\bigr] \;\le\; e^{-\frac{1-\ln 2}{2}\E[Y_v]} \;\le\; e^{-\E[Y_v]/8} \;\le\; e^{-8B} \;<\; 2^{-B-1}.
\]
\end{itemize}
A union bound over the event $|\cP'| > q$ and the at most $2^B$ followers shows that some selection satisfies $|\cP'| \le q$ and $Y_v \ge \E[Y_v]/2 \ge q/(64R)$ for every follower $v$. Fix such a selection.

Let $Q = \{s(p) : p \in \cP'\}$, so $|Q| \le q$. Give each key $u$ the weight $\omega(u) = \sum_{p\in\cP'}\sum_i\omega_p(u,i)$, let $\Omega = \sum_u\omega(u)$ be the total selected weight, and define $\mu_\pin(u) = \omega(u)/\Omega$. For every follower $v$,
\[
  \frac{q\rho}{32S} \;=\; \Delta\cdot\frac{q}{64R} \;\le\; \Delta Y_v \;=\; \sum_{p\in\cP'}\delta_v(p) \;\le\; \Omega \;\le\; |\cP'|\Delta \;\le\; \frac{2q\rho R}{S}.
\]
In particular $\Omega > 0$, since a follower exists. If a selected piece $p$ gives weight to a designated pair $(u,i_v(u))$, then $\pi_v(u) = s(p) \in Q$, so $u \in E'_v$. Hence $\sum_{u\in E'_v}\omega(u) \ge \sum_{p\in\cP'}\delta_v(p)$, and
\[
  \mu_\pin(E'_v) \;\ge\; \frac{q\rho/(32S)}{2q\rho R/S} \;=\; \frac{1}{64R} \;\ge\; \frac{1}{\beta R} \;=\; \rho_\pin.
\]
Finally, each key belongs to fewer than $R$ pairs, each of weight at most $\lambda$, so $\omega(u) < R\lambda$ and $\lambda_\pin \le R\lambda/\Omega \le 32RS\lambda/(q\rho)$.
\end{proof}

\subsubsection{Blocks of saturated keys}\label{subsec:blocks}

We now handle a player that hides in $W$. This matters only when $x > y$. If $x = y$, then $\mu(W) < \tau = \rho/16$ during a chase, so no advice string has active keys of measure $\rho/4$ in $W$.

\hd{Blocks.}
During a chase, the adversary maintains a decomposition
\[
  \mu|_W \;=\; \nu_\rem + \sum_{j\in\cL}\nu_j
\]
of $\mu|_W$ into sub-measures. Here $\nu_\rem$ is a \emph{remainder} with $\|\nu_\rem\| < \tau 2^{-J} = \rho/16$, and for each \emph{live level} $j$ in a set $\cL \subseteq \{1,\dots,J\}$, $\nu_j$ is a \emph{block} of mass exactly $\tau 2^{-j}$. Initially, $W = \emptyset$, $\cL = \emptyset$, and $\nu_\rem = 0$. When a new snapshot saturates new keys and the chase does not complete, the adversary adds their measure to $\nu_\rem$ and updates the blocks like a binary counter:
\begin{itemize}[leftmargin=1.5em]
\item while $\|\nu_\rem\| \ge \tau 2^{-J}$, it cuts a sub-measure of mass exactly $\tau 2^{-J}$ off $\nu_\rem$, following a fixed order of the keys and splitting the measure of one key if necessary, and makes it a new block of level $J$;
\item while some level $j \ge 2$ has two blocks, it replaces them by their sum, a new block of level $j-1$; the two old blocks are \emph{retired}.
\end{itemize}
While the chase runs, $\mu(W) < \tau$, so level $1$ never has two blocks. Hence, after each update, every level has at most one block. The blocks of a fixed level $j$ that are created during a chase are disjoint parts of $\mu|_W$, each of mass $\tau 2^{-j}$. So fewer than $2^j$ blocks of level $j$ are created during a chase.

\begin{lemma}[Hiding means density]\label{lem:blocks}
Suppose that at a boundary of a running chase, an advice string $v$ satisfies $\mu(E_v\cap W) \ge \rho/4$. Then $x > y$, and some live level $j$ satisfies $\nu_j(E_v) \ge \rho 2^{-j/2}/32$. Moreover, for every live level $j$, let $\mu_j = \nu_j/\|\nu_j\|$ and
\[
  z_j = \Bigl\lceil x - y + 1 - \frac{j}{2\lg\beta}\Bigr\rceil.
\]
Then $z_j$ is an integer with $1 \le z_j \le x - y + 1 < x$; every advice string $v$ with $\nu_j(E_v) \ge \rho 2^{-j/2}/32$ satisfies $\mu_j(E_v) \ge \beta^{-z_j}$; and the largest atom of $\mu_j$ is at most $16\beta^x\lambda$.
\end{lemma}

\begin{proof}
If $x = y$, then $\mu(W) < \tau = \rho/16 < \rho/4$, which is impossible; so $x > y$, and hence $y = a + 4b + 10 \ge 50$. We have $\nu_\rem(E_v) < \rho/16$ and
\[
  \frac{1}{16} + \sum_{j=1}^\infty\frac{2^{-j/2}}{32} \;=\; \frac{1}{16} + \frac{1}{32(\sqrt2 - 1)} \;=\; \frac{3 + \sqrt2}{32} \;<\; \frac14.
\]
So if every live level had $\nu_j(E_v) < \rho 2^{-j/2}/32$, then $\mu(E_v\cap W) = \nu_\rem(E_v) + \sum_{j\in\cL}\nu_j(E_v)$ would be less than $\rho/4$. This proves the first claim.

Now fix a live level $j$ and an advice string $v$ with $\nu_j(E_v) \ge \rho 2^{-j/2}/32$. Since $\|\nu_j\| = \tau 2^{-j}$, $\rho = \beta^{-x}$, and $\tau = \beta^{-y}/16$,
\[
  \mu_j(E_v) \;\ge\; \frac{\rho 2^{-j/2}/32}{\tau 2^{-j}} \;=\; \frac12\,\beta^{-(x-y)}\,2^{j/2} \;=\; \beta^{-(x - y + 1/\lg\beta - j/(2\lg\beta))} \;\ge\; \beta^{-z_j},
\]
where the last step uses $\lg\beta \ge 1$. Since $1 \le j \le J = (x-y)\lg\beta$, the number inside the ceiling lies between $(x-y)/2 + 1$ and $x - y + 1$. So $1 \le z_j \le x - y + 1 < x$, as $y \ge 50$. Finally, $\nu_j(u) \le \mu(u) \le \lambda$ for every $u$, and $\|\nu_j\| \ge \tau 2^{-J} = \rho/16$, so the largest atom of $\mu_j$ is at most $16\lambda/\rho = 16\beta^x\lambda$.
\end{proof}

\subsubsection{The adversary}\label{subsec:scheduler}

We now describe the subgames that the adversary plays and how it schedules them.

\hd{Block games and pinned games.}
For a live level $j$, the \emph{block scheme} of $\nu_j$ is the depth-$h$ scheme over the measure $\mu_j$ whose advice strings are the $v \in \cV$ with $\nu_j(E_v) \ge \rho 2^{-j/2}/32$, with the same active sets and trees as the original scheme. By \cref{lem:blocks}, it has density $\beta^{-z_j}$. A state is valid for $X$ in the block scheme if and only if it is valid for $X$ in the original scheme. A \emph{block game} is the game on a block scheme with acceptance cap $P$, horizon $m_j = \lfloor\mbar/4^j\rfloor$, and cost rate $T'$. For a snapshot list that has a follower, a \emph{pinned game} is the game on the pinned scheme of \cref{lem:pinning} with acceptance cap $P$, horizon $m_\pin = \lfloor\mbar/R\rfloor$, and cost rate $T'$. In \cref{subsec:verify}, we check that block games and pinned games satisfy the hypotheses of \cref{prop:inductive} with index smaller than $F$. So by the induction hypothesis and~\ref{F2}, each of them has a winning adversary strategy, for every initial set.

\hd{Subgames.}
A \emph{subgame} $\cG$ is an instance of a block game for a specific block, or of a pinned game for a specific snapshot list, together with its winning adversary strategy. For each subgame, the adversary keeps the set $X(\cG)$ of keys the subgame knows about, which is its initial set together with all keys it has requested; the memory $M(\cG)$ of the last state given to it; and the cost $c(\cG)$ that it has observed. A subgame is \emph{pending} if it has requested a batch that has not been answered yet. When a block is retired, when the snapshot list changes, and when the chase ends, the corresponding subgames are discarded. So at any time, there is at most one subgame per live block and at most one pinned subgame.

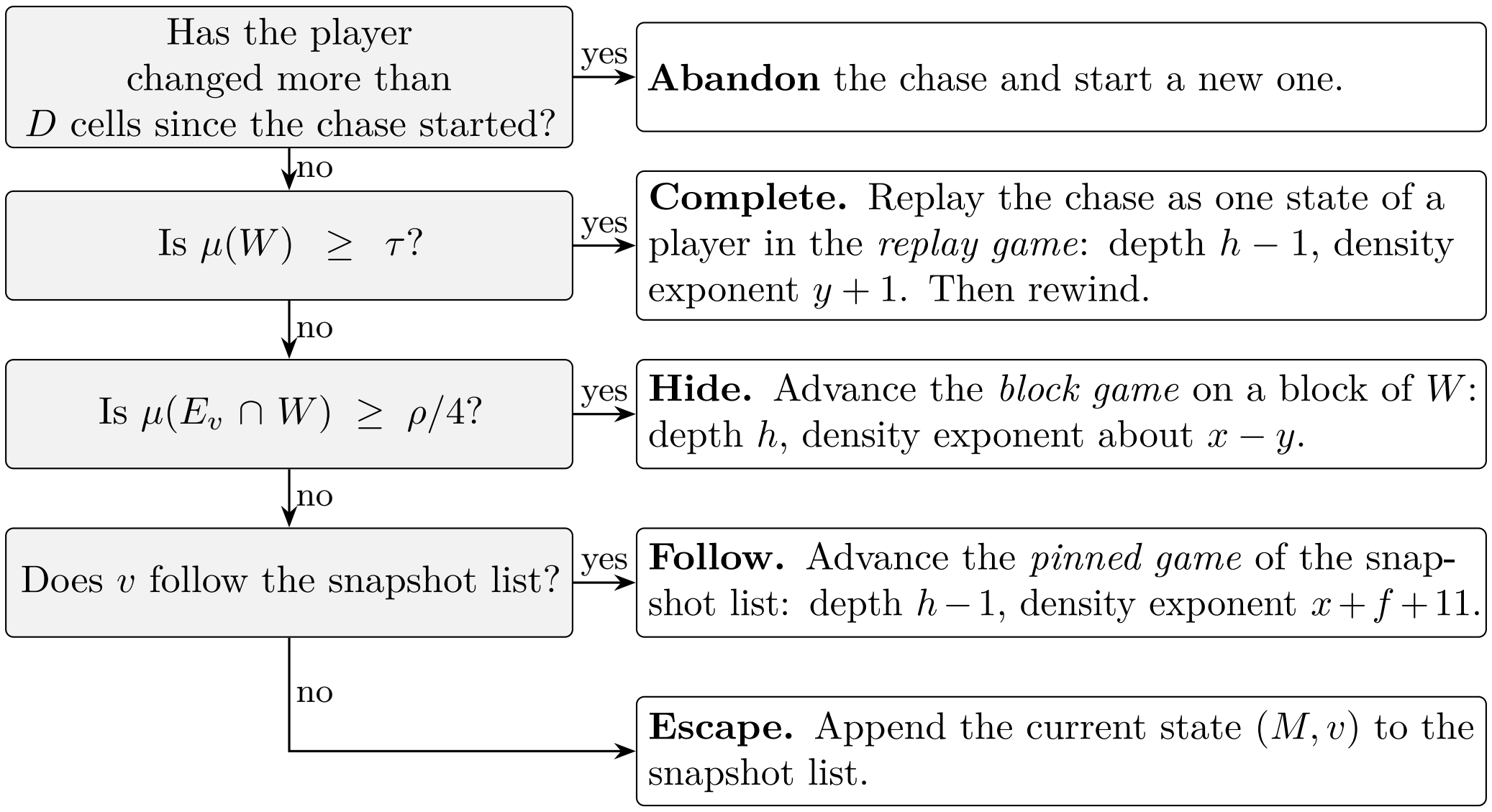
\begin{figure}[t]
\centering
\begin{tikzpicture}[
  font=\small,
  test/.style={draw, rounded corners=2pt, fill=black!5, align=center, text width=5.0cm, minimum height=1.0cm, inner sep=3pt},
  act/.style={draw, rounded corners=2pt, align=left, text width=7.6cm, minimum height=1.0cm, inner sep=3pt},
  arr/.style={-{Stealth[length=2mm]}, semithick},
  lab/.style={font=\footnotesize, inner sep=1.5pt}
]
\node[test] (t1) at (0,0) {Has the player changed more than\\ $D$ cells since the chase started?};
\node[test] (t2) at (0,-1.55) {Is $\mu(W) \ge \tau$?};
\node[test] (t3) at (0,-3.1) {Is $\mu(E_v \cap W) \ge \rho/4$?};
\node[test] (t4) at (0,-4.65) {Does $v$ follow the snapshot list?};
\node[act] (a1) at (7.1,0) {\textbf{Abandon} the chase and start a new one.};
\node[act] (a2) at (7.1,-1.55) {\textbf{Complete.} Replay the chase as one state of a player in the \emph{replay game}: depth $h-1$, density exponent $y+1$. Then rewind.};
\node[act] (a3) at (7.1,-3.1) {\textbf{Hide.} Advance the \emph{block game} on a block of~$W$: depth $h$, density exponent about $x - y$.};
\node[act] (a4) at (7.1,-4.65) {\textbf{Follow.} Advance the \emph{pinned game} of the snapshot list: depth $h-1$, density exponent $x + f + 11$.};
\node[act] (a5) at (7.1,-6.2) {\textbf{Escape.} Append the current state $(M,v)$ to the snapshot list.};
\draw[arr] (t1) -- node[lab, above]{yes} (a1);
\draw[arr] (t2) -- node[lab, above]{yes} (a2);
\draw[arr] (t3) -- node[lab, above]{yes} (a3);
\draw[arr] (t4) -- node[lab, above]{yes} (a4);
\draw[arr] (t1) -- node[lab, right]{no} (t2);
\draw[arr] (t2) -- node[lab, right]{no} (t3);
\draw[arr] (t3) -- node[lab, right]{no} (t4);
\draw[arr] (t4.south) |- node[lab, pos=0.25, right]{no} (a5.west);
\end{tikzpicture}
\caption{What the adversary does whenever the real player outputs a new state $(M,v)$ at a boundary during a chase. Here $(h,x)$ are the depth and density exponent of the current game, $W$ is the set of saturated keys, $y = \min(x, a_{h-1}+4b_{h-1}+10)$, and $f = F_{h-1}(y+1)$. The three recursive games have smaller index than the current game, and the block and pinned games are suspended and resumed as the player's behavior changes.}
\label{fig:flow}
\end{figure}

\hd{The rule at a boundary.}
Let $(M,v)$ be the current state of $\sigma$, and let $X$ be the current key set of the real game. The adversary proceeds as follows (see \cref{fig:flow}).
\begin{enumerate}[label=(R\arabic*), leftmargin=2.7em]
\item\label{R1} \emph{Abandon.} If the cost of $\sigma$ since the start of the chase exceeds $D$, the chase is abandoned, and a new chase starts at the current boundary.
\item\label{R2} \emph{Complete.} Otherwise, if $\mu(W) \ge \tau$, the chase is complete, and the real game is rewound to the start of the chase; \cref{subsec:charging,subsec:replay} describe what happens next.
\item\label{R3} \emph{Hide.} Otherwise, if $\mu(E_v\cap W) \ge \rho/4$, let $j$ be the smallest live level with $\nu_j(E_v) \ge \rho 2^{-j/2}/32$, which exists by \cref{lem:blocks}. Advance the subgame of the block $\nu_j$ with the state $(M,v)$.
\item\label{R4} \emph{Follow.} Otherwise, if $v$ follows the snapshot list, advance the pinned subgame of the current list with the state $(M,(v,M|_Q))$.
\item\label{R5} \emph{Escape.} Otherwise, $(M,v)$ escapes. Indeed, $\mu(E_v) \ge \rho$; less than $\rho/4$ of this lies in $W$; and less than $\rho/4$ of it repeats a first probe from the list. Append $(M,v)$ to the snapshot list, discard the pinned subgame of the old list, update $W$ and the blocks, and go back to~\ref{R2}.
\end{enumerate}
In~\ref{R3}, the state $(M,v)$ is valid for $X$ in the block scheme, because it is valid in the original scheme. In~\ref{R4}, $(M,(v,M|_Q))$ is valid for $X$ in the pinned scheme, by \cref{lem:pinning}(b).

\hd{Advancing a subgame.}
To advance a subgame $\cG$ with a state $s$ whose memory is $M$, the adversary does the following.
\begin{enumerate}[label=(A\arabic*), leftmargin=2.7em]
\item\label{A1} If there is no subgame for this block or snapshot list, it starts one with initial set $X$ and initial state $s$, and sets $X(\cG) = X$, $M(\cG) = M$, and $c(\cG) = 0$.
\item\label{A2} Otherwise, $\cG$ is pending. The adversary gives $\cG$ the state $s$ as the answer to its pending batch, increases $c(\cG)$ by $\dH(M(\cG),M)$, and sets $M(\cG) = M$. If now $c(\cG) > T'm(\cG)$, where $m(\cG)$ is the horizon of $\cG$, then the adversary of $\cG$ has \emph{won}. The subgame is discarded, and the adversary goes back to~\ref{R1}.
\item\label{A3} Now $s$ is valid for $X(\cG)$ by~\ref{F1}, since $X(\cG) \subseteq X$, and $c(\cG) \le T'm(\cG)$. So the winning adversary of $\cG$ does not stop, since stopping would let the player of $\cG$ survive. It requests a nonempty batch $K \subseteq U\setminus X(\cG)$, and the adversary adds $K$ to $X(\cG)$. If $K \subseteq X$, the request is \emph{redundant}: the adversary answers it with $s$ again, which adds nothing to $c(\cG)$, and repeats this step. Otherwise, it inserts $K\setminus X$ into the real game as the next batch. Then $\sigma$ responds, and the adversary is at a new boundary.
\end{enumerate}
A redundant request uses up at least one key of the horizon of $\cG$, so step~\ref{A3} is repeated only finitely often.

\hd{Why suspending is sound.}
A subgame may stay pending for a long time while other subgames run, the snapshot list grows, or $\sigma$ hides elsewhere. This causes no problem. When $\cG$ is advanced again, every key it has requested is in the real key set, so by~\ref{F1}, the state it receives is valid for $X(\cG)$. By the triangle inequality, the cost $\dH(M(\cG),M)$ that it observes is at most the cost of $\sigma$ between the two boundaries. So every play of a subgame is a legal play of its game in which the player never outputs an invalid state. Since the adversary of the subgame is winning, the subgame can end only with a win in~\ref{A2}. A win forces $\sigma$ to change more than $T'm(\cG)$ cells during the lifetime of the subgame.

\subsubsection{Budgets and termination}\label{subsec:charging}

In \cref{subsec:replay}, completed chases answer the batches of a depth-$(h-1)$ \emph{replay game} with horizon $m_\rep = \lfloor m/2\rfloor$ and advice length $B_\rep = \lfloor m/\beta^{f+3}\rfloor$. Since $m/\beta^{f+3} \ge 2$ (\cref{subsec:verify}), we have $B_\rep \ge m/(2\beta^{f+3})$, so the replay game has at most $\lfloor m_\rep/B_\rep\rfloor \le \beta^{f+3}$ batches, with at most $m/2$ keys in total. The real game proceeds as follows. First, the adversary runs chases until one completes. Then, for each batch $K$ of the replay game, it inserts $K\setminus X$ into the real game if this set is nonempty, and again runs chases until one completes. Whenever a chase completes, the real game is rewound to the boundary at which that chase started (rule~\ref{R2}). So the current history consists of the replay batches, the abandoned chases, and the running chase, if any, and each new chase starts at the end of the current history.

\begin{lemma}\label{lem:charging}
Consider the process above, driven by any sequence of at most $\beta^{f+3}$ replay batches with at most $m/2$ keys in total.
\begin{enumerate}[label=(\alph*)]
\item The current history of the real game is always legal: it has fewer than $0.51m$ keys, in fewer than $0.02m/B$ batches.
\item At most $2\beta^{f+8}$ chases are abandoned, and the process performs only finitely many steps. In particular, running chases until one completes always terminates.
\end{enumerate}
\end{lemma}

\begin{proof}
We prove~(a) by induction on the number of real batches inserted so far, including those that were deleted later. A rewind only shortens the current history, so it keeps it legal. Consider the moment just before a real batch is inserted, and assume that the current history is legal. Since $\sigma$ survives, its cost on the current history is at most $Tm$. We call the abandoned chases and the running chase, if any, \emph{current}; these are the chases whose batches are in the current history. A subgame is \emph{current} if it belongs to a current chase. We derive four bounds.

\emph{Won subgames.} Assign block subgames of level $j$ to \emph{track} $j \in \{1,\dots,J\}$, and pinned subgames to track $0$. Each track has at most one subgame alive at any time. So the lifetimes of the current subgames won on one track are disjoint parts of the current history. Every won subgame $\cG$ forced $\sigma$ to change more than $T'm(\cG)$ cells during its lifetime. Summing over the current subgames won on one track shows that their total horizon is less than $Tm/T'$. Summing over the $J+1$ tracks,
\begin{equation}\label{eq:won}
  \sum_{\cG\text{ current and won}} m(\cG) \;<\; \frac{(J+1)\,Tm}{T'} \;=\; \frac{(J+1)\,m}{1000(J+2)} \;<\; \frac{m}{1000}.
\end{equation}

\emph{Chases.} The abandoned chases are disjoint parts of the current history, and during each of them, the cost of $\sigma$ exceeded $D$. So fewer than $Tm/D$ chases were abandoned. Since $Tm/\beta^{f+8} \ge 2$ (\cref{subsec:verify}), we have $D \ge Tm/(2\beta^{f+8})$, so at most $2\beta^{f+8}$ chases were abandoned. Together with the running chase, there are at most $2\beta^{f+8} + 1 \le 3\beta^{f+8}$ current chases.

\emph{Subgames that were not won.} For each block and for each snapshot list, at most one subgame was started and not won, since a new subgame for the same block or list starts only after the previous one was won. A chase creates fewer than $2^j$ blocks of level $j$, and it has fewer than $R$ nonempty snapshot lists, by \cref{lem:few-snapshots}. So the subgames of one chase that were not won have total horizon at most
\begin{equation}\label{eq:unfinished}
  R\,m_\pin + \sum_{j=1}^J 2^jm_j \;\le\; \mbar + \mbar\sum_{j\ge 1}2^{-j} \;\le\; 2\mbar.
\end{equation}
Over all current chases, this is at most $3\beta^{f+8}\cdot 2\mbar \le 6m/\beta^6$.

\emph{Keys and batches.} By~\eqref{eq:won} and~\eqref{eq:unfinished}, all current subgames, including the one that requests the upcoming batch, have total horizon less than $m/1000 + 6m/\beta^6 < 0.01m$. A subgame $\cG$ requests at most $m(\cG)$ keys in at most $m(\cG)/B$ batches, because every subgame has advice length at least $B$: block games have advice length $B$, and pinned games have $B_\pin \ge B$. Every batch of the current history is part of a request of a current subgame or part of a replay batch. Therefore, after the upcoming batch, the current history will have fewer than $0.01m + m/2 = 0.51m$ keys, in fewer than $0.01m/B + \beta^{f+3} \le 0.02m/B$ batches. Here we used $m/B \ge \beta^F \ge \beta^{f+20}$ (\cref{subsec:verify}). Since $m/B \ge 1$, we have $0.02m/B \le \lfloor m/B\rfloor$, so the current history remains legal. This proves~(a).

For~(b), the bound on abandoned chases was shown above, and at most $\beta^{f+3} + 1$ chases complete, one for each output of the replay player. Each chase performs only finitely many steps. Indeed, while a chase runs, it is part of the current history, which is legal by~(a), so $\sigma$ changes at most $Tm$ cells during the chase. Applied to the subgames of this chase, the argument for~\eqref{eq:won} shows that those that are won have total horizon less than $m/1000$, and by~\eqref{eq:unfinished}, the others have total horizon at most $2\mbar$. Each real batch and each redundant request uses up at least one unit of the horizon of one of its subgames, each win answers an earlier request, and the chase has fewer than $R$ snapshots. So the process is finite. Since at most $2\beta^{f+8}$ chases are abandoned, running chases until one completes always terminates.
\end{proof}

\subsubsection{Replaying completed chases}\label{subsec:replay}

Let $M_*$ be the memory of the initial state of $\sigma$ for $X_0$. It does not depend on the batches, so we may hardwire it into a scheme.

Consider a chase that completes. Let $M_G$ and $X_G$ be the memory and the key set of the real game at the start of the chase, and let $(M_1,v_1),\dots,(M_k,v_k)$ be its snapshots, where $k < R$. Let $X_i \supseteq X_G$ be the key set at the time of snapshot $i$; since $\sigma$ survives, $(M_i,v_i)$ is valid for $X_i$. Two facts make the chase cheap to describe.
\begin{itemize}[leftmargin=1.5em]
\item $\dH(M_*,M_G) \le Tm$, since the cost of $\sigma$ is at most $Tm$.
\item Write $M_0 = M_G$. Since the chase was not abandoned, the triangle inequality gives
\[
  \sum_{i=1}^k\dH(M_{i-1},M_i) \;\le\; D.
\]
So $M_1,\dots,M_k$ are determined by $M_G$ and a list of at most $D$ \emph{changes} $(i,s,c)$. Each change records that cell $s$ has content $c$ in $M_i$ but a different content in $M_{i-1}$.
\end{itemize}

\begin{lemma}[Replay]\label{lem:replay}
There is a depth-$(h-1)$ scheme, which depends on $M_*$, with measure $\mu$, advice length $B_\rep = \lfloor m/\beta^{f+3}\rfloor$, and density $\beta^{-(y+1)}$, with the following property. For every chase that completes in the real game, there is an advice string $v_G$ of the scheme such that $(M_G,v_G)$ is valid for $X_G$ with acceptance cap $RP$.
\end{lemma}

\begin{proof}
\emph{Sampling cells.} Since $S \le 2^w$, we can embed $[S]$ into the field $\F = \F_{2^w}$ by an injection $\iota$. Fix a set $I \subseteq \F$ of size $\lceil 2^{w+2}/r\rceil$; this is at most $2^w$, because $4 < r \le 2^w$ (\cref{subsec:verify}). For a \emph{seed} $(\gamma_1,\gamma_0) \in \F^2$, let
\[
  Z(\gamma_1,\gamma_0) = \{s \in [S] : \gamma_1\iota(s) + \gamma_0 \in I\}.
\]
For a uniformly random seed, the events $s \in Z$ for $s \in [S]$ are pairwise independent, and each has probability $p = |I|/2^w \in [4/r, 5/r]$.

Fix a completed chase, and let $W$ be its saturated set, so that $\mu(W) \ge \tau$. Each $u \in W$ has $r$ distinct first probes $s_1,\dots,s_r$ in snapshots in which it is active. The number $H_u$ of these cells that lie in $Z$ has mean $pr \ge 4$ and, by pairwise independence, variance at most $pr$. By Chebyshev's inequality, $\Pr[H_u = 0] \le pr/(pr)^2 \le 1/4$. So the expected measure of the keys $u \in W$ with $H_u = 0$ is at most $\mu(W)/4$, and by Markov's inequality, it exceeds $\mu(W)/2$ with probability at most $1/2$. Let $\Diff = \{s : M_G[s] \ne M_*[s]\}$, so $|\Diff| \le Tm$. Then $\E|Z\cap\Diff| \le pTm$, and by Markov's inequality, $|Z\cap\Diff| > 4pTm$ with probability at most $1/4$. So some seed satisfies both of the following:
\begin{enumerate}[label=(\roman*)]
\item the keys $u \in W$ with $H_u \ge 1$ have measure at least $\mu(W)/2 \ge \tau/2$;
\item $|Z\cap\Diff| \le 4pTm \le 20Tm/r$.
\end{enumerate}

\emph{Advice strings.} An advice string of the replay scheme encodes, in a fixed format with counts:
\begin{itemize}[leftmargin=1.5em]
\item a seed $(\gamma_1,\gamma_0) \in \F^2$, which defines a set $Z$ of cells;
\item a list of at most $20Tm/r$ \emph{exceptions} $(s,c) \in [S]\times[2^w]$;
\item a list of $k < R$ advice strings $v_1,\dots,v_k \in \cV$;
\item a list of at most $D$ changes $(i,s,c) \in [R]\times[S]\times[2^w]$.
\end{itemize}
In \cref{subsec:verify}, we check that this fits in $B_\rep$ bits.

\emph{Active sets and trees.} For an advice string as above, let $E_\rep$ be the set of keys $u$ such that $u \in E_{v_i}$ and $\pi_{v_i}(u) \in Z$ for some $i$. For $u \in E_\rep$, let $t(u)$ be the smallest such $i$. The replay scheme consists of the advice strings with $\mu(E_\rep) \ge \tau/2$. Since $\tau/2 = \beta^{-y}/32 \ge \beta^{-(y+1)}$, it has density $\beta^{-(y+1)}$. For a memory $M'$, define the content of cell $s$ \emph{as of snapshot $i$} to be the content $c$ of the last change $(i',s,c)$ in the list with $i' \le i$, if there is one, and $M'[s]$ otherwise. The tree of $u \in E_\rep$ simulates $\cT_{v_{t(u)},u}$, and answers each read of a cell $s$ with its content as of snapshot $t(u)$. The exception is the first read, of the cell $s_1 = \pi_{v_{t(u)}}(u) \in Z$, which never reads $M'$. If the change list does not determine its content, the tree uses the exception for $s_1$ if there is one, and $M_*[s_1]$ otherwise. This tree reads $M'$ at most $h-1$ times, so the scheme has depth $h-1$.

\emph{Validity.} For a completed chase, let $v_G$ encode the good seed, the exceptions $\{(s,M_G[s]) : s \in Z\cap\Diff\}$, the advice strings of the snapshots, and the changes of the chase. By~(i), $\mu(E_\rep) \ge \tau/2$, so $v_G$ belongs to the scheme. On the memory $M' = M_G$, the content of every cell as of snapshot $i$ is its content in $M_i$. This holds also for the first read, because if $s_1 \notin \Diff$, then $M_G[s_1] = M_*[s_1]$. So the tree of $u$ outputs $\cT_{v_{t(u)},u}(M_{t(u)})$. We now check validity.
\begin{itemize}[leftmargin=1.5em]
\item[\ref{V1}] If $u \in X_G\cap E_\rep$, then $u \in X_{t(u)}\cap E_{v_{t(u)}}$, so $u$ is accepted, since the snapshot $(M_{t(u)},v_{t(u)})$ is valid for $X_{t(u)}$.
\item[\ref{V2}] Every accepted key $u \in E_\rep$ is an accepted active key of the snapshot $(M_{t(u)},v_{t(u)})$. Each snapshot accepts at most $P$ active keys, so at most $kP \le RP$ keys are accepted.\qedhere
\end{itemize}
\end{proof}

\hd{The replay player.}
The \emph{replay game} is the game on the scheme of \cref{lem:replay}, with initial set $X_0$, acceptance cap $RP$, horizon $m_\rep = \lfloor m/2\rfloor$, and cost rate $4T$. Its player strategy is as follows.
\begin{itemize}[leftmargin=1.5em]
\item \emph{Initial state.} Run the real game from the initial state of $\sigma$, running chases until one completes. Output $(M_G,v_G)$ for that chase.
\item \emph{After each replay batch $K$.} Insert $K\setminus X$ into the real game if it is nonempty. Run chases until one completes, and output $(M_G,v_G)$ for that chase.
\end{itemize}
Everything here is deterministic, so this is a player strategy. By \cref{lem:charging}, the current history of the real game stays legal and each step terminates. Every output is valid. Indeed, every replay batch so far was inserted into the real game before the chase in question started, and replay batches are never deleted, so the key set of the replay game is contained in $X_G$; validity follows from \cref{lem:replay} and~\ref{F1}. Each output memory $M_G$ is the memory of $\sigma$ at the end of the current history when the chase in question started. Since only batches of completed chases are ever deleted, these boundaries stay in the current history, and they occur in it in the order of the outputs. So by the triangle inequality, the cost of the replay player is at most the cost of $\sigma$ on the current history, which is at most $Tm \le 4T\lfloor m/2\rfloor$, since $m \ge 2$. So this player survives the replay game.

On the other hand, the replay game satisfies the hypotheses of \cref{prop:inductive} with index smaller than $F$ (\cref{subsec:verify}), so no player survives it. This contradiction completes the inductive step, once we have verified the parameters.

\subsubsection{Verifying the recursive calls}\label{subsec:verify}

\Cref{tab:calls} lists the three kinds of games to which we apply the induction hypothesis. For each, we verify~\ref{I1}--\ref{I4} with index smaller than $F$. We also verify the inequalities used in \cref{subsec:charging,subsec:replay}.

\begin{table}[t]
\centering
\small
\setlength{\tabcolsep}{5pt}
\renewcommand{\arraystretch}{1.25}
\begin{tabular}{@{}l cccccccc@{}}
\toprule
Game & Depth & Measure & Density exp. & Horizon & Advice length & Cap & Cost rate \\
\midrule
Block (level $j$) & $h$ & $\mu_j$ & $z_j$ & $m_j = \lfloor\mbar/4^j\rfloor$ & $B$ & $P$ & $T'$ \\
Pinned & $h-1$ & $\mu_\pin$ & $x_\pin$ & $m_\pin = \lfloor\mbar/R\rfloor$ & $B_\pin = B\beta^{x_\pin+2}$ & $P$ & $T'$ \\
Replay & $h-1$ & $\mu$ & $y+1$ & $m_\rep = \lfloor m/2\rfloor$ & $B_\rep = \lfloor m/\beta^{f+3}\rfloor$ & $RP$ & $4T$ \\
\bottomrule
\end{tabular}
\caption{The three kinds of recursive games in the inductive step. The parameters are defined in \cref{tab:params}, and $z_j$ in \cref{lem:blocks}.}
\label{tab:calls}
\end{table}

\hd{Two inequalities.}
Since $y \le a + 4b + 10$ and $a \ge b \ge 8$,
\begin{equation}\label{eq:f-bound}
  f = a + b(y+1) \;\le\; a + ab + 4b^2 + 11b \;\le\; \Bigl(\frac18 + 1 + 4 + \frac{11}{8}\Bigr)ab \;<\; 7ab.
\end{equation}
We claim that
\begin{equation}\label{eq:pin-gap}
  F \;\ge\; F_{h-1}(x_\pin) + 2x_\pin + f + 18.
\end{equation}
Indeed, substituting $x_\pin = x + f + 11$, the right side equals $(b+2)x + (b+3)f + a + 11b + 40$. Its coefficient of $x$ is $b + 2 < b + 8$. By~\eqref{eq:f-bound} and $a \ge b \ge 8$, its constant term is at most $7(b+3)ab + a + 11b + 40 \le 7ab^2 + 21ab + 17a < 11ab^2 < 1024ab^2$. So~\eqref{eq:pin-gap} holds term by term. Dropping $F_{h-1}(x_\pin) \ge 0$ from~\eqref{eq:pin-gap} gives
\begin{equation}\label{eq:F-big}
  F \;\ge\; 2x + 3f + 40.
\end{equation}
Consequently, $m/B \ge \beta^F \ge \beta^{f+20}$, as used in \cref{lem:charging}. Moreover, $x + f + 10 < F \le A$, so $r \le R \le \beta^A \le N \le 2^w$ by~\eqref{eq:root}, as used in \cref{lem:replay}; and $r \ge \beta^8 > 4$.

\hd{Block games.}
These arise only when $x > y$, so $y = a + 4b + 10$. Since $z_j < x - y + 2 - j/(2\lg\beta)$,
\[
  F - F_h(z_j) \;=\; (b+8)(x - z_j) \;>\; (b+8)(y-2) + \frac{(b+8)\,j}{2\lg\beta} \;\ge\; f + 16 + \frac{2j}{\lg\beta}.
\]
The last step uses $b + 8 \ge 4$ and $(b+8)(y-2) - (f+16) = 8y - a - 3b - 32 = 7a + 29b + 48 > 0$. In particular, $F_h(z_j) < F$. For~\ref{I2}, note that $\beta^{2j/\lg\beta} = 4^j$. So $m/\beta^{f+14} \ge B\beta^{F - f - 14} \ge 4^j\beta^2\cdot B\beta^{F_h(z_j)}$. The right side is an integer, so $\mbar \ge 4^j\beta^2 B\beta^{F_h(z_j)}$, and therefore $m_j = \lfloor\mbar/4^j\rfloor \ge B\beta^{F_h(z_j)}$. The other parts of~\ref{I2} hold because the advice length and the cap are unchanged.

\hd{Pinned games.}
By~\eqref{eq:pin-gap}, $F_{h-1}(x_\pin) < F$. For~\ref{I2}, we have $B_\pin \ge B \ge B_*$. Using~\eqref{eq:pin-gap}, $R = \beta^{x_\pin - 1}$, and $B_\pin = B\beta^{x_\pin+2}$,
\[
  \frac{m}{\beta^{f+14}} \;\ge\; B\beta^{F - f - 14} \;\ge\; B\beta^{F_{h-1}(x_\pin) + 2x_\pin + 4} \;=\; R\beta^3\cdot B_\pin\beta^{F_{h-1}(x_\pin)}.
\]
The right side is an integer, so $\mbar$ is at least the right side. Therefore $m_\pin = \lfloor\mbar/R\rfloor \ge B_\pin\beta^{F_{h-1}(x_\pin)}$.

\hd{The replay game.}
Its index is $F_{h-1}(y+1) = f < F$, by~\eqref{eq:F-big}. For~\ref{I2}: $m/\beta^{f+3} \ge B\beta^{F-f-3} \ge 2B$, so $B_\rep \ge B \ge B_*$, and also $m/\beta^{f+3} \ge 2$, as used in \cref{subsec:charging}. Moreover, $B_\rep\beta^f \le m/\beta^3 \le \lfloor m/2\rfloor = m_\rep$, since $m \ge \beta^3 \ge 4$. The cap is $RP \ge P \ge N$. Similarly, $Tm/\beta^{f+8} \ge B\beta^{F-f-8} \ge 2$, as used in \cref{lem:charging}.

It remains to check that the advice of \cref{lem:replay} fits in $B_\rep$ bits. Since $R \le 2^w$ and $S \le 2^w$, every index and content in it takes at most $w$ bits. The exceptions are at distinct cells, and we keep only the last change for each pair $(i,s)$, which does not affect the content of any cell as of any snapshot. So the three counts are at most $S$, $R$, and $RS \le 2^{2w}$, and the seed and the counts take at most $7w$ bits, each exception takes $2w$ bits, each change takes $3w$ bits, and the advice strings take at most $RB$ bits. In total, this is at most $RB + 40w(Tm/r + D + 1)$ bits. Now $RB = \beta^{x+f+10}B \le m/\beta^{f+20}$, by~\eqref{eq:F-big}. Since $T \le \beta$ (\cref{lem:consequences}(b)), $w \le \beta$, and $D \le Tm/\beta^{f+8}$,
\[
  w\Bigl(\frac{Tm}{r} + D + 1\Bigr) \;\le\; \beta\Bigl(\frac{2m}{\beta^{f+7}} + 1\Bigr) \;\le\; \frac{3m}{\beta^{f+6}},
\]
where the last step uses $m \ge \beta^{f+7}$. So the advice has at most $m/\beta^{f+20} + 120m/\beta^{f+6} \le m/(2\beta^{f+3}) \le B_\rep$ bits.

\hd{Invariants~\ref{I1}, \ref{I3}, and~\ref{I4}.}
Let $F'$ be the index of a recursive game. We have shown that $F' \le F - 1$, so~\ref{I1} holds, and $A - F' \ge A - F + 1$. For~\ref{I3}: since $J \le A\lg\beta$, the cost rates $T' = 1000(J+2)T$ and $4T$ are at most $\Gamma T \le T_0\Gamma^{A-F+1} \le T_0\Gamma^{A-F'}$. For~\ref{I4}, it suffices to show that the new value of $P\lambda$ is at most $\beta^{2A}$ times the old one, and at most $(S/N)\beta^{2A}$ times the old one for the two games of depth $h-1$.
\begin{itemize}[leftmargin=1.5em]
\item \emph{Block games.} The cap is $P$, and by \cref{lem:blocks}, the largest atom is at most $16\beta^x\lambda \le \beta^{2A}\lambda$, since $x < A$ and $\beta \ge 16$.
\item \emph{Pinned games.} The cap is $P$. If $q = S$, then $\lambda_\pin \le \lambda$. Otherwise, $q \ge 2048BR$, and $B \ge B_* \ge N/(2\beta^A)$ by~\eqref{eq:Bstar}, so
\[
  \frac{\lambda_\pin}{\lambda} \;\le\; \frac{32RS}{q\rho} \;\le\; \frac{32RS\beta^x}{2048BR} \;=\; \frac{S\beta^x}{64B} \;\le\; \frac{S}{32N}\,\beta^{A+x} \;\le\; \frac{S}{N}\,\beta^{2A}.
\]
\item \emph{The replay game.} The measure is unchanged, and the cap is $RP \le \beta^AP$, since $R \le \beta^A$.
\end{itemize}
This completes the verification, and with it the proofs of \cref{prop:inductive} and \cref{lem:main}.\hfill\qed

\section{Related Work}\label{sec:related}

We first discuss upper and lower bounds for dictionaries, which support insertions and lookups, and then for \emph{ordered} dictionaries, which also support predecessor and successor queries.

\subsection{Upper bounds for dictionaries}\label{sec:related-upper}

\hd{Hashing.}
The classical analyses of hashing assume a fully random hash function, and show that each operation takes $O(1)$ expected time~\cite{Pet57,Knu63}. Carter and Wegman~\cite{CW79} showed that a hash function drawn from a small universal family suffices, so that the random bits fit in $O(1)$ words. Dietzfelbinger and Meyer auf der Heide~\cite{DMadH90} gave a dictionary in which every operation takes $O(1)$ time with high probability. Dynamic perfect hashing~\cite{DKM+94} achieves lookup with worst-case $O(1)$ time and expected amortized $O(1)$ time insertions.  Cuckoo hashing~\cite{PR04} has constant worst-case lookup time and constant amortized expected insertion time. Arbitman, Naor, and Segev~\cite{ANS09} de-amortize cuckoo hashing, so that every operation takes constant worst-case time with high probability, and later achieve the same guarantee with a space-efficient representation~\cite{ANS10}.

\hd{Very small failure probabilities.}
In the high-probability results above, an operation exceeds constant time with probability $1/\poly(n)$. Goodrich, Hirschberg, Mitzenmacher, and Thaler~\cite{GHMT12} reduce this failure probability to $1/n^{\omega(1)}$. Iceberg hashing~\cite{BCF+23} and the hash table of Kuszmaul~\cite{Kus22} reduce it to at most $2^{-n^{1-\varepsilon}}$, for any constant $\varepsilon > 0$; the latter does so without fully random hash functions, using only $O(n)$ random bits.

\hd{Deterministic static dictionaries.}
For a static set, randomness is not needed to make lookups fast. Fredman, Koml\'os, and Szemer\'edi~\cite{FKS84} showed that $n$ keys can be stored in $O(n)$ words so that every lookup takes $O(1)$ time in the worst case. Such a table can be constructed in expected linear time~\cite{FKS84}, and deterministically in $O(n^3w)$ time~\cite{FKS84}, in $O(n\lg n)$ time~\cite{HMP01}, and in $O(\lg\lg n)$ times the time needed to sort the keys~\cite{Ruz08}. Alon and Naor~\cite{AN96} derandomize a variant of the scheme of~\cite{FKS84} in nearly linear time, at the price of lookup time $O(w/\lg n)$. Whether a table with constant lookup time can be constructed deterministically in linear time is a major open question. It concerns computation time on the word RAM: in the cell-probe model, where computation is free, such a table can be constructed deterministically with $O(n)$ probes.

\hd{Uniformity.}
The construction of~\cite{HMP01} is weakly nonuniform: it relies on an error-correcting code that depends on $w$ and is not known to be computable in time polynomial in $w$. Ru\v{z}i\'c~\cite{Ruz08u} gives \emph{uniform} deterministic dictionaries, which need no such precomputed code. In particular, \cite{Ruz08u} finds a perfect multiplicative hash function with range polynomial in $n$ in $O(nw\lg^2 n)$ time, which together with the uniform part of~\cite{HMP01} yields a uniform static dictionary with constant lookup time; we use this construction in \cref{sec:static}.

\hd{Deterministic dynamic dictionaries.}
Whether deterministic dynamic dictionaries can match hashing is a long-standing open problem~\cite{DKM+94,MNR90,Sun91}, which Thorup~\cite{Tho13} described as the second most important problem in derandomization after $\mathrm{RP} = \mathrm{P}$. For keys of $O(\lg n)$ bits, the best previous bound in linear space was the $O((\lg\lg n)^2/\lg\lg\lg n)$ time of exponential search trees~\cite{And96,AT00,AT07}, which also answer predecessor queries; \cref{thm:upper} improves it to $(\lg\lg n)^{1+o(1)}$. Deterministic constant time is possible only in two extreme regimes of key length~\cite[Theorem~1.3]{YZ26}: for very short keys, of $\lg n + O(\lg\lg n)$ bits, and for very long keys, of $n^{\Omega(1)}$ bits. The latter regime is handled by the dynamic fusion trees of P\u{a}tra\c{s}cu and Thorup~\cite{PT14}, and earlier in the cell-probe model by Ajtai, Fredman, and Koml\'os~\cite{AFK84}; see \cref{sec:related-ordered} for other work on fusion trees.

\hd{Trading lookups against insertions.}
Hagerup, Miltersen, and Pagh~\cite[Theorem~1.2]{HMP01} support lookups in time $O(t)$ and insertions in time $O(n^{1/t})$; in particular, lookups can take constant time if insertions may take time $O(n^{\varepsilon})$ for a constant $\varepsilon > 0$. Ru\v{z}i\'c~\cite{Ruz08u} obtains the same trade-off uniformly, with amortized updates, and Pagh~\cite{Pag00} gives a trade-off with $(\lg\lg n)^{O(1)}$ lookups and $(\lg n)^{O(1)}$ updates. With insertions in time $n^{\varepsilon}$, the asymmetric bound of \cref{thm:upper} improves the lookup time from $O(1/\varepsilon)$ to $(\lg(1/\varepsilon))^{1+o(1)}$.

\subsection{Lower bounds for dictionaries}\label{sec:related-lower}

\hd{Why determinism must be used.}
A lower bound for deterministic dictionaries must exploit determinism, since randomized dictionaries take constant time. This rules out the standard techniques for dynamic cell-probe lower bounds, such as the chronogram method of Fredman and Saks~\cite{FS89} and the information-transfer method of P\u{a}tra\c{s}cu and Demaine~\cite{PD06}. These techniques bound the cost of random sequences of operations, so they apply to randomized data structures as well. Cell-probe lower bounds for dictionaries are known when the space is close to the information-theoretic minimum: Li, Liang, Yu, and Zhou~\cite{LLYZ23} showed that the time/space trade-off achieved by the hash tables of Bender, Farach-Colton, Kuszmaul, Kuszmaul, and Liu~\cite{BFK+22} is optimal. These lower bounds also hold for randomized dictionaries, and they stem from the space restriction.

\hd{Restricted classes of data structures.}
Before~\cite{YZ26}, lower bounds for deterministic dictionaries were known only for restricted classes of data structures. Dietzfelbinger et al.~\cite{DKM+94} proved a tight $\Theta(\lg n)$ bound on the amortized time of a class of deterministic hashing schemes. Mehlhorn, N\"aher, and Rauch~\cite{MNR90} proved a tight $\Theta(\lg\lg n)$ bound for a larger class that includes search trees.

\hd{Sundar's multilevel hashing model.}
Sundar~\cite{Sun91} considered multilevel hashing schemes, in which memory is organized in levels and a lookup reads one cell per level, starting from a fixed root cell. They charged each operation for every cell that newly appears on the lookup path of a stored key, even if no cell content changes. In this model, they proved an amortized lower bound of $\Omega(\lg\lg n)$, by induction on the number of probes of a lookup.

\hd{General deterministic dictionaries.}
Yingchareonthawornchai and Zuzic~\cite{YZ26} proved the first lower bound that applies to every deterministic dictionary: in the cell-probe model, a linear-space dictionary over the universe $[n^2]$ has amortized cost $\Omega(\lg\lg\lg n)$ per operation. They also showed that if every lookup makes at most $d$ probes, then some sequence of $n$ insertions must change memory cells $n^{1+\varepsilon_d}$ times, where $\varepsilon_d = 2^{-O(2^d)}$, and they proved lower bounds for all key lengths~\cite[Theorem~1.3]{YZ26} and for dictionaries with $n^{1+\varepsilon}$ cells~\cite[Corollary~6.6]{YZ26}. Their proof, and hence ours, is based on the same high-level inductive argument that Sundar originally developed. \Cref{thm:main,thm:tradeoff} improve their bounds to $\Omega(\lg\lg n/\lg\lg\lg n)$ and $\varepsilon_d = 2^{-O(d\lg d)}$, and the alternative proof in \cref{app:elimination} improves them further to $\Omega(\lg\lg n)$ and $\varepsilon_d = 2^{-O(d)}$ (\cref{thm:pe,thm:pe-tradeoff}).

\subsection{Ordered dictionaries}\label{sec:related-ordered}

An \emph{ordered dictionary} also answers predecessor and successor queries. Unlike dictionaries, ordered dictionaries cannot take constant time, even with randomization.

\hd{Search trees.}
Balanced search trees, starting with the AVL trees of Adelson-Velsky and Landis~\cite{AVL62}, support all operations in $O(\lg n)$ worst-case time using only comparisons, which is optimal for comparison-based data structures.\footnote{Interestingly, balanced search trees were not discovered until several years after the first expected $O(1)$-time hash table \cite{Pet57}.}

\hd{Integer keys with hashing.}
On the word RAM, the van Emde Boas tree~\cite{vEBKZ77} supports all operations on keys from $[U]$ in $O(\lg\lg U)$ time, but uses space proportional to $U$. Willard's y-fast tries~\cite{Wil83} and the structure of Mehlhorn and N\"aher~\cite{MN90} reduce the space to $O(n)$ by storing the relevant parts of the tree in hash tables, and keep $O(\lg\lg U)$ expected time per operation. For polynomial universes this is $O(\lg\lg n)$, which is optimal even for randomized data structures, as discussed below. Both structures rely on hashing for linear space, so derandomizing them requires a deterministic dynamic dictionary.

\hd{Deterministic integer search.}
Fusion trees~\cite{FW93} answer predecessor queries in $O(\lg n/\lg w)$ time. Their fusion nodes take polynomial time per update, so dynamic fusion trees take $O(\lg n/\lg w + \sqrt{\lg n})$ time per operation, which Andersson and Thorup~\cite{AT07} improved to $O(\lg n/\lg w + \lg\lg n)$. Dynamic structures that handle small sets in constant time were first obtained in stronger models. Ajtai, Fredman, and Koml\'os~\cite{AFK84} handle sets of size $w^{O(1)}$ in the cell-probe model, with functions that cannot be implemented efficiently on the word RAM, and the atomic heaps of Fredman and Willard~\cite{FW94} handle sets of size $(\lg s)^{O(1)}$ using precomputed tables of size $s$. Fusion trees and atomic heaps can also be implemented using only $\mathrm{AC}^0$ instructions~\cite{AMT99,Tho03}. P\u{a}tra\c{s}cu and Thorup~\cite{PT14} obtained dynamic fusion nodes that handle sets of size $w^{O(1)}$ in constant time on the standard word RAM, which gives dynamic fusion trees that support insertions, deletions, predecessor queries, and even rank and select queries deterministically in $O(\lg n/\lg w)$ time per operation. Exponential search trees~\cite{And96,AT00,AT07} support all operations in $O(\sqrt{\lg n/\lg\lg n})$ worst-case time, which is optimal as a function of $n$~\cite{BF02}, and in $O(\lg\lg n\cdot\lg\lg U/\lg\lg\lg U)$ worst-case time, which is $O((\lg\lg n)^2/\lg\lg\lg n)$ for polynomial universes. \Cref{thm:upper} reduces the latter bound to $(\lg\lg n)^{1+o(1)}$.

\hd{Lower bounds for predecessor search.}
Lower bounds for static predecessor search also apply to ordered dictionaries, since inserting $n$ keys into an ordered dictionary builds a static data structure for them~\cite[Section~5]{PT14}. Ajtai~\cite{Ajt88} proved the first superconstant lower bound, and Miltersen, Nisan, Safra, and Wigderson~\cite{MNSW98} introduced the round elimination technique. Beame and Fich~\cite{BF02} proved tight bounds for polynomial space as functions of $n$ and of $U$, and Sen and Venkatesh~\cite{SV08} extended them to randomized data structures. P\u{a}tra\c{s}cu and Thorup~\cite{PT06,PT07} determined the optimal time as a function of the space and the word length, for deterministic and randomized data structures alike. In particular, with linear space and a universe of size $n^c$ for a constant $c > 1$, predecessor search takes $\Theta(\lg\lg n)$ time even with randomization. So for ordered dictionaries, \cref{thm:upper} is optimal up to a factor of $(\lg\lg n)^{o(1)}$, and randomization helps by at most this factor.

\hd{Lower bounds for rank and select.}
An ordered dictionary may also be asked for the \emph{rank} of a key, which is the number of stored keys smaller than it, or to \emph{select} the stored key of a given rank. These queries are much harder. Using the chronogram method, Fredman and Saks~\cite{FS89} proved that dynamic prefix parity requires amortized time $\Omega(\lg n/\lg w)$ per operation. This lower bound carries over to dynamic rank by an easy reduction, and to dynamic select by a reduction of P\u{a}tra\c{s}cu and Thorup~\cite{PT14}. Dietz~\cite{Die89} gave optimal algorithms for the related problems of list indexing and subset rank, and the dynamic fusion trees of~\cite{PT14} match the lower bound for rank and select on integer sets. So for $w = \Theta(\lg n)$, rank and select take $\Theta(\lg n/\lg\lg n)$ time, exponentially more than predecessor search, and no data structure that supports them can match \cref{thm:upper}.

\providecommand{\etalchar}[1]{$^{#1}$}

\clearpage
\appendix
\section{Supporting Deletions}\label{sec:deletions}

The construction of \cref{thm:upper} supports only insertions. This appendix adds deletions, with the same bounds. A deleted key is not removed from the structure; it stays there and is marked as dead. To keep dead keys from accumulating, we rebuild the structure in epochs: during each epoch, new keys go into a fresh structure, and the live keys of the old structure migrate into it a few at a time. The accounting is simple. An epoch of $n$ insertions of new keys adds at most $2n$ keys to the fresh structure, namely at most $n$ inserted keys and at most $n$ migrated ones, so the fresh structure never overflows. Two points need care: predecessor and successor queries must skip dead keys without scanning them (\cref{sec:live-keys}), and the rebuilding must be spread over many operations so that all bounds remain worst-case (\cref{sec:deletion-epochs}).

\begin{theorem}[Fully dynamic dictionaries]\label{thm:deletions}
Under the assumptions of \cref{thm:upper}, there is a deterministic dictionary that starts empty, holds at most $n$ keys at any time over an arbitrary sequence of insertions and deletions, uses $O(n)$ words of space, including all shared tables, and $O(n)$ initialization time, and has the following guarantees.
\begin{enumerate}
  \item \textbf{Balanced bound.} Insertions, deletions, lookups, and predecessor and successor queries each take worst-case time $O(\cT(L)) = L^{1+o(1)}$.
  \item \textbf{Asymmetric bound.} For every fixed $\varepsilon \in (0,1)$ and all sufficiently large $n$, put $K = 1 + \ceil{\lg(1/\varepsilon)}$. Then insertions take worst-case time $O(n^{\varepsilon})$, and lookups and deletions take worst-case time $O(\cT(K))$, where the constant in $O(\cT(K))$ does not depend on $\varepsilon$.
\end{enumerate}
\end{theorem}

\subsection{Skipping dead keys within one instance}\label{sec:live-keys}

Consider one instance of the dictionary of \cref{thm:upper}. We call a key \emph{physical} once it has been inserted into the instance; it then stays there for the lifetime of the instance. Each physical key has a stable record that contains the key and a \emph{live bit}. The bottom blocks of \cref{sec:bottom} store pointers to these records, in the asymmetric case as the payloads of the static dictionaries of \cref{lem:static}, and splits and rebuilds of bottom blocks move the pointers but not the records. A lookup finds the record of the query key, if there is one, and reports whether it is live. For the asymmetric bound, which concerns only lookups, nothing more is needed.

\hd{Lists of live and dead keys.}
For predecessor and successor queries, we use the two-color list structure of Dietz and Raman~\cite[Lemma~4.2]{DR91}; see also~\cite[Theorem~3.14]{Mor06}. It maintains a list of at most $n$ colored elements under the following operations, each in deterministic $O(\lg\lg n)$ worst-case time:
\begin{itemize}
  \item insert an element next to a given element;
  \item change the color of an element;
  \item given an element, find the nearest element before it that has a given color.
\end{itemize}
It uses $O(n)$ words, including shared tables that are built in $O(n)$ time~\cite[Section~3.2]{Mor06}.

We keep the records of the physical keys of the instance in two such lists, one in increasing and one in decreasing order of keys, and color each record by its live bit. When a new physical key is inserted, its physical predecessor and successor in the instance tell us where its record goes in each list, and the record stores its positions in both lists. Deleting or reactivating a key recolors its record in both lists. Splits inside the instance leave the lists unchanged.

\hd{Ordered queries.}
To find the live predecessor of a key $x$, where equality is allowed as in \cref{sec:P}, we first find the physical predecessor $p$ of $x$ in the instance. If $p$ does not exist, neither does the live predecessor. If $p$ is live, it is the answer. Otherwise, no physical key lies strictly between $p$ and $x$, so the live predecessor of $x$ is the nearest live element before $p$ in the increasing list, which one list query finds. Live successors are found in the same way, with the decreasing list. So a query takes one query in the instance and at most one list query, however many of the keys are dead.

\subsection{Rebuilding in epochs}\label{sec:deletion-epochs}

Dead keys still occupy space, and an instance of \cref{thm:upper} accepts at most $n$ insertions in total, so we must rebuild.

\hd{Generations and epochs.}
A \emph{generation} consists of two empty instances of \cref{thm:upper}, each of capacity $n$, so it has room for $2n$ physical keys. It also keeps a \emph{log} that lists its physical records in the order of insertion, so that each of its physical keys appears in the log exactly once.

An insertion is \emph{successful} if its key is not present. Time is divided into \emph{epochs} of $n$ successful insertions each. During each epoch, one generation is \emph{active}, and from the second epoch on, the generation that was active during the previous epoch is \emph{frozen}. New physical keys go only into the active generation. The frozen generation changes only through cleared live bits and recolored records; background work of its instances that was pending when it was frozen stays suspended, which is harmless because queries read only committed states (\cref{sec:publication}).

\hd{The invariant.}
Every present key has a live record in exactly one of the at most four instances, and no other record is live.

\hd{Operations.}
\begin{itemize}
  \item \emph{Queries.} A lookup, predecessor query, or successor query is asked of every instance. By the invariant, a key is present if and only if some instance reports it as live, its predecessor is the largest of the live predecessors returned, and its successor is the smallest of the live successors returned.
  \item \emph{Deletion.} To delete a present key, we clear the live bit of its live record and recolor that record in both lists. Deleting an absent key does nothing.
  \item \emph{Insertion.} To insert an absent key, we \emph{activate} it in the active generation. If the active generation already has a record for the key, that record is dead, because the key is absent, and we make it live. Otherwise, we insert the key as a new physical key into an instance of the active generation that has room, and append its record to the log. Inserting a present key does nothing.
  \item \emph{Migration.} In addition, each successful insertion processes the next two records of the frozen log. A dead record is skipped. For a live record, we activate its key in the active generation and then clear the live bit of the frozen record, so that afterwards the key is again live in exactly one instance. Migrations do not count as successful insertions.
\end{itemize}
Each operation preserves the invariant.

\hd{Capacity.}
At the start of an epoch, at most $n$ keys are present, so by the invariant at most $n$ records of the frozen generation are live. No frozen record ever becomes live again, because keys are activated only in the active generation. So at most $n$ keys migrate during the epoch, and the active generation gains at most $2n$ physical keys: at most $n$ from successful insertions and at most $n$ from migrations. This fits into its capacity, and its log ends the epoch with at most $2n$ records. In the next epoch, when this generation is frozen, two of its records are processed per successful insertion, so its entire log is processed within the $n$ successful insertions of that epoch. At the end of that epoch none of its records is live, and we discard it, freeze the active generation, and start a new, empty active generation.

\hd{Worst-case time and space.}
We allocate three generations at initialization. At any time at most two of them are in use, and the third is reset for the next epoch in the background. A reset reinitializes two instances of \cref{thm:upper} and their lists, which takes $O(n)$ time by \cref{thm:upper} and the bounds on the lists. We spread this work evenly over the $n$ successful insertions of an epoch, at a constant amount of work per successful insertion, so the reset is complete when the epoch ends. Switching to the next epoch then changes only pointers and counters. The read-only global tables, such as the table of \cref{sec:fold}, are shared by all instances, so the total space is $O(n)$ words.

A successful insertion makes at most three physical insertions, one for its own key and at most two for migrations, together with a constant number of queries in instances and list operations. A deletion or a query makes a constant number of queries in instances and list operations. In the balanced case, each of these costs $O(\cT(L))$ or $O(\lg\lg n)$ time, which gives the balanced bound. In the asymmetric case, we do not keep the lists, so lookups and deletions make only a constant number of lookups in instances, each in $O(\cT(K))$ time, and insertions take $O(n^\varepsilon)$ time. This proves \cref{thm:deletions}.

\begin{remark}
The same reduction applies to \cref{thm:simple}. Queries and deletions then take worst-case time $O(L^\alpha)$, and insertions take amortized time $O(L^\alpha)$, because every instance still receives only insertions, and each successful insertion makes at most three of them.
\end{remark}

\section{A Double-Logarithmic Lower Bound by Probe Elimination}\label{app:elimination}

In the course of writing this paper, we came across another way to eliminate a probe. It gives an $\Omega(\lg\lg n)$ lower bound, removing the factor of $\lg\lg\lg n$ in the denominator of \cref{thm:main}. We describe the argument here. In \cref{app:pe-tradeoff}, we show that it also improves the trade-off of \cref{thm:tradeoff}.

\begin{theorem}\label{thm:pe}
Fix a constant $C\ge 1$, let $w=2\lceil\lg n\rceil$, and let $U=[n^2]$ or $U=[2^w]$. For all sufficiently large $n$, every deterministic dictionary over $U$ using at most $Cn$ cells of $w$ bits makes $\Omega(n\lg\lg n)$ probes on some legal sequence of $2n$ operations with at most $n$ insertions. Lookups may write to memory.
\end{theorem}

\subsection{Overview}\label{app:pe-overview}

Both arguments have to deal with a player who can change its advice for free. In \cref{sec:proof} we follow the player's advice through a chase, recording snapshots that we can later replay. Here we never ask which advice the player is using. We assign bits to fresh keys in batches, insert just the keys assigned a $1$, and never use any of these keys again for an insertion. Each bit is now a test that we can administer at the very end. We force errors for \emph{every} choice of advice in the \emph{same final memory}.

\hd{Three opportunities to save a probe.}
Fix a family of depth-$h$ lookup trees with advice $v$. On an active key $u$, write $\pi_v(u)$ for the first cell read. We run three depth-$(h-1)$ adversaries, $\mathsf L,\mathsf R,\mathsf E$, on successively smaller scales. For each final choice of $v$, it suffices that one of the three succeed.

First, if many active keys start in a small set of popular cells, we can give $\mathsf L$ the contents of these cells as advice. We allow every assignment, so in particular we allow the final contents.

For the remaining advice strings, $\mathsf R$ answers just the first probe from an old copy of memory, taken when $\mathsf R$ begins. Since the copy is known when we define the new trees, we can build it into the trees for free. If this simulation makes many mistakes and the real lookups make few, many of the tested keys must start in cells that changed.

How can $\mathsf E$ use this information? The player sees the keys we insert before deciding which cells to change. It could change the first cell of every inserted key, even if these cells serve a negligible fraction of the universe. We need information that carries over to a \emph{fresh} batch of keys.

\hd{From changes to a list of maps.}
Consider a toy example with $t$ sampled keys and $2t$ changed cells. Suppose many first-probe maps hit a changed cell on every sampled key, and that two different keys never hit the same cell, even under different maps. Keep adding maps to a list as long as the next map sends at least $t/2$ keys to cells new for those keys. Each addition uses up at least $t/2$ of the $2t$ cells, so the list has length at most four. Every map now agrees with the list on at least half the keys. Which map it agrees with can vary from key to key.

We can test agreement with \emph{every short list} when we draw the sample. Thus agreement on the sample implies agreement under the sampling distribution, even though the player chooses the changes later. This gives us the analogue of the snapshot list in \cref{lem:pinning}. Here the budget of changed cells bounds the length of the list directly. We can dispense with replay and with the same-depth games of \cref{subsec:blocks}.

\hd{Why the density loss is linear.}
Here is the quantitative point. Suppose the input density is $\rho$ and the simulation forces errors on a $c\rho$ fraction of the sample. Think of $c$ as depending on depth. Suppressing other costs, the list can have order $1/(c\rho)$ maps, and the mass of agreement with the list can be as small as order $c\rho$. Picking a uniform map and an independent key would then give only an $\Omega(c^2\rho^2)$ guarantee.

We strengthen the induction to force the errors \emph{inside a test of mass at most $\rho$ under the distribution of the witnessing batch}. We can now restrict each map on the list to its own test. The total mass of all (key, map) pairs is at most $O(1/(c\rho))\cdot\rho=O(1/c)$. The agreeing pairs still have mass $\Omega(c\rho)$. Sampling from the pairs thus gives density $\Omega(c^2\rho)$. This is the same normalization as in weighted pinning. It is important to trim the tests under the distribution at the leaves, since this distribution can be very different from the one at the start of the call.

\hd{What if many keys share a cell?}
The packing argument requires that different sampled keys rarely share cells. As the recursion changes the sampling distribution, even cells that were initially unpopular can become popular. We remember which component of a mixture first made a key's cell popular. This lets us sample from those components again, with their \emph{current} weights, and give $\mathsf E$ a short list of popular cells for each component. On the remaining keys we prove the collision bound needed for packing.

Finally, to handle amortization we give each prefix of batches many continuations. We execute them all in succession and choose a path afterwards on which every suffix was cheap. The permanent labels let us use all the tests along this path despite the intervening insertions.

\subsection{The induction and the common final memory}\label{app:pe-path}

Throughout the proof $n$ is sufficiently large. Set
\[
 d=\left\lfloor\frac{\lg\lg n}{100}\right\rfloor,\qquad
 D=3^d,\qquad G=w,\qquad N=\lfloor n/2\rfloor .
\]
In particular $dD=o(G)$. Suppose towards a contradiction that every sequence in \cref{thm:pe} costs at most $2nt_{\mathrm{op}}$, where $t_{\mathrm{op}}=(d-1)/2$. Apply \cref{lem:cleaning} with $t=t_{\mathrm{op}}$ and $B=1$. We use two properties of the player constructed in its proof. Its fixed read-only trees have depth at most $d$ and answer \emph{exactly} on every key initially and after each batch. Its total cost on any history of at most $N$ insertions is at most $3dN$. Let $S=O(n)$ be the padded number of cells.

A batch of nominal size $t$ labels at most $t$ distinct fresh keys with bits. We give the player the set of keys labeled $1$. If this set is empty we keep its memory unchanged. We retire all labeled keys, including those labeled $0$. We use at most $N$ labels altogether, so the nonempty batches form a legal history for $B=1$.

For any batch $j$ let $\Delta_j$ be the set of cells whose contents differ just before and just after the batch. For a time interval $I$ consisting of whole batches write
\[
 T(I)=\sum_{j\in I}|\Delta_j|,\qquad W(I)=\bigcup_{j\in I}\Delta_j.
\]
Thus $T$ is additive on disjoint intervals, $|W(I)|\le T(I)$, and every cell whose endpoint values differ belongs to $W(I)$.

\hd{Paths.}
Consider a distinguished sequence of $D$ batches, called a \emph{path}, with decreasing nominal sizes $t_1,\ldots,t_D$. There may be other batches between them. Let $M^*$ be the memory just after the last path batch. The path is \emph{cheap} if for every $i$ the cost from just before path batch $i$ through $M^*$, including all intervening batches, is at most $Gt_i$. We give an online rule for the path batches that forces an error in $M^*$ on every cheap path. In \cref{app:pe-trials} we show how to obtain such a path.

\hd{Calls and tests.}
A depth-$h$ call occupies $3^h$ consecutive positions on the path. Its input consists of a distribution $\mu$, a density $\rho$, and a family of depth-at-most-$h$ trees $\cT_{v,u}$ with advice $v\in\cV$ and active sets $E_v$, as in \cref{def:scheme}. We use only the trees and active sets. No acceptance cap is required. The distribution may be on \emph{tagged} points $z$ with key $u(z)\in U$. For a set $A$ of keys write $\mu(A)=\Pr_{z\sim\mu}[u(z)\in A]$. We require $\mu(E_v)\ge\rho$. Tags are private to the adversary. No query sees them.

Each child advice string specifies its parent string, possibly with extra information, and its active set is contained in the parent's. We say a descendant string \emph{extends} its ancestors. A depth-zero call issues one batch. Just before drawing batch $i$, of density $\rho_i$ and law $\nu_i$, we fix for each leaf string $a$ a test $P_{i,a}$ of keys satisfying
\begin{equation}\label{eq:pe-trim}
 P_{i,a}\subseteq E_a,\qquad \rho_i/2\le\nu_i(P_{i,a})\le\rho_i .
\end{equation}
Here $E_a$ denotes the leaf active set. We justify this trimming in \cref{app:pe-sampling}.

\hd{The guarantee.}
Let $U_i$ be the keys actually labeled in batch $i$, and let $\ell_i(u)$ be the assigned bit. Put
\begin{equation}\label{eq:pe-c}
 c_0=1/8,\qquad c_h=c_{h-1}^3/G^8\quad(h\ge1).
\end{equation}
On every cheap path, for each string $v$ of a depth-$h$ call with density $\rho$, some batch $i$ of the call and some leaf string $a$ at $i$ extending $v$ satisfy
\begin{equation}\label{eq:pe-errors}
 \bigl|\{u\in U_i\cap P_{i,a}:\cT_{v,u}(M^*)\ne\ell_i(u)\}\bigr|
 \ \ge\ c_h\rho t_i .
\end{equation}
The tree in this display belongs to the depth-$h$ call. The leaf string tells us where to look for its errors. The witness $(i,a)$ may depend on $v$ and $M^*$, and $v$ itself can be chosen after seeing $M^*$.

At the root we have $h=d$, $\rho=1$, the uniform distribution on $U$, and the single family of exact lookup trees obtained above, with all keys active. Every labeled key still has its assigned membership bit at $M^*$. Thus~\eqref{eq:pe-errors} contradicts exactness. We prove the guarantee for the calls reached by our construction. We choose their inputs in chronological order, then verify the guarantee on a fixed cheap path by induction from its leaves.

\subsection{The three calls and their budgets}\label{app:pe-step}

For a depth-$h$ call with $h>0$ set
\begin{equation}\label{eq:pe-local}
 c=c_{h-1},\qquad \eta=\frac{c\rho}{8},\qquad
 \rho_*=\frac{c^2\rho}{G^8},\qquad r=\lceil4G/\eta\rceil.
\end{equation}
The three children $\mathsf L,\mathsf R,\mathsf E$, in this order, have depth $h-1$ and densities $\rho/2,\rho/2,\rho_*$. The first two promise an error fraction $4\eta$. The last promises $c\rho_*=c_h\rho$, exactly what we need. In particular $c_h\rho$ can only increase as we descend the recursion, while $\rho$ can only decrease.

\hd{Scales.}
We give the parameters rather generously to separate the different costs. Define
\begin{equation}\label{eq:pe-scales}
 \Lambda=1/c_d=8^{D}G^{4(D-1)},\qquad
 \Xi=\Lambda^{20D},\qquad J_h=\Xi^{100\cdot 10^h}.
\end{equation}
Since $c_h\rho\ge c_d$ in every call, at positive depth we have
\begin{equation}\label{eq:pe-slack}
 \Lambda^{-1}\le c_h\rho=c\rho_*\le\eta,\qquad
 r\le5G/\eta\le\Lambda^2,\qquad D\le G .
\end{equation}
A call of starting size $m$ at depth $h$ permits $m/J_h$ advice bits, i.e., $|\cV|\le 2^{m/J_h}$. At depth zero $m$ is the nominal batch size. Otherwise, let $J=J_{h-1}$, so $J_h=J^{10}$. Set
\begin{equation}\label{eq:pe-children}
 m_{\mathsf L}=m,\quad m_{\mathsf R}=\lfloor m/J^2\rfloor,\quad
 m_{\mathsf E}=\lfloor m/J^4\rfloor,\quad K=\lfloor m/J^8\rfloor .
\end{equation}
The first three numbers are the children's starting sizes. The last is the number of components we will average to obtain the distribution for $\mathsf E$. Only entrances to third children change the distribution. The root starts at $t_1=\lfloor N/(4D)\rfloor$.

The key size estimate is
\begin{equation}\label{eq:pe-growth}
 D\lg J_d=2000D^2\,10^d\lg\Lambda
 =O(270^d\lg G)=o(\lg n).
\end{equation}
Indeed $\lg\Lambda=O(D\lg G)$ and $270^d\le(\lg n)^{(\lg 270)/100}$. In particular $J_d^{O(D)}=n^{o(1)}$. Even the smallest child allowance is at least $m/(2J^5)>m/J_h$, and $K\ge (J^2/2)(m/J_h)$. Starting at the root, whose allowance is $t_1/J_d=n^{1-o(1)}$, this proves inductively that all sizes, component counts and allowances are at least $t_1/J_d$, justifying the floors. By the same argument, every size and component count within a call is at least $m/J_h$. In particular the last batch of $\mathsf L$ has size at least $m/J$ and that of $\mathsf R$ at least $m_{\mathsf R}/J$. Comparing with the next child's starting size gives $t_i/t_{i+1}\ge J_0/2$ at every boundary.

\hd{Call $\mathsf L$.}
Put $s=Gm_{\mathsf R}$. Pad a constant tree with a dummy first read if necessary. For each $v$ let $\pi_v(u)$ be the first address on $u\in E_v$. Call a cell $y$ heavy for $v$ if
\[
 \mu\{u\in E_v:\pi_v(u)=y\}>1/(\Xi s).
\]
There are at most $\Xi s$ such cells. If the active keys probing heavy cells have mass at least $\rho/2$, include $v$ in $\mathsf L$ with just these keys active and with every assignment of contents to the heavy cells. Use $\mu$ and remove the first read by answering from the assignment. With the actual contents in $M^*$, errors on the child's test are errors of the parent. Since $4\eta\ge c_h\rho$, induction gives~\eqref{eq:pe-errors} for these $v$.

\hd{Call $\mathsf R$.}
For each remaining $v$ let $A_v$ consist of the active keys probing nonheavy cells. We have $\mu(A_v)\ge\rho/2$. Use $\mu$ again, with these active sets. In each tree, answer the first read using the memory just before $\mathsf R$ begins. This memory is already known and can be built into the trees. All later probes use $M^*$.

Suppose~\eqref{eq:pe-errors} fails for such a $v$. By induction some batch $i$ in $\mathsf R$ and some leaf string $a$ extending $v$ give at least $4\eta t_i$ simulation errors on $P_{i,a}$. There are fewer than $c_h\rho t_i\le\eta t_i$ parent errors on this very test. When the old and final contents of the first cell coincide, the two computations give identical answers. Let $W^*_{\mathsf R}$ denote the cells changed from the start of $\mathsf R$ through $M^*$. We conclude that
\begin{equation}\label{eq:pe-discrepancy}
 \bigl|\{u\in U_i\cap P_{i,a}:\pi_v(u)\in W^*_{\mathsf R}\}\bigr|
 \ \ge\ 3\eta t_i,\qquad
 P_{i,a}\subseteq A_v,\quad \nu_i(P_{i,a})\le \rho/2.
\end{equation}
The last bound follows from~\eqref{eq:pe-trim} and the decrease of the required densities.

\hd{Call $\mathsf E$.}
At its entrance we will construct one distribution $\omega$ and, for each remaining $v$, a set $Q_v$ of at most $KJ^2$ cells. We will show that whenever~\eqref{eq:pe-discrepancy} holds on a cheap path,
\begin{equation}\label{eq:pe-cover}
 \omega\{u\in A_v:\pi_v(u)\in Q_v\}\ge\rho_*.
\end{equation}
We include in $\mathsf E$ every $v$ passing the test~\eqref{eq:pe-cover}, with the indicated keys active. We can do this before seeing $M^*$. As in $\mathsf L$, include every assignment of contents to $Q_v$ and remove the first probe. The child's guarantee for the actual final contents gives $c\rho_*t_j=c_h\rho t_j$ parent errors on a descendant test at some batch $j$, contradicting failure. Empty advice families impose no demands, but we still run their batches for the sake of enclosing calls.

The cell sets are fixed functions of $v$ when we define the respective children, so only the contents require extra advice. In addition to the parent's $m/J^{10}$ bits, $\mathsf L$ needs at most $w\Xi s=o(m/J)$ bits and $\mathsf E$ at most $wKJ^2\le wm/J^6=o(m/J^5)$ bits, since $J\ge\Xi^{100}$. These fit the allowances. Call $\mathsf R$ uses only the original advice.

\subsection{Keeping track of concentrations}\label{app:pe-conc}

Fix a positive-depth call and its parameters. We have to construct $\omega$ using the history through $\mathsf R$. A difficulty is that the distribution $\nu_i$ in~\eqref{eq:pe-discrepancy} may itself result from many earlier changes of distribution inside $\mathsf R$. We first give a way to keep track of their effects.

Call each construction of a new distribution a \emph{transition}. There are $(D-1)/2<D$ transitions on a path, one per internal node of the ternary recursion. Give each transition a distinct name. Consider a transition $T$ inside $\mathsf R$, made when a descendant call enters its third child. Conditional on the past, we independently draw $k$ component distributions $P_1,\ldots,P_k$. Each component is supported on tagged points from the law of a single earlier batch in that descendant's second child. The new law draws $j$ uniformly in $\{1,\ldots,k\}$, draws an old point $z$ from $P_j$, and returns $(z,T,j)$. Thus we retain the old tags as well as the new one. We fix the draws of the component distributions before using the new law.

For an event $B$ on the old points we will have
\begin{equation}\label{eq:pe-dom}
 \E\left[\frac1k\sum_{j=1}^k P_j(B)\right]
 \le \Lambda^2\max_{\nu\ \mathrm{earlier}}\nu(B),
\end{equation}
where the earlier laws include the input law of $\mathsf R$ and the laws constructed so far inside it. We apply this to events defined on each earlier law by the same rule on the key and its tags. We verify~\eqref{eq:pe-dom} in \cref{app:pe-mixture}.

\hd{Marking points.}
Fix a remaining $v$ of the enclosing call. Initially all points in $A_v$ are unmarked. Marks persist when a point is copied into a later law. At transition $T$ let
\[
 p_j(y)=P_j\{z:u(z)\in A_v,\ z\text{ unmarked},\ \pi_v(u(z))=y\},
 \qquad H_{T,j,v}=\{y:p_j(y)>k/(\Xi^2s)\}.
\]
Mark a previously unmarked point in $A_v$ in component $j$ if its first address belongs to $H_{T,j,v}$. The tags record which component was used at every transition on the point's history. A point need not pass through every transition. Each enclosing call uses separate marks for each of its advice strings.

The lists are short. The scale bound within $\mathsf R$ gives $k\ge m_{\mathsf R}/J$, so
\begin{equation}\label{eq:pe-listsize}
 |H_{T,j,v}|\le\Xi^2s/k\le\Xi^2GJ\le J^2.
\end{equation}
For any law $\nu$ in $\mathsf R$ write
\[
 C_v(\nu)=\max_{Y\subseteq[S],\,|Y|\le s}
 \nu\{z:u(z)\in A_v,\ z\text{ unmarked},\ \pi_v(u(z))\in Y\}.
\]

\begin{lemma}\label{lem:pe-concentration}
At a transition with new law $\nu'$, except with probability at most $\exp(-2k/\Xi^2)$ for this $v$,
\[
 C_v(\nu')\le\Lambda^2\max_{\nu\ \mathrm{earlier}} C_v(\nu)+2/\Xi .
\]
\end{lemma}

\begin{proof}
Put $\tau=k/(\Xi^2s)$ and obtain a vector $z_j$ from $p_j$ by zeroing entries larger than $\tau$. The coordinates of $z_j$ give the masses left unmarked in component $j$. For $\bar z=k^{-1}\sum_j z_j$, independence gives
\[
 \E\|\bar z-\E\bar z\|_2^2
 \le k^{-2}\sum_j\E\|z_j\|_2^2\le\tau/k,
\]
since the entries of $z_j$ sum to at most $1$. By Cauchy--Schwarz, the expected maximum of $\sum_{y\in Y}(\bar z(y)-\E\bar z(y))$ over $|Y|\le s$ is at most $\sqrt{s\tau/k}=1/\Xi$. Changing one draw changes this maximum by at most $1/k$, since a component contributes between $0$ and $1/k$ to the sum on any fixed $Y$. The bounded differences inequality gives the stated probability for the maximum to exceed $2/\Xi$. On each $Y$ the mean of the truncated sum is at most $\Lambda^2\max_\nu C_v(\nu)$ by~\eqref{eq:pe-dom} applied before marking.
\end{proof}

We impose this bound for every ancestor whose second child contains the transition, simultaneously for all its relevant advice strings (\cref{app:pe-sampling}). Initially $C_v(\mu)\le1/\Xi$ by the definition of a nonheavy cell. Iterating for at most $D$ transitions gives
\begin{equation}\label{eq:pe-diffuse}
 C_v(\nu)\le\frac{\Lambda^{2D}+2\sum_{j=0}^{D-1}\Lambda^{2j}}{\Xi}
 \le\frac{3\Lambda^{2D}}{\Xi}\le\kappa,\qquad \kappa=\Lambda^{-10}.
\end{equation}
This bound concerns only unmarked points. A marked point comes with a different guarantee. For some tag $(T,j)$ still present on that point, its first cell belongs to a list of size at most $J^2$.

\subsection{Packing the first-probe maps}\label{app:pe-maps}

Fix a batch $i$ of $\mathsf R$, put $t=t_i$, $\nu=\nu_i$, and consider a remaining $v$. If the marked mass in $A_v$ is at least $\eta/4$, we will use the tags directly. For the other $v$ we prepare the following maps just before drawing batch $i$. The three intervals in which the changes of~\eqref{eq:pe-discrepancy} could occur play distinct roles. A batch or call in the table denotes the instant just before it starts.

\begin{center}
\small
\begin{tabular}{@{}lll@{}}
\toprule
Interval & Cost on a cheap path & How we handle the changes \\
\midrule
$\mathsf R$ to batch $i$ & at most $s$ & Exclude these cells before sampling.\\
Batch $i$ to $\mathsf E$ & at most $Gt$ & Choose a short list of maps at the start of $\mathsf E$.\\
$\mathsf E$ to $M^*$ & at most $Gm_{\mathsf E}$ & Bound the number of keys affected.\\
\bottomrule
\end{tabular}
\end{center}

For each leaf string $a$ extending such a $v$ start with $\pi_v(u(z))$ on points whose key lies in $P_{i,a}$. Remove marked points. Among unmarked points in $A_v$ find the $s$ most likely first cells under $\nu$ (all cells if $s\ge S$), breaking ties in a fixed order. Remove points probing any of these cells and points probing any cell changed since the start of $\mathsf R$ up to this moment. Denote the resulting partial map by $g_a$. Each leaf string specifies its ancestor $v$.

On a cheap path the last set of cells has size at most $s$. By~\eqref{eq:pe-diffuse} the two sets of cells each remove at most $\kappa$ mass from the unmarked points. Each remaining cell has mass at most the average of the top $s$ when there are cells left. Thus
\begin{equation}\label{eq:pe-maps}
 \nu(P_{i,a}\setminus\mathrm{dom}(g_a))\le\eta/4+2\kappa,\qquad
 \nu\{z:g_a(z)=y\}\le\kappa/s,\qquad
 \nu(\mathrm{dom}(g_a))\le\rho/2 .
\end{equation}
Here and below we identify sets of keys with their preimages on tagged points. Equalities of partial maps require both values to be defined.

For a map $g$ and a list $\cL$ of maps let
\[
 H(g,\cL)=\{z:g(z)=f(z)\text{ for some }f\in\cL\}.
\]
We require the following three properties of the sample for each enclosing second child. Counts refer to the surviving labeled points, retaining their tags, with nominal denominator $t$.
\begin{enumerate}[label=(\roman*),leftmargin=2em]
\item\label{pe:del} For each $g_a$, at most $\eta t/2$ points lie in $P_{i,a}\setminus\mathrm{dom}(g_a)$.
\item\label{pe:col} For each list of at most $r$ maps, at most $\eta t/16$ points share a cell with another point across the list. A point $z$ shares a cell if $f(z)=f'(z')$ for some other sampled point $z'$ and maps $f,f'$ on the list, possibly equal.
\item\label{pe:agree} For every $g$ and every such list $\cL$, if at least $\eta t$ points lie in $H(g,\cL)$, then $\nu(H(g,\cL))\ge\eta/2$.
\end{enumerate}
We establish these properties in \cref{app:pe-sampling}. All the maps and all possible lists are known before we draw the sample. In particular none of the tests mentions the changes that the player will make in response.

\begin{lemma}\label{lem:pe-packing}
At the entrance to $\mathsf E$ we can choose for each batch $i$ of $\mathsf R$ a list $\cL_i$ of fewer than $r$ maps. Each $f\in\cL_i$ has
$\eta/2\le\nu(\mathrm{dom}(f))\le\rho/2$.
If~\eqref{eq:pe-discrepancy} holds for $(v,i,a)$ on a cheap path and the marked mass in $A_v$ under $\nu$ is less than $\eta/4$, then $\nu(H(g_a,\cL_i))\ge\eta/2$.
\end{lemma}

\begin{proof}
Let $W_i$ be the cells changed from just before batch $i$ to just before $\mathsf E$. We have $|W_i|\le Gt$. By~\ref{pe:del}, restricting to $g_a$ loses at most $\eta t/2$ of the points in~\eqref{eq:pe-discrepancy}. The remaining cells did not change earlier in $\mathsf R$. From the start of $\mathsf E$ through $M^*$, at most $Gm_{\mathsf E}$ cells change. By~\ref{pe:col} for the single map $g_a$, these later changes account for at most $Gm_{\mathsf E}+\eta t/16$ points. Since $Gm_{\mathsf E}/t\le 2G/J_0\le\eta/16$, more than $2\eta t$ points must hit $W_i$ under $g_a$.

Starting with an empty list, add any map that hits $W_i$ on at least $\eta t$ points at a cell \emph{new for that point}, meaning no earlier map sent that point to that cell. Each added $f$ is defined on at least $\eta t$ points, so~\ref{pe:agree} applied to $H(f,\{f\})$ gives the lower bound on its domain mass. The upper bound follows from~\eqref{eq:pe-maps}.

If we added $r$ maps, discard the at most $\eta t/16$ points in~\ref{pe:col} for this list. Each addition would still contribute at least $15\eta t/16$ cells. They are distinct across points by the discard and distinct at each point by the rule for additions. This gives at least $15r\eta t/16>Gt$ distinct cells in $W_i$, a contradiction.

At termination fewer than $\eta t$ of the hits of $g_a$ can be new for their point. At least $\eta t$ points thus agree with some member of the list, and that member can depend on the point. Now apply~\ref{pe:agree}.
\end{proof}

\subsection{One distribution for all remaining advice strings}\label{app:pe-mixture}

We construct $\omega$ and the sets $Q_v$ of~\eqref{eq:pe-cover}. For each batch $i$ of $\mathsf R$ we give two ways to draw a pair $(z,b)$, where $z$ is a point of the batch law $\nu=\nu_i$ and $b$ is a label specifying a short cell list $Q_v(b)$ for each $v$. The distribution of $(z,b)$, called a \emph{source}, is the same for all $v$. Its coverage for $v$ is the probability of
\begin{equation}\label{eq:pe-event}
 u(z)\in A_v\quad\text{and}\quad \pi_v(u(z))\in Q_v(b).
\end{equation}
The auxiliary label $b$ is used only to select cells and is unrelated to the membership bit assigned at a leaf. For a missing choice we use $z\sim\nu$ and a null label with empty lists.

\hd{Source 1. Earlier concentrations.}
Draw $z\sim\nu$ and independently choose uniformly a transition $T$ inside $\mathsf R$ preceding this sample. If $z$ carries the tag $(T,j)$, use $b=(T,j)$ and $Q_v(b)=H_{T,j,v}$. Otherwise use the null label. If the marked mass in $A_v$ is at least $\eta/4$, this source gives coverage at least $\eta/(4D)$. Indeed, each marked point still carries the tag at which it was marked, and we choose that transition with probability at least $1/D$. Sampling the point from $\nu$ accounts for any reweighting since it was marked.

\hd{Source 2. Agreement with the list.}
If $\cL_i$ is nonempty, give each pair $(z,f)$ with $f\in\cL_i$ and $z\in\mathrm{dom}(f)$ weight $\nu(z)$. Sample in proportion to weight, put $b=f(z)$ and specify the one cell $Q_v(b)=\{b\}$ for every $v$. By \cref{lem:pe-packing} the normalizing constant $L_i$ satisfies
\begin{equation}\label{eq:pe-norm}
 |\cL_i|\eta/2\le
 L_i=\sum_{f\in\cL_i}\nu(\mathrm{dom}(f))\le|\cL_i|\rho/2 .
\end{equation}
Suppose~\eqref{eq:pe-discrepancy} holds for $(v,i,a)$ and the marked mass is less than $\eta/4$. Each point in $H(g_a,\cL_i)$ contributes its weight to at least one agreeing pair. Consequently this source gives coverage at least
\begin{equation}\label{eq:pe-cancel}
 \frac{\sum_{f\in\cL_i}\nu(H(g_a,\{f\}))}{L_i}
 \ \ge\ \frac{\eta/2}{r\rho/2}
 \ =\ \frac{\eta}{r\rho}
 \ \ge\ \frac{\eta^2}{5G\rho}
 \ =\ \frac{c^2\rho}{320G}.
\end{equation}
Here is where we recover the factor $1/\rho$. The upper bound in~\eqref{eq:pe-norm} uses the trim on \emph{every selected map}, including maps for other advice strings. The lower bound ensures that the marginal probability of any $z$ in this source is at most $|\cL_i|\nu(z)/L_i\le 2\nu(z)/\eta$.

\hd{Combining the sources.}
Choose a uniform batch of $\mathsf R$ and one of its two sources with equal probability. For any $v$ with a witness as in~\eqref{eq:pe-discrepancy}, some batch and source give one of the preceding guarantees. Since there are at most $D$ batches and $D\le G$, the resulting coverage is at least
\begin{equation}\label{eq:pe-source}
 \min\left\{\frac{\eta}{8D^2},\frac{c^2\rho}{640GD}\right\}
 \ \ge\ \frac{c^2\rho}{640G^2}\ \ge\ 4\rho_*.
\end{equation}
We use all sources. Only the proof of this bound refers to the eventual witness.

\hd{Sampling components.}
We want each draw to specify few cells while keeping individual key probabilities small. We use a subdivision similar to that in \cref{lem:pinning}. In each source there are at most $1+nD+S$ labels, since each transition uses at most $n$ components. Arrange all pairs $(z,b)$ of positive probability in order of $b$ as consecutive half-open intervals in $[0,1)$ of lengths equal to their probabilities. Cut $[0,1)$ into
\[
                         M=(1+nD+S)\Lambda^4
\]
equal pieces. Each piece gives a component $P$, the law of the old point $z$ at a uniformly random location in the piece. If the label is constant on the piece, take its lists as $Q_v(P)$, otherwise use empty lists. Keep the piece's identity even if several pieces give the same law.

Choose a source as above and a uniform piece of it. Averaging the component laws in each source gives exactly its marginal on $z$. This marginal is at most $(2/\eta)\nu\le\Lambda^2\nu$ pointwise by~\eqref{eq:pe-slack} and~\eqref{eq:pe-norm}, proving~\eqref{eq:pe-dom} for any enclosing call. At most $1+nD+S$ pieces in a source straddle a label boundary. Thus for each $v$ with a possible witness,
\begin{equation}\label{eq:pe-expect}
 \E Z_v(P)\ge4\rho_*-\Lambda^{-4},\qquad
 Z_v(P)=P\{z:u(z)\in A_v,\ \pi_v(u(z))\in Q_v(P)\}.
\end{equation}

Take $K$ independent draws $P_1,\ldots,P_K$. Let $\omega$ be their uniform mixture with the new component tag appended, and set $Q_v=\bigcup_j Q_v(P_j)$. By~\eqref{eq:pe-listsize}, $|Q_v|\le KJ^2$. Moreover
\[
 \omega\{u\in A_v:\pi_v(u)\in Q_v\}\ge K^{-1}\sum_j Z_v(P_j).
\]
On the right each summand uses only its own piece's lists. These variables are independent for fixed $v$. We enforce an additive error at most $\Lambda^{-2}$ in their average for every $v$ simultaneously. Since $\rho_*\ge\Lambda^{-1}$, this proves~\eqref{eq:pe-cover}.

\subsection{Making the choices online}\label{app:pe-sampling}

We verify that all choices above can be made in the required order. At each step we condition on the history so far, show that a good outcome exists, and fix one in a canonical order. We need no union bound over histories. We work on prefixes for which the cost since each earlier path batch $i$ is still at most $Gt_i$, as made precise in \cref{app:pe-trials}. This is enough for the bounds on changes already used in constructing maps and lists.

We use the bounded differences inequality in the following form. For a function of independent inputs, if changing input $j$ changes the function by at most $b_j$, the probability of exceeding its mean by $\alpha$ is at most $\exp(-2\alpha^2/\sum_j b_j^2)$. The same bound holds for the lower tail.

\hd{Choosing a mixture.}
At a transition with $K$ components we require the average of $Z_v$ to be within $\Lambda^{-2}$ of its expectation for every remaining string of the current call. We also impose \cref{lem:pe-concentration} for each enclosing call whose second child contains the transition. All the lists used to define the $Z_v$ are fixed before the draws. Each new mark for an enclosing call depends only on the component in question and its inherited tags. Hence the probability of failure for any one string is at most
\[
 2\exp(-2K/\Lambda^4)+\exp(-2K/\Xi^2).
\]
The current allowance $m/J^{10}$ is at most $2K/J^2$ and bounds all ancestor allowances. The union bound over at most $(d+1)2^{2K/J^2}$ choices gives failure probability $o(1)$, since $J\ge\Xi^{100}$ and $K\ge n^{1-o(1)}$.

\hd{Keeping single keys light.}
Let $\lambda$ be the largest mass of a single key under any input law so far on the path, including the root. Here we sum over \emph{all} tags of the key. In any source, the $M$ components $P_{b}$ indexed by its pieces satisfy
\[
                      \sum_{b=1}^M P_b(u)\le M\Lambda^2\lambda
\]
for every key $u$, by the bound on the source marginal. A piece of selection probability $p$ (including the choice of source) occurs $X$ times among the $K$ draws, where $\E 2^X=(1+p)^K\le e^{Kp}$. Thus $\Pr[X>2Kp+10\lg n]\le n^{-10}$. There are at most $2DM\le n\Lambda^6=n^{1+o(1)}$ pieces across all sources for large $n$. With probability $1-o(1)$ the multiplicity bounds therefore hold simultaneously, along with the preceding tests.

Summing the multiplicity bounds times the corresponding key masses and dividing by $K$ gives, for every $u$,
\[
 \omega(u)\le 2\Lambda^2\lambda+
             \frac{10\lg n}{K}\,2DM\Lambda^2\lambda
           \le J_d^2\lambda .
\]
For the last inequality use $K\ge t_1/J_d$, $t_1\ge n/(24D)$, and $J_d\ge\Lambda^{100}$. Starting from the uniform distribution and using fewer than $D$ transitions, we obtain
\begin{equation}\label{eq:pe-atoms}
          \max_u\nu_i(u)\le J_d^{2D}/n^2=n^{-2+o(1)}
\end{equation}
for every batch, by~\eqref{eq:pe-growth}. In particular, to obtain~\eqref{eq:pe-trim}, take keys of $E_a$ in a fixed order until their mass first reaches $\rho_i/2$. The overshoot is less than $\rho_i/2$, since $\rho_i\ge\Lambda^{-1}$.

\hd{Choosing a batch.}
At a leaf with nominal size $t$ fix all its tests and the maps for each applicable ancestor. Draw $t$ independent tagged points from its law and assign independent fair bits. We measure errors for every leaf string on its own test, and the fractions in~\ref{pe:del}--\ref{pe:agree} for all the maps and lists specified above. At this stage a collision in~\ref{pe:col} means sharing an address with a different \emph{position}, even if the two positions draw the same key. We require each fraction, including each agreement fraction, to differ from its expectation by at most $\Lambda^{-2}$.

For one list in one enclosing call, the expected fraction of sharing positions is at most $r^2t\kappa/s\le\Lambda^{-6}$. Indeed, fix the point at a position. For each of its at most $r$ addresses, each of the at most $r$ maps at another position hits that address with probability at most $\kappa/s$ by~\eqref{eq:pe-maps}. Also, replacing a point changes the sharing count by at most $1+2r$. For each lost or gained address at most one other position can change status, since two other positions using it already share with each other.

By Hoeffding's inequality for the ordinary fractions and bounded differences for the sharing fraction, the failure probability of any one test is at most $2\exp(-\Omega(t/\Lambda^8))$. Each map for a fixed ancestor is specified by a leaf string, and a comparison uses at most $r+1$ maps. The leaf allowance is $t/J_0$. Thus the logarithm of the number of tests, over all applicable ancestors, is
\[
 O\bigl(\Lambda^2(t/J_0+\lg n)\bigr)=o(t/\Lambda^8),
\]
using $J_0=\Xi^{100}$ and $t\ge n^{1-o(1)}$. All tests hold simultaneously with probability $1-o(1)$.

Finally delete positions whose key is retired or appeared earlier in this batch. By~\eqref{eq:pe-atoms}, the expected fraction deleted is at most $(N+t)n^{-2+o(1)}=n^{-1+o(1)}$. By Markov's inequality we can arrange to delete at most $\Lambda^{-2}t$ positions as well. Issue the surviving labels, retaining the nominal denominator $t$.

Deletion can only lower the three counts in~\ref{pe:del}--\ref{pe:agree}. For~\ref{pe:del} and~\ref{pe:col} use $\eta/4+2\kappa+\Lambda^{-2}\le\eta/2$ and $\Lambda^{-6}+\Lambda^{-2}\le\eta/16$. For~\ref{pe:agree}, agreement on $\eta t$ surviving points implies original agreement fraction at least $\eta$, hence true mass at least $\eta-\Lambda^{-2}\ge\eta/2$. At depth zero the tree for each key is constant. Its expected error fraction on the string's test is at least $\rho_i/4$, so the surviving error fraction is at least
\[
                 \rho_i/4-2\Lambda^{-2}\ge\rho_i/8=c_0\rho_i .
\]
This proves the base case of~\eqref{eq:pe-errors} and completes the path construction.

\subsection{Obtaining a cheap path}\label{app:pe-trials}

It remains to justify the suffix budgets. One might try to issue the $D$ batches just once, but the player could then spend nearly its whole budget on the last and smallest batch. We instead give each prefix many continuations. We run the continuations in succession, keeping every insertion, and select the path only afterwards.

Put $b=4D$. Form a tree of trials with one root at level $1$. Each node at level $i$ issues one batch of nominal size $t_i$ and, if $i<D$, has
\[
               a_i=\left\lfloor\frac{(b-1)t_i}{b\,t_{i+1}}\right\rfloor
\]
children. Run the tree in preorder, completing each child's subtree before going to the next child. Each subtree at level $i$ uses at most $bt_i$ labels by induction, since $t_i+a_i b t_{i+1}\le bt_i$. The whole history uses at most $bt_1\le N$ labels.

The tree of trials is separate from the ternary recursion. A root-to-leaf chain of trials supplies the $D$ batches at the leaves of one ternary recursion. At each node use its ancestor chain as the distinguished prefix. Keep the data fixed at the entrances to calls already begun on that prefix, including any old memory used by $\mathsf R$. Compute the data for calls beginning at this node from the prefix and the history through the present moment. In particular, on entering $\mathsf E$ we use the $\mathsf R$ batches on the chain, with their original tests, maps and tags. We compute the lists using all changes up to the present and then choose the new distribution. Changes in earlier sibling subtrees count towards every applicable interval of changes. Their keys remain retired. We use only the distributions and tags on the ancestor chain for the new computation. If the cost since the start of an ancestor's batch has already exceeded its suffix budget, leave the nodes of the current subtree in the tree with empty batches. Otherwise all bounds on past changes used by the construction hold at this node.

For a node $z$ at level $i$, let $C(z)$ be the total cost in its subtree, including the batch at $z$. Starting at the root, always go to a child $z'$ of minimum subtree cost. Since the child intervals are disjoint and $t_{i+1}/t_i\le 1/b$, we have
\[
 a_i t_{i+1}\ge (1-1/b)t_i-t_{i+1}\ge(1-2/b)t_i,\qquad
 \frac{C(z')}{t_{i+1}}\le\frac{1}{1-2/b}\,\frac{C(z)}{t_i}.
\]
The root costs at most $3dN$, and $t_1\ge N/(2b)$. Since $(1-2/b)^D\ge 1-2D/b=1/2$, every selected node satisfies
\[
                     C(z)/t_i\le 12bd<G .
\]
No selected node can have been skipped, since that would require some selected ancestor's cost to exceed its bound. For every selected node, the interval from just before its batch to just after the selected leaf lies entirely in its subtree. Thus the selected path is cheap. Its final memory is the clean memory at the selected leaf, even if the execution visited other nodes later. The root guarantee~\eqref{eq:pe-errors} contradicts the exact answers in this memory. Since $2nt_{\mathrm{op}}=n(d-1)=\Omega(n\lg\lg n)$, this proves \cref{thm:pe}.\hfill\qed

\hd{Why the argument reaches a double logarithm.}
The decisive estimate is~\eqref{eq:pe-cancel}. If the parent fails, the second child forces a fraction of discrepancies proportional to $c_{h-1}\rho$. Although the list length can grow as $1/\rho$, conditioning on the trimmed tests recovers that factor. Hence the third child starts at density $c_{h-1}^2\rho/G^8$ and ends with error fraction $c_{h-1}^3\rho/G^8$. The dependence on the incoming density stays linear at every depth. Thus $\lg(1/c_h)=O(3^h\lg G)$, and even after paying for all the different batch sizes the loss in~\eqref{eq:pe-growth} is only exponential in $d$ on the logarithmic scale.

\begin{remark}\label{rem:pe-wide}
The proof also works for $U=[2^w]$ and the word lengths in \cref{rem:wide-words}. Keep $G=w$. The only size estimate to revisit is~\eqref{eq:pe-growth}, where now
$270^d\lg G\le(\lg n)^{(\lg 270)/100+3/4}=o(\lg n)$.
\end{remark}

\subsection{Fast lookups force slow insertions}\label{app:pe-tradeoff}

The same argument also improves the trade-off of \cref{thm:tradeoff}, from $\varepsilon_d = 2^{-O(d\lg d)}$ to $\varepsilon_d = 2^{-O(d)}$. The reason is that the depth $d$ enters the size estimate~\eqref{eq:pe-growth} only through a factor of $270^d$, while the insertion budget enters it only through $\lg G$.

\begin{theorem}\label{thm:pe-tradeoff}
Let $C \ge 1$ and $d \ge 1$, let $w = 2\lceil\lg n\rceil$, and put $\varepsilon_d = 1/(10^7\cdot 270^d) = 2^{-O(d)}$. For all sufficiently large $n$ the following holds. Let $\mathcal{D}$ be a deterministic dictionary for the universe $U = [n^2]$ (or $U = [2^w]$) that uses at most $Cn$ cells of $w$ bits. Suppose that in $\mathcal{D}$, after every sequence of at most $n$ insertions into the empty set, every lookup makes at most $d$ probes. Then some sequence of at most $n$ insertions of distinct keys into the empty set changes the contents of memory cells more than $\lfloor n^{\varepsilon_d}\rfloor\cdot n$ times.
\end{theorem}

\begin{proof}
Let $T_0 = \lfloor n^{\varepsilon_d}\rfloor$, and suppose that every sequence of at most $n$ insertions into the empty set changes the contents of cells at most $T_0n$ times. We run the construction of \cref{app:pe-path,app:pe-step,app:pe-conc,app:pe-maps,app:pe-mixture,app:pe-sampling,app:pe-trials} with the following changes, and leave everything else as it is.

\emph{The player.} Instead of \cref{lem:cleaning}, we use the player from the proof of \cref{thm:tradeoff}: a single advice string, active set $U$, and the trees $\cT_u$ that simulate lookups with a private write buffer. By assumption these trees have depth at most $d$ and answer exactly on every key initially and after each batch. The whole history of the construction is a sequence of at most $N \le n$ insertions, so its total cost is at most $T_0n \le 3T_0N$.

\emph{Parameters.} The depth $d$ is now the given constant, $D = 3^d$, and
\[
  G = \max\{w,\ 64DT_0\}.
\]
For large $n$ we have $\lg G \le 2\varepsilon_d\lg n$. By~\eqref{eq:pe-scales}, $\lg\Lambda = D\lg 8 + 4(D-1)\lg G \le 7D\lg G$, so the computation in~\eqref{eq:pe-growth} now gives
\[
  2D\lg J_d \;=\; 4000\,D^2\,10^d\lg\Lambda \;\le\; 28000\cdot 270^d\lg G \;\le\; 56000\cdot 270^d\,\varepsilon_d\lg n \;\le\; \tfrac{1}{100}\lg n ,
\]
that is, $J_d^{2D} \le n^{1/100}$. The estimate $J_d^{O(D)} = n^{o(1)}$ of \cref{app:pe-step} was used only through the following consequences, which therefore still hold. All nominal sizes and component counts are at least $t_1/J_d \ge n^{0.99}$. The largest atom in~\eqref{eq:pe-atoms} is at most $J_d^{2D}/n^2 \le n^{-1.99}$, so the expected fraction of deleted positions in \cref{app:pe-sampling} is at most $n^{-0.99}$, which is far below $\Lambda^{-2}$. There are at most $n\Lambda^6 \le n^{1.01}$ pieces. The inequalities~\eqref{eq:pe-slack} also still hold, since $\Lambda \ge G^{4(D-1)} \ge 40G$ and $D \le G$.

\emph{The cheap path.} In \cref{app:pe-trials}, the root now costs at most $3T_0N$ instead of $3dN$. Since $t_1 \ge N/(2b)$ and $b = 4D$, every selected node satisfies
\[
  C(z)/t_i \;\le\; 2\cdot 3T_0N/t_1 \;\le\; 12bT_0 \;=\; 48DT_0 \;<\; G ,
\]
so the selected path is cheap.

The root guarantee~\eqref{eq:pe-errors} now contradicts the exact answers in the final memory of the selected path. Hence some sequence of at most $n$ insertions changes the contents of cells more than $T_0n = \lfloor n^{\varepsilon_d}\rfloor\cdot n$ times.
\end{proof}

\end{document}